\pdfoutput=1
\documentclass[11pt]{article}

\newcommand{\PaperTitle}{Bargaining with Costly Information Acquisition}
\newcommand{\PaperAuthors}{Zihao Li and Zikai Xu}

\usepackage[T1]{fontenc}
\usepackage[utf8]{inputenc}
\usepackage[hyphens]{url}
\usepackage{amsmath,amssymb,amsfonts,amsthm,bm,mathtools}
\usepackage{tikz}
\usetikzlibrary{arrows.meta,positioning,calc}
\usepackage{graphicx,microtype,booktabs,multirow}
\usepackage{array}
\IfFileExists{libertine.sty}{\usepackage{libertine}}{\usepackage{lmodern}}
\usepackage{xcolor}
\usepackage{enumitem}
\usepackage{setspace}
\usepackage[hang,flushmargin]{footmisc}
\usepackage[round,longnamesfirst,authoryear]{natbib}
\usepackage[
  colorlinks=true,
  hyperfootnotes=false,
  linkcolor=blue,
  citecolor=blue,
  urlcolor=blue,
  pdftitle={\PaperTitle},
  pdfauthor={\PaperAuthors}
]{hyperref}
\usepackage[nameinlink,capitalize]{cleveref}

\usepackage[paperwidth=8.5in,paperheight=11in]{geometry}
\makeatletter
\usepackage{fancyhdr}
\makeatother

\bibpunct{(}{)}{;}{a}{,}{,}

\theoremstyle{plain}
\newtheorem{theorem}{Theorem}
\newtheorem{lemma}{Lemma}
\newtheorem{proposition}{Proposition}

\theoremstyle{definition}
\newtheorem{definition}{Definition}
\newtheorem{assumption}{Assumption}

\theoremstyle{remark}

\newtheorem*{remark*}{Remark}

\crefname{assumption}{assumption}{assumptions}
\Crefname{assumption}{Assumption}{Assumptions}
\crefname{example}{example}{examples}
\Crefname{example}{Example}{Examples}

\newcommand{\E}{\mathbb E}
\newcommand{\Prob}{\mathbb P}
\newcommand{\R}{\mathbb R}

\newcommand{\one}{\mathbf 1}

\newcommand{\argmax}{\operatorname*{arg\,max}}

\graphicspath{{figures/}}
\title{\textbf{Bargaining with Costly Information Acquisition}}
\author{%
  Zihao Li%
  \thanks{%
    Department of Economics, Columbia University;
    \href{mailto:zl3366@columbia.edu}{zl3366@columbia.edu}.
  }%
  \and
  Zikai Xu%
  \thanks{%
    Department of Economics, Columbia University;
    \href{mailto:xu.zikai@columbia.edu}{xu.zikai@columbia.edu}.
  }%
}
\date{Dec 19, 2026}
\begin{document}
\hypersetup{pdftitle={Bargaining with Costly Information Acquisition},pdfauthor={},hypertexnames=false}
\maketitle

\begingroup
\renewcommand{\thefootnote}{}
\footnotetext{%
  We are grateful to Yeon-Koo Che, Navin Kartik, Qingmin Liu, and Wolfgang Pesendorfer for continual guidance and support. We thank Dilip Abreu, Daniel Chen, and Harry Pei for helpful comments.
  We used ChatGPT (OpenAI) and Claude (Anthropic) to assist with editing and checking proofs.
  All errors are our own.
}
\endgroup
\begin{abstract}
A buyer makes offers to a seller who privately knows the quality of his asset. She can learn about quality from the seller's responses to her offers and from costly information acquisition, which produces conclusive evidence that is more likely to arrive when quality is high. We construct equilibria in which these two ways of learning are first substitutes and then complements. The initial offer screens the seller before any information acquisition. If he rejects it, the buyer acquires information while she gradually raises her offer, and his continued rejection makes her more optimistic although the absence of evidence is unfavorable. Bargaining then reaches a deadlock, in which her offer is fixed and screening continues, but the absence of evidence keeps her belief constant. In these equilibria, bargaining can give the buyer strictly more than she would earn by acquiring information and buying at a fixed price, and it does in the equilibria that a monotonicity condition selects in discrete time. This gain can explain why buyers bargain while they conduct due diligence.
\end{abstract}
\clearpage

\section{Introduction}
\label{sec:introduction}

Consider a buyer who wants to buy an asset from a seller. The buyer's payoff depends on the asset's quality, which is privately known to the seller. Because of the seller's private information, the buyer may need to incur a cost if she wants to learn more about the quality and make a better buying decision. She can learn in two ways. The first is to acquire information about the quality directly, through an information technology available to her. Using this technology has a direct cost, and better information may cost more. In practice, this costly information acquisition takes the form of, for instance, due diligence. This kind of information is not strategic, because the seller usually cannot affect it.

The second way, however, is strategic. If the seller is more reluctant to sell when quality is high, the buyer can screen him through prices. In a dynamic setting with limited commitment, such screening is the subject of the literature on Coasian bargaining. Here the buyer's information comes from the seller's strategy: she learns from his rejection of her offers. Because the seller anticipates her future offers, he waits strategically, so the buyer may need to pay more for a low-quality asset than she would under complete information.

In the literature, these two ways of learning are typically studied separately. In practice, however, nothing prevents the buyer from using both at the same time, and indeed she often acquires costly information while she bargains over the price.\footnote{For example, in its negotiations to acquire AV Homes, Taylor Morrison asked for time to complete due diligence while the parties were still negotiating the price. It later reduced its offer, citing what it had learned alongside higher transaction costs and a decline in its own share price (\href{https://www.sec.gov/Archives/edgar/data/39677/000119312518258270/d795191ddefm14a1.pdf\#page=78}{AV Homes' 2018 merger proxy}, pp.~64--65).} The two ways of learning thus interact. Specifically, whether the seller accepts today's offer depends on what he expects information acquisition to reveal and what prices he expects the buyer to offer later. How the buyer interprets a rejection, in turn, affects whether she continues to acquire information or revises her offer. This paper studies how the buyer combines the two in equilibrium and whether she gains from doing so, compared with acquiring information alone.

We study a model in which a buyer bargains with a seller who privately knows whether his asset is of high or low quality. In continuous time, the buyer makes offers, and the seller accepts or rejects each one. While bargaining continues, the buyer can acquire information at a flow cost. Doing so produces conclusive evidence of the asset's quality, and this evidence is more likely to arrive when quality is high. The buyer cannot commit to future offers or to future information acquisition.

We construct a family of equilibria with three parts. When the buyer's initial belief is sufficiently low, bargaining opens with an offer that screens the seller: the high-type seller rejects it, the low-type seller accepts it with positive probability, and a rejection raises the buyer's belief that quality is high. Gradual bargaining follows, in which the buyer acquires information while she gradually raises her offer. Bargaining then reaches a deadlock, in which she keeps her offer fixed and continues to acquire information.

In these equilibria, the two ways of learning are substitutes at the initial offer and complements during gradual bargaining. The initial offer screens the seller before any information acquisition. The buyer either trades at once or is rejected, and a rejection can raise her belief by a large amount. Without screening through prices, she could become more optimistic only by acquiring information at a cost, so the initial offer saves her this cost. During gradual bargaining, she learns in both ways at the same time. Screening has no return of its own because of the Coasian force: her gain when a rejection raises her belief equals her loss from trading with the low-type seller instead of continuing to bargain. Her return from continuing thus comes solely from information acquisition. Because evidence is more likely to arrive when quality is high, its absence would by itself make her more pessimistic, but the seller's continued rejection raises her belief by more, and she becomes more optimistic as bargaining proceeds.

At the deadlock, the buyer's belief stops moving. Screening continues, since the low-type seller keeps accepting the outstanding offer at a constant rate, but its effect on her belief is exactly offset by the absence of evidence. At this belief, the buyer is indifferent between continuing to bargain and making the pooling offer, a price that both types accept. She randomizes over the timing of this offer, at a rate that keeps the low-type seller indifferent between accepting the outstanding offer and waiting. Trade can still occur: the deadlock ends when the seller accepts the offer, when evidence arrives, or when the buyer makes the pooling offer.

Each equilibrium in the family is determined by two offers: the initial offer and the offer at the deadlock. We characterize the pairs of offers for which such an equilibrium exists. We call an equilibrium monotone if the low-type seller's payoff does not fall when the buyer's belief rises, which is the condition under which \citet{daley2020bargaining} obtain a unique equilibrium. Every equilibrium in the family is monotone, and every monotone equilibrium has the same payoffs and the same joint distribution of the time and price of trade as an equilibrium in the family.

We compare the buyer's equilibrium payoff with her payoff in a fixed-price benchmark. In the benchmark, the pooling offer is the only offer she can make while quality is unknown, and she chooses how much information to acquire and when, if ever, to make this offer. In every equilibrium, she earns at least her benchmark payoff, and the equilibria in the family give her strictly more at every belief below the one at which the deadlock occurs, except when the offer at the deadlock is the highest in the family.

Monotonicity does not select among the equilibria in the family. It does once the buyer makes her offers at discrete dates. We study this version of the model and show that, as the time between offers vanishes, her payoff in every monotone equilibrium converges to her payoff in the equilibrium in which both offers are zero, the most that she earns in any equilibrium. The difference comes from the pooling offer at the deadlock. In continuous time, the buyer's belief stays constant while the low-type seller waits for this offer. In discrete time, her belief moves after each rejection, and he can expect the offer only if his payoff is lower at some belief than at a less favorable one. The deadlock itself remains: the buyer keeps her offer fixed, and her belief stays constant. We also show that every equilibrium in the family is the limit of equilibria in discrete time, so the multiplicity of equilibria and the buyer's gain are not features of continuous time.

Thus, by combining the two ways of learning, the buyer can do strictly better than she could by acquiring costly information alone. This gain can explain why, in practice, the buyer chooses to bargain while she conducts due diligence. Indeed, if bargaining added nothing to her payoff, she could still screen through prices, but she might choose not to, and instead conduct due diligence and make a take-it-or-leave-it offer when she is sufficiently confident.

Screening, as noted above, has no return of its own during gradual bargaining. The buyer's gain therefore depends only on the two offers, which determine her payoff when gradual bargaining begins and the belief at which it ends. Her strict gain from screening through prices distinguishes our result from that of \citet{daley2020bargaining}. Our model builds on theirs and differs from it in two respects. First, their buyer observes news about the asset that arrives as a Brownian diffusion, whereas ours obtains conclusive evidence. For example, a low-quality startup may have a strong quarter, but if it does not own a patent on its core technology, due diligence cannot establish that it does. Second, their news arrives exogenously, so the buyer learns from it by waiting, whereas ours chooses how much costly information to acquire. In both models, the buyer also learns from the seller's responses to her offers. In their equilibrium, the buyer earns exactly her payoff in the corresponding fixed-price benchmark; in our model, she can earn strictly more. This difference does not depend on the endogeneity of information acquisition: the equilibria in the family remain equilibria, with the same payoffs, when she must acquire information until trade, and equilibria of the same form exist when the cost of information acquisition is quadratic. It depends on the first respect. With Brownian news, even the low-type seller can receive favorable news over a short interval and obtain a higher offer. Conclusive evidence of high quality cannot arrive when quality is low, so by waiting he gains only from the buyer's later offers. He therefore accepts offers that he would reject with Brownian news, and the buyer's offers can screen him on terms that leave her more than her benchmark payoff. Indeed, when the buyer's information acquisition also produces a Brownian signal, however imprecise, she again earns exactly her payoff in the corresponding fixed-price benchmark in every monotone equilibrium.

Lastly, we study how screening through prices affects efficiency. The effect can go in either direction. On the one hand, when the buyer's belief is sufficiently low, screening can lead to trade that would be forgone in the benchmark. On the other hand, in the equilibria in which she gains, the gain carries over to higher beliefs, and the deadlock occurs at a higher belief than the lowest belief at which she buys immediately in the benchmark. Because she can screen, she then acquires information at beliefs at which she would otherwise buy immediately, and the resulting delay lowers total surplus.

\paragraph{Related literature.}
We study bargaining in which an uninformed party makes the offers and cannot commit to future ones, as in \citet{fudenberg1985infinite} and \citet{gul1986foundations}. The informed party's private information determines both parties' valuations, as in \citet{evans1989sequential}, \citet{vincent1989bargaining}, and \citet{deneckere2006bargaining}.\footnote{Other papers study this setting when the gap between the lowest valuation and the corresponding cost vanishes \citep{fuchs2013bridging}, when the informed party makes the offers \citep{gerardi2014role}, and when the good is divisible \citep{gerardi2022bargaining}.} In these papers, the uninformed party learns only from the bargaining itself. Our buyer can also acquire information directly, at a cost.

In \citet{deneckere2006bargaining}, as the time between offers vanishes, the equilibria with delay have bursts of trade separated by periods in which no trade occurs. The buyer's belief does not move during such a period because she learns nothing. At our deadlock, the belief does not move although the low-type seller keeps accepting the outstanding offer. \citet{hwang2018theory} obtains a similar deadlock in a model without information acquisition, in which the seller may receive an outside option that is worth more when quality is high. There the buyer's belief stays constant because the low-type seller's acceptances and the high-type seller's exits offset each other. In our model, the acceptances are offset by the absence of evidence from the buyer's own information acquisition.

\citet{fuchs2010bargaining} study bargaining that ends at the arrival of a Poisson event, which can represent the public revelation of the informed party's type, and \citet{daley2020bargaining} add such a revelation to their model in an extension. In the equilibrium that \citet{daley2020bargaining} construct for this extension, the buyer again earns her payoff in the corresponding fixed-price benchmark. In both papers, the event arrives exogenously, at no cost, and at a rate that does not depend on the type, so its absence is uninformative. Here the absence of evidence is informative, and \Cref{ext:equal-rates} studies the limit in which evidence arrives at the same rate for both qualities. Information also arrives exogenously in \citet{eso2019bargaining}, where each party receives verifiable evidence that it can conceal, and, in markets with many buyers, in \citet{kremer2007dynamic}, \citet{daley2012waiting}, and \citet{kaya2018trading}.

A second literature studies costly information acquisition when a single offer is made. \citet{chatterjee2025bargaining} study an ultimatum game in which the seller knows whether the object's value to the buyer is high or low and makes the offer. The buyer can then acquire, at a cost, information that either confirms the high value or reveals nothing. As the cost vanishes, the price in every Pareto-undominated equilibrium approaches the low value, and the buyer buys without acquiring information. \citet{dang2008bargaining} shows that, in ultimatum bargaining over a common value, the possibility of acquiring information can prevent trade even when no party acquires it.\footnote{See also \citet{cremer1992gathering} and \citet{shavell1994acquisition} for information acquired before a contract or a sale, and \citet{ravid2020ultimatum} and \citet{ravid2022learning} for a buyer who learns at a cost before she responds to a seller's offer.} In our model, the buyer makes the offers and makes them over time, so the seller's response to each offer is a second source of information, and she acquires costly information in equilibrium.

\citet{daley2024due} study due diligence that takes place after the price has been set. Once the seller accepts an offer, the acquirer learns about the asset from a Brownian signal and chooses when, if ever, to complete the transaction at that price. The fixed-price benchmark of \citet{daley2020bargaining}, which they call the due diligence game, also fixes the price before the buyer learns, and ours fixes the only offer that she can make while quality is unknown. \citet{wangerin2019due} describes due diligence in mergers and acquisitions as an acquirer's last opportunity to renegotiate or terminate a transaction, and in our equilibria the buyer revises her offer while she acquires information.

In the fixed-price benchmark, as in the single-agent problem of \citet{keller2005strategic}, conclusive evidence arrives at a Poisson rate and the belief falls in its absence.\footnote{\citet{keller2010strategic} and \citet{keller2015breakdowns} study bandit problems in which Poisson arrivals are not conclusive.} \citet{che2019optimal} study a decision maker who allocates attention between Poisson signals before an irreversible action. \citet{zhong2022optimal} studies one who can acquire any signal at a flow cost, and \citet{moscarini2001optimal} one who chooses the size of a Brownian experiment at a convex cost. In these problems, the decision maker learns only from the information that she acquires. Our buyer learns about the asset of a seller who chooses when to accept, so her belief also moves with his rejections. \citet{bergemann2005financing} study the financing of a project that can succeed only if it is good, when the entrepreneur and the investor cannot commit to future terms \citep[see also][]{horner2013incentives}. In their model, neither party knows the quality of the project at the outset; in ours, the seller knows the quality of his asset.

\Cref{sec:model} presents the model. \Cref{con:section} constructs the equilibria. \Cref{cmp:section} presents the fixed-price benchmark and compares the buyer's payoff with her payoff in the benchmark. \Cref{gain:section} examines why she gains strictly. \Cref{ext:section} compares total surplus and examines how bargaining outcomes change in two limits of the information technology. \Cref{dt:section} studies the model in discrete time, and \Cref{sec:conclusion} concludes. Proofs are in the Appendix and the Online Appendix.

\section{Model}
\label{sec:model}

Time $t\geq 0$ is continuous. A buyer and a seller bargain over an asset
of quality $\theta\in\{L,H\}$, known privately to the seller. The buyer's
prior probability of high quality lies in $(0,1)$. The asset is worth
$V_\theta$ to the buyer and $K_\theta$ to the seller. If trade occurs
at date $t$ and price $w$, the discounted payoffs from trade are
$e^{-rt}(V_\theta-w)$ and $e^{-rt}(w-K_\theta)$, respectively, with
common discount rate $r>0$. If trade never occurs, the payoffs from
trade are zero. We normalize $K_L=0$ and assume
\[
0<V_L<V_H,\qquad 0<K_H<V_H,\qquad K_H>V_L.
\]
Both parties value a high-quality asset more than a low-quality asset.
Trade generates positive gains for either quality, but the buyer incurs
a loss on a low-quality asset at price $K_H$.

The buyer makes all offers and cannot commit to future offers or
information acquisition. At each date she chooses an offer $w\geq 0$ and a
publicly observed intensity of information acquisition $a\in[0,1]$, at flow cost
$ca$ with $c>0$.\footnote{Acquiring information often requires the seller's cooperation. During due diligence, the seller sees which records the buyer requests and which tests she arranges, and a virtual data room can show sell-side advisors which documents a prospective buyer has examined and how long she spent on them (\href{https://www.corporatesolutions.euronext.com/blog/data-room-features-ma-due-diligence}{Euronext Corporate Solutions, \emph{Data Room Features for M\&A and Due Diligence}}).} We call an offer below $K_H$ a \emph{screening offer}
and an offer of $K_H$ the \emph{pooling offer}. Both types accept every
offer at or above $K_H$.\footnote{This is standard in discrete-time
bargaining with one-sided private information in which the uninformed
party makes all offers. We adopt it directly.}
Thus the pooling offer ends bargaining, and offers above $K_H$ are
weakly dominated. We therefore restrict offers to $[0,K_H]$.

\paragraph{Information acquisition.}
Conditional on quality $\theta$, a conclusive revelation arrives at
rate $a\lambda_\theta$, where
\[
0\leq\lambda_L<\lambda_H.
\]
A revelation publicly identifies the quality and ends bargaining. Trade
then occurs at the seller's reservation price, $0$ for $L$ and $K_H$
for $H$. The buyer receives $V_L$ after a low-quality revelation and
$V_H-K_H$ after a high-quality revelation.

When $\lambda_L=0$, only high quality can be revealed. For example,
a buyer evaluating a technology may obtain a demonstration that
establishes its feasibility. When $\lambda_L>0$, an independent test
may confirm that an asset meets a technical standard or identify a
defect that establishes low quality. In either case, with no other
information, the absence of a revelation while the buyer acquires information lowers
her belief because a revelation arrives more quickly under high quality.\footnote{\Cref{ext:equal-rates} derives the limit of the equilibria in the family as the two rates converge to a common rate $\lambda>0$.}

\paragraph{Beliefs and the state.}
A belief is the probability $p$ that the buyer assigns to high quality.
The state is its log odds,
$z=\log(p/(1-p))\in\overline\R:=\R\cup\{-\infty,+\infty\}$.
Write $p(z)=e^z/(1+e^z)$ for the belief at state $z$, with the usual
endpoint conventions.

\paragraph{Maintained assumption.}
Let
\begin{equation}\label{bench:perpetual-values}
  I_\theta=\frac{\lambda_\theta(V_\theta-K_\theta)-c}{r+\lambda_\theta}
\end{equation}
denote the buyer's expected payoff, conditional on quality $\theta$, from acquiring information at full intensity
until revelation. When $I_L<0<I_H$, define
\begin{equation}\label{bench:abandonment-posterior}
  p_\ell^*=\frac{c-\lambda_L V_L}
                {\lambda_H(V_H-K_H)-\lambda_L V_L}.
\end{equation}
At this belief, the expected flow return from acquiring information
equals its flow cost. We maintain the following assumption.

\begin{assumption}\label{con:regular-regime}
$I_H>\max\{I_L,0\}$. If $I_L<0$, then $(1-p_\ell^*)V_L+p_\ell^*V_H<K_H$.
\end{assumption}

The second condition ensures that purchasing is unprofitable at $p_\ell^*$.

\subsection{Timing and Strategies}
\label{model:histories}
Defining general randomized strategies for the buyer in continuous time is cumbersome. Our equilibrium construction requires randomization only over the timing of the pooling offer, so we model this decision separately from the screening offer. Within a date, events occur in the following order, even when no
calendar time passes between them.
\begin{enumerate}
\item The buyer chooses $(w,a)$.
\item The seller observes $(w,a)$ and accepts or rejects the offer.
\item After rejection, the buyer decides, possibly at random, whether
      to make the pooling offer.
\item If she forgoes the pooling offer, bargaining continues and
      the buyer acquires information at the chosen intensity.
\end{enumerate}

Acceptance of a screening offer, the pooling offer, or a revelation
ends bargaining. Along a path before trade, write $w_t$ and $a_t$ for
the offer and intensity at date $t$, and let
$A_t=\int_0^t a_s\,\mathrm ds$ be the \emph{cumulative intensity}.
Let
\[
\mathcal H_t=\sigma\{w_s,a_s,A_s:0\leq s\leq t\}
\]
denote the information these variables generate through date $t$.

\paragraph{Seller strategy.}
A strategy for the seller of type $\theta$ is a mapping
\[
S^\theta:\overline\R\times\mathcal W\times\mathcal A
\longrightarrow\mathcal S.
\]
Here
\[
\mathcal W=\{w:[0,\infty)\to[0,K_H]:w\text{ is c\`adl\`ag}\}
\]
is the set of offer paths,
\[
\mathcal A=\{a:[0,\infty)\to[0,1]:a\text{ is Borel measurable}\}
\]
is the set of intensity paths, and
\[
\mathcal S
=\{S:[0,\infty)\to[0,1]:S\text{ is nondecreasing and c\`adl\`ag}\},
\]
with $S_{0-}=0$. We call an element $x=(w,a)\in\mathcal W\times\mathcal A$
a \emph{path}. We slightly abuse notation and write $w$ and $a$ both for the offer and intensity paths and for a single offer and intensity. For every $t\geq0$, the map
$(z,x)\mapsto S_t^\theta(z,x)$ must be universally measurable with
respect to $\mathcal B(\overline\R)\otimes\mathcal H_t$.

The value $S_t^\theta(z,x)$ is the cumulative probability that type
$\theta$ accepts a screening offer by date $t$, starting from state
$z$ along path $x$. The probability that type
$\theta$ accepts the current screening offer $w_0$, made with intensity $a_0$
at state $z$, is $S_0^\theta(z,x)$ for any path $x$ that starts at $(w_0,a_0)$.

We require the seller's strategy to satisfy the Markov property
\begin{equation}
\label{model:restart}
\frac{S_{t+s}^\theta(z,x)-S_{t-}^\theta(z,x)}
     {1-S_{t-}^\theta(z,x)}
=S_s^\theta(Z_t^-,x|_t),\qquad s\geq0,
\end{equation}
before trade whenever the denominator is positive. Here $x|_t$ is the
path from date $t$ onward, shifted to start at zero, and $Z_t^-$ is the
state just before the seller's response at $t$. Conditional on rejection at $t$, the probability that type $\theta$ accepts a screening offer by $t+s$ along the same path is
\[
\frac{S_{t+s}^\theta(z,x)-S_t^\theta(z,x)}
     {1-S_t^\theta(z,x)},
\]
whenever $1-S_t^\theta(z,x)>0$.

\paragraph{Bayes' rule.}
From a finite initial state $z$, the likelihood of no revelation through
$t$ under quality $\theta$ is $e^{-\lambda_\theta A_t}$. Write
$\lambda_\Delta=\lambda_H-\lambda_L$. The states just before the
seller's response and just after rejection satisfy
\begin{align}
Z_t^-&=z-\lambda_\Delta A_t+
       \log\frac{1-S_{t-}^H}{1-S_{t-}^L},&
Z_t&=z-\lambda_\Delta A_t+
       \log\frac{1-S_t^H}{1-S_t^L},
\label{model:logbayes}
\end{align}
whenever the corresponding observation has positive likelihood under
the prior. The second term reflects the absence of a revelation, and the
third reflects the seller's rejections.

\paragraph{Buyer strategy.}
Before choosing her offer and intensity, the buyer observes the initial
state and the past of the current path,
\[
\mathcal H^B_t=\sigma\{w_s,a_s,A_s:0\leq s<t\}.
\]
Decisions at the same date are observed in the order in which they
occur. A Markov strategy for the buyer consists of Borel functions
\[
W:\overline\R\to[0,K_H],\qquad
a:\overline\R\to[0,1],\qquad
\mu:\overline\R\times[0,K_H]\to\R_+,\qquad
\eta:\overline\R\times[0,K_H]\to[0,1].
\]
The buyer chooses $W(Z_t^-)$ and $a(Z_t^-)$. After the seller rejects
$w$ and the state becomes $Z_t$, the buyer makes the pooling offer
immediately with probability $\eta(Z_t,w)$. If she forgoes the immediate pooling offer, then, while bargaining continues, she makes the pooling offer at rate $\mu(Z_s,w_s)$ at date $s$, where $w_s$ is the current screening offer and $Z_s$ is the state after its rejection. For each initial state $z$, the functions $\eta$ and $\mu$ must together define a randomized pooling time along the path $x^z$ defined in \Cref{model:equilibrium}.

\subsection{Equilibrium}
\label{model:equilibrium}

An assessment consists of the Markov strategies specified above, the
buyer's beliefs, and, for each state $z$, a path $x^z=(w^z,a^z)$ of offers and intensities while bargaining continues from $z$. At each date $t$ before trade, $(w_t^z,a_t^z)=(W(Z_t^-),a(Z_t^-))$
and $x^z|_t=x^{Z_t^-}$.

Let $F_B(z)$ and $F_\theta(z)$ denote the expected discounted payoffs of the buyer and the seller of type $\theta$ when both players follow their strategies, starting from state $z$ just before the buyer chooses her offer and intensity. At state $z$, the buyer values the asset at $V(z)=p(z)V_H+(1-p(z))V_L$. Her payoff from the pooling offer is $V(z)-K_H$.

Let $z'$ be the state after the seller rejects a screening offer $w$. If the buyer forgoes pooling, the remainder of the current path must give $F_B(z')$ to the buyer and $F_\theta(z')$ to the seller of type $\theta$. The same payoffs apply when the buyer returns to her Markov strategy after a deviation and starts with a new offer $W(z')$. At the pooling decision, the seller's continuation payoff is therefore
\begin{equation}
\label{model:nodevalues}
\widetilde F_\theta(z',w)
=\eta(z',w)(K_H-K_\theta)+(1-\eta(z',w))F_\theta(z').
\end{equation}

\paragraph{Seller optimality.}
Fix the buyer's continuation strategy and beliefs. At every history where the seller faces a screening offer, including after a deviation in the buyer's offer or intensity, his strategy must maximize his expected discounted payoff over all adapted, possibly randomized stopping rules.

Starting from state $z$ under the buyer's Markov strategy, consider the path on which the seller rejects every screening offer. Let $\tau$ be the time of the first pooling offer or revelation and $y$ the price at which trade then occurs. The strategy $S^\theta$ must attain the supremum in
\begin{equation}
\label{model:selleroptimal}
F_\theta(z)=\sup_{\widetilde S}\E_z^\theta\!\left[
  \int_{[0,\tau]}e^{-rt}(w_t-K_\theta)\,\mathrm d\widetilde S_t
  +e^{-r\tau}(y-K_\theta)
       (1-\widetilde S_{\tau})
\right],
\end{equation}
where $\widetilde S$ ranges over cumulative acceptance processes with paths in $\mathcal S$, adapted to the information the seller has when deciding whether to accept a screening offer. The integral includes acceptance at $\tau$ if the seller accepts before the pooling offer or revelation at that date.

\paragraph{Buyer optimality.}
At each of her decision histories, the buyer's continuation strategy must maximize her expected discounted payoff given her belief and the seller's strategies $S^L$ and $S^H$. Using only the history she has observed at each decision, the buyer may jointly choose an offer process with paths in $\mathcal W$, an intensity process with values in $[0,1]$, and a possibly randomized stopping time for the pooling offer.\footnote{The intensity process is predictable with respect to the buyer's information.}

At any stopping time $T$ following the seller's current response, the buyer may forgo the pooling offer and return to her Markov strategy from $Z_T$. Let $\tau$ be the time of trade under the deviation, before she returns to her Markov strategy, and $y$ the price at which trade occurs. For every such
deviation and return time,
\begin{equation}
\label{model:buyeroptimal}
\begin{split}
F_B(z)\geq \E_z\bigg[
 &e^{-r\tau}(V_\theta-y)
       \one_{\{\tau<\infty,\,\tau\leq T\}}
 +e^{-rT}F_B(Z_T)\one_{\{T<\tau\}}\\
 &-\int_0^{\tau\wedge T}e^{-rt}ca_t\,\mathrm dt
\bigg],
\end{split}
\end{equation}
where $\E_z$ uses the initial belief $p(z)$ and the law induced by the
buyer's choices and the seller's strategies.

At a pending pooling decision, buyer optimality requires
\begin{equation}
\label{model:clearingoptimal}
\eta(z',w)\in\argmax_{\alpha\in[0,1]}
\bigl\{\alpha\bigl(V(z')-K_H\bigr)+(1-\alpha)F_B(z')\bigr\}.
\end{equation}
Since the buyer can make the pooling offer immediately at any state,
$F_B(z)\geq V(z)-K_H$. Her optimal payoff after rejection is therefore $F_B(z')$. Along $x^z$, for almost every $t$, a pooling rate $\mu(Z_t,w_t)>0$ requires $F_B(Z_t)=V(Z_t)-K_H$.

The buyer may also make a single screening offer $w$ with intensity $a$. Let $\sigma_\theta$ be the probability that type $\theta$ accepts this offer at state $z$ under $S^\theta$. If the seller rejects and the buyer forgoes pooling, she may return to her Markov strategy at the same date.\footnote{If the buyer offers $w$ and, after rejection, switches to $W(z')\neq w$ at the same date, no single right-continuous offer path in $\mathcal W$ can represent both offers. Thus, this requirement is not redundant.} If the new offer $W(z')$ is a screening offer, type $\theta$ accepts it with probability $S_0^\theta(z',x^{z'})$. For every such
choice of $(w,a)$,
\[
F_B(z)\geq \E_z\!\left[
  \sigma_\theta(V_\theta-w)+(1-\sigma_\theta)F_B(z')
\right],
\]
where the expectation is over quality at state $z$.

\paragraph{Belief consistency.}
Whenever possible, the buyer updates her belief by Bayes' rule using the observed offers and intensities and the seller's strategies. Otherwise, the assessment specifies her belief.

\begin{definition}[Equilibrium]
\label{model:equilibriumdef}
An equilibrium is an assessment that, at every history before trade, satisfies the continuation payoff, optimality, and belief consistency requirements above and induces a well-defined law of play under the players' strategies and under each admissible deviation.
\end{definition}

We call an equilibrium \emph{monotone} if the low-type seller's payoff $F_L$ is nondecreasing in the state. This is the same condition as in \citet{daley2020bargaining}.

\section{Bargaining Equilibria}\label{con:section}

Without screening offers, the buyer becomes more pessimistic as she acquires information in the absence of a revelation. When the buyer can screen through prices, however, rejection of an offer can make her more optimistic: the low-type seller may accept an offer that the high-type seller rejects. We construct equilibria in which the buyer becomes more optimistic over the course of bargaining despite the absence of a revelation.

Each equilibrium is characterized by two belief boundaries,
$0<p_\ell<p_u<1$.

\paragraph{Initial screening.}
At beliefs below $p_\ell$, the buyer makes a screening offer $w_\ell$.
The high-type seller rejects, and the low-type seller accepts with a
probability such that rejection raises the buyer's belief to $p_\ell$.

\paragraph{Gradual bargaining.}
At $p_\ell\leq p<p_u$, the buyer acquires information at full intensity
and gradually raises her offer. The high-type
seller rejects, while the low-type seller accepts at a rate that exceeds $\lambda_H-\lambda_L$. While bargaining continues, the buyer's
belief rises until it reaches $p_u$.

\paragraph{Bargaining deadlock.}
At $p_u$, the buyer becomes indifferent between continuing to bargain and
making the pooling offer. She keeps her screening offer fixed at $w_u<K_H$
and continues to acquire information at full intensity. The low-type seller
accepts at rate $\lambda_H-\lambda_L$, keeping the buyer's belief constant.
The buyer makes the pooling offer at rate
\begin{equation}\label{con:deadlock-rates}
  \mu_u=\frac{(r+\lambda_L)w_u}{K_H-w_u}.
\end{equation}
At this rate, the low-type seller is indifferent between accepting $w_u$
and waiting for the pooling offer or revelation.

Above $p_u$, the buyer makes the pooling offer immediately.

The two offers $w_\ell$ and $w_u$ determine the two boundaries $p_\ell$ and $p_u$, and hence the equilibrium. \Cref{app:pair} gives the boundaries as functions of the offers, and a bound $\overline w_u\in(0,K_H)$ on the offer at the deadlock.

\begin{definition}\label{con:admissibility}
We call a pair of offers $(w_\ell,w_u)$ \emph{feasible} if $0\leq w_\ell\leq w_u\leq\overline w_u$ and $w_\ell\leq V_L$, with $w_u<\overline w_u$ if $I_L\geq0$ and $w_\ell<w_u$.
\end{definition}

\begin{theorem}\label{con:family}
Suppose that \Cref{con:regular-regime} holds.
\begin{enumerate}[label=(\roman*),ref=(\roman*)]
\item\label{con:class-exist} An equilibrium of the form described above with initial offer $w_\ell$ and offer $w_u$ at the deadlock exists if and only if the pair $(w_\ell,w_u)$ is feasible.
\item\label{con:class-unique} Every monotone equilibrium has the same payoffs and the same joint distribution of the time and price of trade as one of these equilibria, at every belief in $(0,1)$.
\end{enumerate}
\end{theorem}

\begin{figure}[t]
\centering
\includegraphics[width=0.62\textwidth]{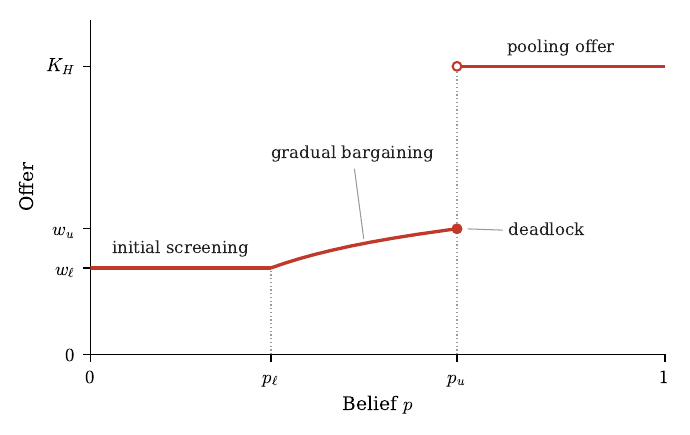}
\caption{The buyer's offer as a function of her belief in an equilibrium in the family. Below $p_\ell$, she makes the initial screening offer $w_\ell$. Between $p_\ell$ and $p_u$, her screening offer rises with her belief. At $p_u$ (filled circle), she keeps the screening offer at $w_u$ and makes the pooling offer at rate $\mu_u$. Above $p_u$, she makes the pooling offer $K_H$ immediately. Parameters: $V_L=1$, $V_H=3.5$, $K_H=2$, $r=1$, $\lambda_L=0.25$, $\lambda_H=2$, $c=0.3$, and $(w_\ell,w_u)=(0.6,0.872)$.}
\label{con:fig-offer}
\end{figure}

We refer to the equilibrium of part~\ref{con:class-exist} as the equilibrium \emph{associated with} $(w_\ell,w_u)$, and to these equilibria as the \emph{family}. In each of them, the seller's payoffs at each finite state $z$ are $F_L(z)=W(z)$ and $F_H(z)=0$, so each of them is monotone. \Cref{con:fig-offer} plots the buyer's offer against her belief in one of them. To see how they arise, conjecture the two boundaries and suppose
that, between them, the low-type seller accepts at rate $q(z)$. The buyer's
Bellman equation is
\begin{equation}\label{con:bellman}
\begin{aligned}
rF_B(z)
={}&a\Big\{-c-(\lambda_H-\lambda_L)F_B'(z)\\
   &\qquad+\lambda_L(1-p)\big[V_L-F_B(z)\big]
          +\lambda_H p\big[V_H-K_H-F_B(z)\big]\Big\}\\
   &+q(z)\Big\{F_B'(z)+(1-p)\big[V_L-W(z)-F_B(z)\big]\Big\},
\end{aligned}
\end{equation}
where $p=p(z)$ and the derivative is with respect to $z$.

The first term captures the return to acquiring information, and the second
captures the return to screening through prices. Since the model is in continuous time, the Coasian force
operates through the second term. By \Cref{con:properties}, this term is zero: the payoff gained
by raising the belief through rejection exactly offsets the loss from trading with the low-type seller rather than continuing to bargain. Hence, the Bellman equation reduces to that
of a buyer who acquires information without making screening offers.
Since the return to acquiring information is linear in intensity, the buyer
acquires information at full intensity whenever her continuation payoff is positive.

Screening affects the buyer's payoff only through the boundary conditions. At the
state where $p(z)=p_\ell$, the buyer's payoff $F_B(z)$ and its derivative
match those of her payoff below $p_\ell$, which is linear in her belief, leaving two free parameters, which the two offers determine. These conditions ensure that
the screening offer is continuous at $p_\ell$. The offer need not be
differentiable there because, while bargaining continues, the belief
moves upward into the gradual bargaining region.

At the upper boundary, the buyer's continuation payoff equals her payoff
from the pooling offer, but the screening offer remains strictly below $K_H$.
If the buyer were to make the pooling offer immediately upon reaching this
boundary, the low-type seller would prefer to wait as the belief approaches
$p_u$. Instead, the buyer keeps the screening offer fixed and randomizes
over the timing of the pooling offer, making the low-type seller indifferent
between accepting and waiting.

The equilibrium describes a pattern of negotiation with due diligence: an initial offer made before due diligence begins, offers that rise while due diligence proceeds, and a deadlock in which the offer stops rising. The buyer learns in two ways, from the seller's responses to her offers and from due diligence, and the three parts of the equilibrium differ in how she combines them.

The initial offer screens the seller before the buyer acquires any information. Only the low-type seller accepts it, so the buyer either trades immediately, without incurring the cost of acquiring information, or learns from the rejection that high quality is more likely. When her initial belief is sufficiently low, the low-type seller accepts with high probability, and rejection raises her belief substantially. Thus, at the initial offer, screening substitutes for costly information acquisition.

Following rejection, the buyer conducts due diligence while gradually raising her offer. The offer rises so that the low-type seller, if he waits, is compensated for discounting and for the risk that due diligence reveals low quality. His continued rejection raises the buyer's belief by more than the absence of a revelation lowers it. During gradual bargaining, in contrast, screening and due diligence are complements: the buyer's return from continuing to bargain comes from due diligence, and screening makes her more optimistic as due diligence proceeds.

The equilibrium predicts that the offer stops rising before it reaches the pooling offer and that the parties then enter a deadlock. During the deadlock, the buyer leaves her offer outstanding while continuing to conduct due diligence. The prospect of the pooling offer, and no longer a rising offer, compensates the low-type seller for waiting. The offer is fixed, but screening continues: the low-type seller continues to accept the outstanding offer at a positive rate, so the seller's continued rejection still makes the buyer more optimistic. The absence of a revelation makes her more pessimistic by the same amount, and her belief stays constant. The deadlock is therefore a period in which neither the offer nor the belief changes but trade can still occur: the deadlock ends when the seller accepts the outstanding offer, the buyer makes the pooling offer, or due diligence reveals the quality, and trade follows in each case.

By contrast, no trade occurs during the delay in the limit of \citet{deneckere2006bargaining} as the time between offers vanishes. There the buyer's belief does not move because nothing is learned while no trade occurs. Here it does not move because what the buyer learns from the seller's rejection and what she learns from the absence of a revelation offset each other.

\Cref{con:family} also covers pairs in which the two offers coincide or an offer is zero. The equilibria associated with these pairs are limits of those with $0<w_\ell<w_u$, except at the belief $p_u$ if $w_u=0$, and they differ from the description above in the following ways. If $w_\ell=w_u$, there is no gradual bargaining, and rejection of the initial offer takes the buyer's belief to $p_u$. If $w_\ell=0<w_u$, the offer does not rise after the initial offer is rejected: the belief stays at $p_\ell$, the buyer keeps the offer at zero and acquires information at full intensity, and the low-type seller accepts at rate $\lambda_H-\lambda_L$. Gradual bargaining and the deadlock then occur only from initial beliefs above $p_\ell$. If $w_u=0$, the rate in \eqref{con:deadlock-rates} is zero, so the buyer never makes the pooling offer at the deadlock.

\section{The Value of Bargaining}\label{cmp:section}\label{bench:section}

To isolate the gains from screening through prices, we first study a benchmark
in which the buyer can make only the pooling offer while quality is unknown.
She chooses the intensity of information acquisition and when to make this offer.
Let $F^*(z)$ denote her value in this problem, the \emph{fixed-price value}.

\begin{proposition}\label{bench:value}
Under \Cref{con:regular-regime}, there exists a belief
$p_u^*\in(0,1)$ such that the following strategy is optimal at interior beliefs. At $p\geq p_u^*$, the buyer makes the pooling
offer immediately. At $p<p_u^*$:
\begin{enumerate}[label=(\roman*)]
\item\label{bench:cheap-low} If $I_L\geq 0$, she acquires information at full intensity.
\item\label{bench:costly-low} If $I_L<0$, she remains inactive at $p\leq p_\ell^*$
  and acquires information at full intensity at $p_\ell^*<p<p_u^*$.
\end{enumerate}
\end{proposition}

In the single-agent problem of \citet{keller2005strategic}, an agent divides a resource between a safe arm with a known flow payoff and a risky arm that pays lump sums at exponentially distributed times if it is good and nothing if it is bad. In both problems, a conclusive event arrives at a Poisson rate, the belief falls in its absence, and payoffs are linear in the intensity. Their agent uses the risky arm exclusively until the belief falls to a cutoff and the safe arm from then on. When $I_L<0$, the buyer likewise acquires information at full intensity until her belief falls to $p_\ell^*$ and then remains inactive. The benchmark differs in two respects. First, the buyer can also make the pooling offer, and her payoff from it rises with her belief, whereas the safe arm pays the same at every belief. She therefore acquires information only at beliefs below $p_u^*$. Second, when $\lambda_L>0$, low quality can also be revealed, and the buyer then receives $V_L$. When $I_L\geq 0$, her expected payoff from acquiring information until revelation is nonnegative even conditional on low quality, and she never remains inactive.

We now ask whether the buyer gains from screening through prices in addition to acquiring information, by comparing her equilibrium payoff with her fixed-price value. In any equilibrium she can guarantee $F^*(z)$ by offering zero and otherwise acting as in the benchmark. Whether she gains strictly from screening through prices depends on the equilibrium played.

\begin{theorem}\label{cmp:bounds}
Suppose that \Cref{con:regular-regime} holds. In every equilibrium, at every finite state $z$, the buyer's payoff is at least her fixed-price value $F^*(z)$ and at most her payoff in the equilibrium associated with $(0,0)$. Every payoff between these bounds is attained in some equilibrium.
\end{theorem}

The lower bound is also attained by an equilibrium in the family, in which $w_u=\overline w_u$ and $p_u=p_u^*$. Between the two bounds, the buyer's payoff is ordered by the offers.

\begin{proposition}\label{cmp:strict-family}
Suppose that \Cref{con:regular-regime} holds. Among the equilibria in the family, the buyer's payoff at each belief is nonincreasing in $w_\ell$ and in $w_u$. It exceeds $F^*$ at every belief in $(0,p_u)$ if and only if $w_u<\overline w_u$, and it equals $F^*$ at every belief of at least $p_u$.
\end{proposition}

\begin{figure}[t]
\centering
\includegraphics[width=0.62\textwidth]{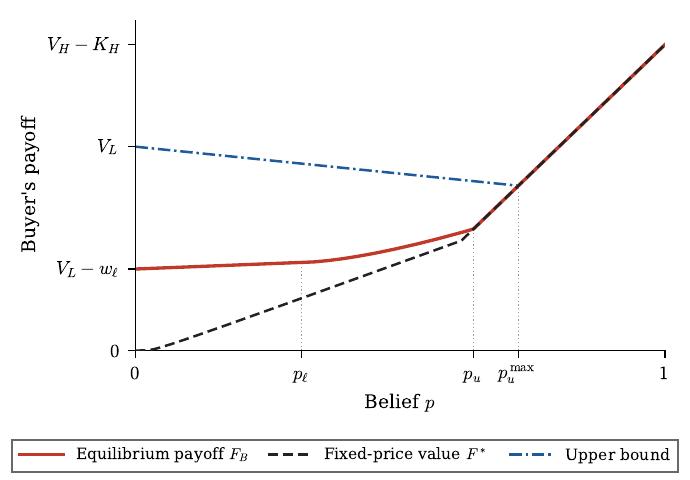}
\caption{The buyer's equilibrium payoff $F_B$ and her fixed-price value $F^*$ as functions of her belief, in the equilibrium of \Cref{con:fig-offer}. The payoff is linear in her belief below $p_\ell$, exceeds the fixed-price value at every belief below $p_u$, and equals it at and above $p_u$. Since $I_L<0$ at these parameters, the fixed-price value is also her payoff in the equilibrium associated with $(w_\ell,w_u)=(V_L,\overline w_u)$. The dash-dotted curve is her payoff in the equilibrium associated with $(0,0)$. Parameters as in \Cref{con:fig-offer}.}
\label{cmp:fig-payoff}
\end{figure}

The strict gain from screening through prices arises despite the Coasian force described in \Cref{con:section}. During gradual bargaining, the buyer solves the same Bellman equation as in the fixed-price benchmark, but with a boundary condition determined by initial screening.

When $I_L<0$, the buyer remains inactive at beliefs $p\leq p_\ell^*$ in the benchmark. In the equilibrium that attains $F^*$, she offers $V_L$ at these beliefs. Acceptance gives her zero, and rejection takes her to $p_\ell^*$, where her continuation payoff is also zero. For any feasible pair with $w_u<\overline w_u$, initial screening yields a strictly positive payoff at beliefs $0<p<p_\ell$. The resulting gain at the lower boundary carries through the Bellman equation to higher beliefs. \Cref{cmp:fig-payoff} plots her payoff and her fixed-price value in the equilibrium of \Cref{con:fig-offer}.

When $I_L\geq 0$, the buyer acquires information at full intensity at all beliefs below $p_u^*$ in the benchmark. In the equilibrium that attains $F^*$, she offers $V_L-I_L$ at these beliefs. If the low-type seller accepts, the buyer receives $I_L$, the payoff she would earn by acquiring information until revelation conditional on low quality. If the seller rejects, bargaining proceeds directly to the deadlock at $p_u^*$, without gradual bargaining. The buyer's expected payoff below $p_u^*$ is then $(1-p)I_L+pI_H$, exactly her fixed-price value. In contrast, in an equilibrium in the family with $0<w_\ell<w_u$, the buyer makes an initial offer strictly below $V_L-I_L$. Acceptance gives her more than $I_L$, while rejection raises her belief to $p_\ell$ and is followed by gradual bargaining. The higher payoff at the lower boundary again translates into a higher continuation payoff during gradual bargaining and raises the upper boundary at which the buyer becomes indifferent between continuing to bargain and making the pooling offer.

Every equilibrium in the family is monotone, so monotonicity does not select among them in continuous time. It does in discrete time. \Cref{dt:section} states the condition for the game in which the buyer makes one offer per period and shows that, as the time between offers vanishes, her payoff in every monotone equilibrium converges to her payoff in the equilibrium associated with $(0,0)$, which exceeds her fixed-price value at every belief below its upper boundary. The difference comes from the pooling offer at the deadlock. In continuous time, the buyer's belief stays constant while the low-type seller waits for this offer. In discrete time, her belief moves after each rejection, and he can expect the offer only if his payoff is lower at some belief than at a less favorable one. The deadlock itself remains in the selected equilibrium: the buyer keeps her offer at zero, and her belief stays constant.

The buyer's gain in this equilibrium exceeds what a single screening offer would give her. Suppose that she can make one screening offer at date zero and only the pooling offer afterwards. After a rejection she is then in the fixed-price benchmark and makes the pooling offer immediately at every belief above $p_u^*$, so the low-type seller accepts a screening offer only with a probability such that rejection takes her belief to at most $p_u^*$. Her payoff at a belief $p$ is therefore at most her payoff from the pooling offer plus $K_H\max\{0,1-p/p_u^*\}$, and she obtains this payoff by offering zero. Her payoff in the equilibrium associated with $(0,0)$ is the same expression with the upper boundary of this equilibrium in place of $p_u^*$, and this boundary is strictly above $p_u^*$. The offer of zero remains outstanding at the deadlock, and the low-type seller keeps accepting it. The buyer therefore continues to acquire information at beliefs at which she would make the pooling offer in the benchmark, and rejection of her initial offer raises her belief further. This comparison depends on the equilibrium. When $w_\ell>0$, the buyer's payoff at beliefs close to zero is close to $V_L-w_\ell$, and her payoff from a single screening offer is close to $V_L$.

Our result provides an explanation for why bargaining often takes place while the buyer conducts due diligence. If screening through prices yielded no additional value, the buyer could earn the same payoff by acquiring information or waiting for public news and making the pooling offer once she is sufficiently confident about the quality of the asset. The inability to commit to future offers may explain why bargaining takes place, but it leaves open the question of what the buyer gains from bargaining while she acquires information. Our model shows that by making screening offers before uncertainty is resolved, the buyer can learn from the seller's responses and earn strictly more than she could by relying on information acquisition alone.

\section{The Source of the Strict Gain}\label{gain:section}
This section examines why the buyer gains strictly from screening through prices.

\subsection{Brownian News}\label{ext:brownian}
Public news and due diligence are distinct sources of information, and they lead to different predictions about what the buyer gains from bargaining. With public news, modeled as Brownian news in \citet{daley2020bargaining}, the buyer's payoff equals her fixed-price value in the unique stationary equilibrium in which the seller's value function is nondecreasing, and the low-type seller receives the gains from allowing the buyer to screen through prices. With due diligence, modeled here as conclusive revelations, the buyer can earn strictly more than her fixed-price value (\Cref{cmp:strict-family}).

The two sources differ in whether a low-quality asset can generate favorable information. Consider the acquisition of a startup, as in the motivating example of \citet{daley2020bargaining}. Public news about sales, customer adoption, or product performance arrives as the startup operates independently. Even a low-quality startup may have a strong quarter and receive a higher offer as a result. Due diligence, by contrast, can conclusively resolve uncertainty about specific attributes of the asset, such as whether the startup owns a patent on its core technology. If the startup does not own the patent, due diligence cannot establish that it does.

To see how this difference affects bargaining, consider the belief $p_\ell$ reached after rejection of the initial screening offer in our construction. The low-type seller's continuation payoff is flat below $p_\ell$ and rises above it. With Brownian news, favorable news at $p_\ell$ would induce a higher offer, while unfavorable news would leave the seller's payoff unchanged. Over an interval of length $h$, his expected gain from favorable news is of order $\sqrt{h}$, while his cost of discounting is of order $h$. For sufficiently small $h$, he strictly prefers to wait.

With conclusive revelations, the low-type seller cannot receive a favorable revelation. If his quality is revealed while he waits, he trades at zero. Over an interval of length $h$, the probability of revelation is of order $h$, as is the change in belief if bargaining continues without a revelation. The increase in the offer he can obtain by waiting can therefore balance the risk of revelation and the cost of discounting. The low-type seller can be indifferent at $p_\ell$ even though his continuation payoff has a kink there, and this indifference sustains the initial screening from which the buyer's gain arises. The difference in predictions persists when the intensity of information acquisition is exogenous: \Cref{ext:imposed} shows that the buyer can gain strictly from screening through prices even when she must acquire information at full intensity. \Cref{ext:noisy} indicates that the buyer's strict gain also persists when a low-quality asset generates favorable information at a small rate.

The prediction for Brownian news also holds when the buyer herself controls the Brownian information. Suppose that due diligence also produces inconclusive evidence: while the buyer acquires information at intensity $a_t$, both players observe, in addition to a revelation, a signal $Y$ with
\[
  \mathrm dY_t=\phi\,a_t\one_{\{\theta=H\}}\,\mathrm dt+\sqrt{a_t}\,\mathrm dB_t,
\]
where $B$ is a standard Brownian motion and $\phi>0$. The signal stops when the buyer stops acquiring information, and the flow cost remains $ca_t$. Let $F_\phi^*$ denote the fixed-price value in this model. The Online Appendix defines equilibrium for this model.

\begin{proposition}\label{cmp:brownian}
Suppose that \Cref{con:regular-regime} holds. For every $\phi>0$, the model with the Brownian component has a monotone equilibrium, and in every monotone equilibrium the buyer's payoff is $F_\phi^*(z)$ at every finite state $z$. As $\phi\to0$, $F_\phi^*$ converges uniformly to $F^*$, and from every belief below $p_u^*$ the joint distribution of the time and price of trade converges to that of the equilibrium in the family in which the buyer's payoff is $F^*$.
\end{proposition}

In monotone equilibria, the buyer's gain thus does not survive a Brownian component of any size, even though she controls it. The limit as the component vanishes is the equilibrium in which she earns the least, whereas without a Brownian component the selection in \Cref{cmp:section} gives the equilibrium in which she earns the most. Initial screening and the deadlock remain in this limit, and so does gradual bargaining when $I_L<0$.

\subsection{Imposed Full Intensity}\label{ext:imposed}

Our model differs from that of \citet{daley2020bargaining} in two respects. Information arrives as conclusive revelations rather than as Brownian news, and the buyer chooses the intensity of information acquisition, whereas their news arrives exogenously. The difference in predictions comes from the first respect and not from the second. Suppose that the buyer must acquire information at full intensity until trade, at flow cost $c$. Every equilibrium in the family remains an equilibrium, with the same payoffs and the same joint distribution of the time and price of trade.

In these equilibria, the buyer already acquires information at full intensity whenever bargaining takes time, and the initial screening offer takes no time and so incurs no cost. Imposing full intensity therefore leaves equilibrium play unchanged and removes some of the buyer's deviations. Since she can no longer remain inactive, her fixed-price value is weakly lower than $F^*$, and her gain from screening through prices is weakly larger.

\subsection{General Costs of Acquiring Information}
\label{sec:convex-verification}

With a linear cost, the buyer acquires information either at full intensity or not at all. The structure of the equilibria and their multiplicity do not depend on linearity. Suppose that the flow cost of intensity $a$ is $ca^2/2$, and consider equilibria of the form described in \Cref{con:section}, except that the buyer's intensity need not be full.

\begin{proposition}\label{ext:prop-quadratic}
The model with the quadratic cost has an equilibrium of this form with initial offer $w_\ell$ and offer $w_u$ at the deadlock for every pair of offers with $0\leq w_\ell\leq w_u$ in which each offer is below a strictly positive bound given in the Online Appendix. In these equilibria, the buyer's payoff at each belief is nonincreasing in $w_\ell$ and in $w_u$, and it exceeds her fixed-price value in this model at every belief in $(0,1)$ below the upper boundary.
\end{proposition}

In these equilibria, the buyer's intensity is nondecreasing in her payoff. It can rise or fall during gradual bargaining, and it is constant at the deadlock. The construction extends to strictly convex cost functions with zero marginal cost at zero.

\subsection{Inconclusive Signals}\label{ext:noisy}

The main analysis assumes that only a high-quality asset can generate a high-quality revelation. Suppose instead that, while the buyer acquires information at intensity $a$, a \emph{high signal} arrives at rate $a\lambda_H$ when quality is high and at rate $a\varepsilon$ when quality is low, where $\varepsilon>0$ is small. A low-quality revelation arrives at rate $a\lambda_L$, as before, and remains conclusive. A high signal is inconclusive and does not end bargaining: it multiplies the odds of high quality by $\lambda_H/\varepsilon$. In the absence of a high signal and of a revelation, the state falls at rate $a(\lambda_H-\lambda_L-\varepsilon)$.

For each feasible pair $(w_\ell,w_u)$ with $0<w_\ell<w_u<\overline w_u$ and every $\varepsilon$ below a strictly positive bound that depends on the pair, consider strategies with initial screening, gradual bargaining, and a deadlock, whose boundaries depend on $\varepsilon$. When both players follow these strategies, the buyer's Bellman equation and the low-type seller's indifference conditions continue to hold. As $\varepsilon\to0$, the lower and upper boundaries converge to $p_\ell$ and $p_u$, the buyer's payoff under these strategies converges to her payoff in the equilibrium associated with $(w_\ell,w_u)$ at every belief, and the low-type seller's payoff converges to his payoff in that equilibrium at every belief other than $p_u$. Two properties of these equilibria are preserved. First, when both players follow these strategies, the buyer makes the pooling offer immediately after a high signal. She acquires information only during gradual bargaining and at the deadlock, and a high signal then takes the belief above the upper boundary. Second, the belief still rises during gradual bargaining. If the low-type seller rejects every screening offer, he now receives $K_H$ after a high signal, a prospect worth $\varepsilon K_H/(r+\lambda_L+\varepsilon)$ to him. Every screening offer is at least $w_\ell>0$, which exceeds this amount for small $\varepsilon$. His indifference between accepting and waiting then requires that the offer and the belief rise while bargaining continues, so he accepts at a rate that exceeds $\lambda_H-\lambda_L-\varepsilon$. In the equilibria in which an offer is zero, the amount $\varepsilon K_H/(r+\lambda_L+\varepsilon)$ takes the place of zero.

These properties indicate that the multiplicity of equilibria and the strict gain from screening through prices in \Cref{cmp:strict-family} do not require that a low-quality asset be unable to generate a high signal. The construction relies on how information arrives while bargaining continues. Over an interval of length $h$, the low-type seller receives a high signal with probability of order $h$, and otherwise the belief changes by an amount of order $h$, so the increase in the offer and the prospect of a high signal can still balance the risk of a low-quality revelation and the cost of discounting. With Brownian news, his expected gain from favorable news over such an interval is of order $\sqrt{h}$, as discussed in \Cref{ext:brownian}.

\section{Discussion}\label{ext:section}
This section examines the efficiency of bargaining and how bargaining outcomes change in two limits of the information technology.

\subsection{Bargaining and Efficiency}\label{cmp:welfare}

We now study how bargaining affects efficiency by comparing total surplus
with and without screening through prices. The effect depends on what
the buyer would do at the fixed price. If she would wait for a revelation,
screening through prices can accelerate trade with the low-type seller.
If she would remain inactive, screening can lead to trade that would
otherwise never occur. If she would purchase immediately at the fixed
price, however, the option to screen can make it worthwhile to continue
bargaining while acquiring information. In that case, bargaining can
delay trade that would otherwise occur immediately.

Consider an equilibrium $\Sigma$ in the family. The high-type seller earns zero, so total
surplus is the buyer's payoff plus the low-type seller's expected payoff.
Since trade generates gains at either quality, immediate trade is first
best. Thus
\begin{equation}\label{cmp:welfare-definition}
\begin{aligned}
\Pi^\Sigma(z)&=F_B^\Sigma(z)+(1-p(z))F_L^\Sigma(z),\\
\Pi^{\mathrm{FB}}(z)&=(1-p(z))V_L+p(z)(V_H-K_H).
\end{aligned}
\end{equation}
Let $\Pi^*(z)$ denote total surplus under the strategy of
\Cref{bench:value}, in which the buyer makes the pooling offer at and above $p_u^*$.
Let $p_u^\Sigma$ denote the upper belief boundary in equilibrium $\Sigma$.

\begin{proposition}\label{cmp:welfare-comparison}
Under \Cref{con:regular-regime}, for each such equilibrium and every
interior belief $p=p(z)$,
\[
\begin{aligned}
\Pi^\Sigma(z)&>\Pi^*(z)
    &&\text{if }p<p_u^*,\\
\Pi^\Sigma(z)&<\Pi^*(z)=\Pi^{\mathrm{FB}}(z)
    &&\text{if }p_u^*\leq p\leq p_u^\Sigma,\\
\Pi^\Sigma(z)&=\Pi^*(z)=\Pi^{\mathrm{FB}}(z)
    &&\text{if }p>p_u^\Sigma.
\end{aligned}
\]
\end{proposition}

\begin{figure}[t]
\centering
\includegraphics[width=0.62\textwidth]{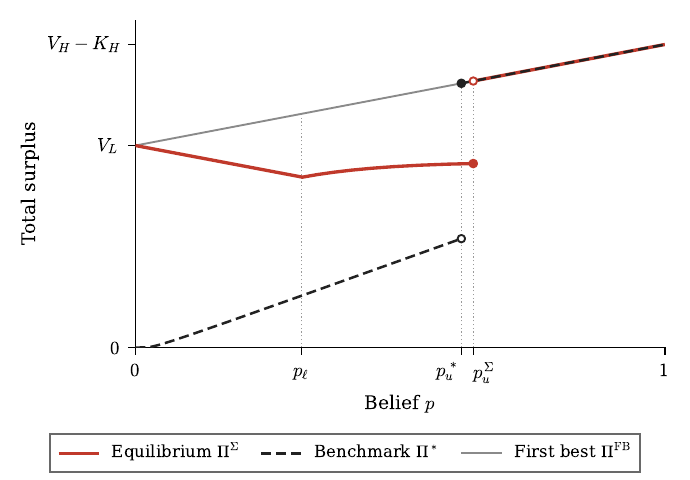}
\caption{Total surplus as a function of the buyer's belief: $\Pi^\Sigma$ in the equilibrium of \Cref{con:fig-offer}, $\Pi^*$ in the fixed-price benchmark, and the first-best total surplus $\Pi^{\mathrm{FB}}$. Below $p_u^*$, total surplus is higher in the equilibrium than in the benchmark. From $p_u^*$ to $p_u^\Sigma$, it is lower, and the benchmark attains the first best. Above $p_u^\Sigma$, both attain the first best. Filled circles mark the values at $p_u^*$ and $p_u^\Sigma$. Parameters as in \Cref{con:fig-offer}.}
\label{cmp:fig-surplus}
\end{figure}

Below $p_u^*$, the buyer's belief weakly falls in the absence of a
revelation, so she never makes the pooling offer in the benchmark.
The low-type seller receives zero, whether his quality is revealed or
the buyer remains inactive. In the equilibrium, he earns at least zero and the buyer at least $F^*(z)$, and at least one of them earns strictly more, so bargaining strictly increases total surplus.

At and above $p_u^*$, the buyer purchases immediately in the
benchmark. In the bargaining equilibrium, the high-type seller rejects
the screening offer whenever $p\leq p_u^\Sigma$. Trade is then
delayed with positive probability. Delay reduces the discounted gains from
trade, and the buyer incurs the cost of acquiring information, so bargaining strictly reduces total surplus.

Above $p_u^\Sigma$, the buyer makes the pooling offer
immediately in either case, and total surplus is the same. \Cref{cmp:fig-surplus} plots total surplus in the equilibrium of \Cref{con:fig-offer} and in the benchmark, together with the first-best total surplus.

\subsection{Arbitrarily Infrequent Revelation}\label{ext:slow}
Consider the limit as revelations become arbitrarily infrequent. With the cost of acquiring information fixed, acquiring information would eventually become unprofitable even conditional on high quality, so we let the revelation rates $\lambda_L$ and $\lambda_H$ and the cost $c$ fall to zero in fixed proportion. We hold the two offers fixed.

Let $\bar p=(K_H-V_L)/(V_H-V_L)$ denote the break-even belief, at which the buyer's payoff from the pooling offer is zero.

\begin{proposition}\label{ext:prop-slow}
Fix a pair of offers $(w_\ell,w_u)$ with $0\leq w_\ell\leq w_u<V_L$, and suppose that \Cref{con:regular-regime} holds along the sequence. In the equilibrium associated with this pair, both boundaries converge to $\bar p$. At every belief $p\in(0,\bar p)$, the buyer's payoff converges to $(V_L-w_\ell)(1-p/\bar p)$ and the low-type seller's payoff converges to $w_\ell$. At every belief $p>\bar p$, they converge to the payoffs from an immediate pooling offer.
\end{proposition}

In the limit, the low-type seller accepts the initial screening offer with a probability such that rejection takes the buyer's belief to $\bar p$. If $w_\ell>0$, the offer then rises at rate $r$ until it reaches $w_u$, with no trade in the meantime, and from then on the buyer makes the pooling offer at rate $rw_u/(K_H-w_u)$. The expected discount factor at the date of the pooling offer is $w_\ell/K_H$.

\begin{figure}[t]
\centering
\includegraphics[width=\textwidth]{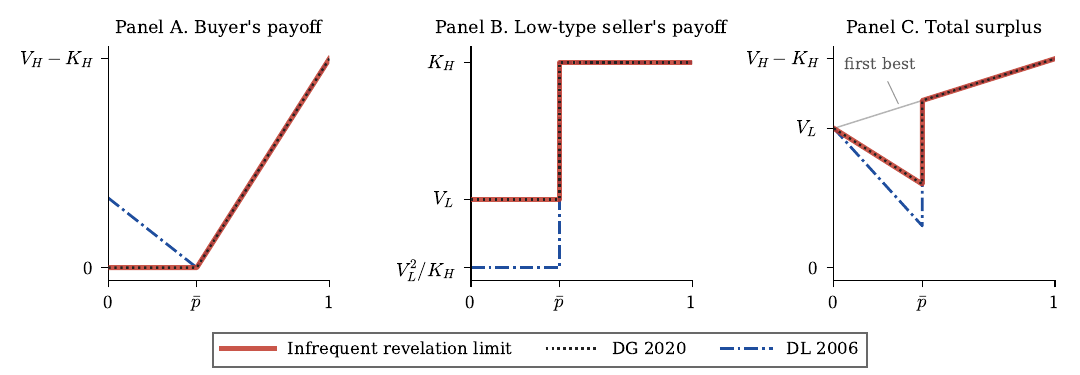}
\caption{Payoffs and total surplus in three limits. The solid curves show the limit of \Cref{ext:prop-slow} when $w_\ell$ approaches $V_L$. The dotted curves show the limit of \citet{daley2020bargaining} as Brownian news becomes completely uninformative (DG 2020), which coincides with it at every belief other than $\bar p$. The dash-dotted curves show the limit of \citet{deneckere2006bargaining} as the time between offers vanishes (DL 2006), which are the payoffs of \Cref{ext:prop-slow} at $w_\ell=V_L^2/K_H$. Parameters: $V_L=1$, $V_H=3.5$, and $K_H=2$.}
\label{ext:fig-slow}
\end{figure}

\Cref{ext:fig-slow} compares this limit with that of \citet{daley2020bargaining} as Brownian news becomes completely uninformative and that of \citet{deneckere2006bargaining} as the time between offers vanishes. When $w_\ell>0$, the three have the same form. Above $\bar p$, the pooling offer is immediate. Below $\bar p$, the low-type seller accepts an offer with a probability such that rejection takes the belief to $\bar p$, and the pooling offer follows after a delay that leaves him indifferent between accepting and waiting. The limits differ in the offer. In that of \citet{daley2020bargaining}, the offer is $V_L$ and the buyer's payoff below $\bar p$ is zero, as in the limit of \Cref{ext:prop-slow} when $w_\ell$ approaches $V_L$. In that of \citet{deneckere2006bargaining}, the offer is $V_L^2/K_H<V_L$, the buyer's payoff below $\bar p$ is strictly positive, the delay is longer as measured by the expected discount factor at the date of the pooling offer, and total surplus is lower; these are the payoffs of \Cref{ext:prop-slow} at $w_\ell=V_L^2/K_H$. The delay also arises differently. In those two limits it is a period in which no trade occurs. Here it consists of gradual bargaining and the deadlock, during which the low-type seller accepts at a positive rate and quality may be revealed, at rates that vanish only in the limit.

\subsection{A Common Revelation Rate}\label{ext:equal-rates}

The main analysis assumes $\lambda_L<\lambda_H$. Consider the limit as the two rates converge to a common rate $\lambda>0$, holding the other primitives and the two offers fixed. In the limit, quality is revealed at the same rate for both types, so the absence of a revelation is uninformative.

\begin{proposition}\label{ext:prop-equal-rates}
Fix a pair of offers $(w_\ell,w_u)$ with $0\leq w_\ell\leq w_u\leq(rV_L+c)/(r+\lambda)$ and $w_\ell\leq V_L$, let $\lambda_H=\lambda$ and $\lambda_L\to\lambda$, and suppose that \Cref{con:regular-regime} holds along the sequence. In the equilibrium associated with this pair, both boundaries converge to
\[
  p_0=\frac{r(K_H-V_L)+\lambda K_H-c}{r(V_H-V_L)+\lambda K_H},
\]
and at every belief $p>0$ the buyer's payoff converges to $pV_H+(1-p)V_L-K_H+(K_H-w_\ell)\max\{0,1-p/p_0\}$.
\end{proposition}

In the limit, from a belief below $p_0$, rejection of the initial screening offer takes the buyer's belief to $p_0$. If $w_\ell>0$, the offer then rises to $w_u$, and the low-type seller's acceptance rate converges to zero: the belief stays at $p_0$, and trade occurs only upon revelation. Once the offer reaches $w_u$, trade occurs only upon revelation or when the buyer makes the pooling offer.

The information technology in this limit, a revelation that arrives at the same rate for both types, is that of two models in which revelation is exogenous and costless. In the Poisson extension of \citet{daley2020bargaining}, the buyer observes Brownian news and a revelation of this kind. They construct an equilibrium in which the buyer earns her fixed-price value, and, as the Brownian component vanishes, this payoff converges to the larger of her payoff from waiting for a revelation and her payoff from the pooling offer. In \citet{fuchs2010bargaining}, an uninformed seller makes offers in discrete time to a privately informed buyer, and a Poisson event, which can represent the public revelation of the buyer's type, ends bargaining. They consider stationary equilibria in which, as the time between offers vanishes, no burst of trade occurs after the initial date, and they characterize the limit of these equilibria, in which the seller screens the buyer gradually. In our limit, acceptance concentrates in one mass, and the offer rises while the belief stays constant.

\section{Discrete Time}\label{dt:section}

This section studies a version of the model in which the buyer makes offers only at the dates $0,h,2h,\dots$, where $h>0$ is the time between offers. At each of these dates, the buyer chooses an offer $w\in[0,K_H]$ and an intensity $a\in[0,1]$, and the seller accepts or rejects. After a rejection, the buyer acquires information at intensity $a$ until the next date, at flow cost $ca$, and a revelation arrives at rate $a\lambda_\theta$ and ends bargaining as in \Cref{sec:model}. Payoffs are as in \Cref{sec:model}. An equilibrium of this game is a perfect Bayesian equilibrium: the buyer's belief follows Bayes' rule whenever possible, and it does not change with her own choices (no signaling what you don't know).

We call an equilibrium of this game \emph{monotone} if, for any two histories that end with a rejection after the same intensity and at which the buyer's beliefs after the rejection differ, the low-type seller's expected payoff after the rejection is weakly higher at the history with the higher belief. The two histories may be on or off the equilibrium path and may start from different initial beliefs. This is the condition of \Cref{sec:model}, stated for histories because strategies in discrete time need not depend on the belief alone.

\begin{theorem}\label{dt:limits}
Suppose that \Cref{con:regular-regime} holds.
\begin{enumerate}[label=(\roman*),ref=(\roman*)]
\item\label{dt:approx} For every feasible pair $(w_\ell,w_u)$ with $w_u<\overline w_u$, there are equilibria of the discrete-time game in which, as $h\to0$, the players' payoffs and the joint distribution of the time and price of trade converge to those of the equilibrium associated with $(w_\ell,w_u)$, at every belief other than $p_u$.
\item\label{dt:select} For every sufficiently small $h$, a monotone equilibrium exists. In every monotone equilibrium, the buyer's payoff at every belief converges, as $h\to0$, to her payoff in the equilibrium associated with $(0,0)$. At every belief in $(0,1)$ other than the upper boundary of this equilibrium, the low-type seller's payoff and the joint distribution of the time and price of trade also converge to those of this equilibrium.
\end{enumerate}
\end{theorem}

By part~\ref{dt:approx}, the multiplicity of equilibria and the buyer's gain are not features of continuous time. The limits of the buyer's equilibrium payoffs in the discrete-time game are exactly the payoffs in the interval of \Cref{cmp:bounds}.

Part~\ref{dt:select} is the selection described in \Cref{cmp:section}. The equilibria of part~\ref{dt:approx} with a positive offer at the deadlock are not monotone. In these equilibria, the low-type seller's payoff is close to $K_H$ at one belief and close to $w_u$ at a higher belief, and the distance between the two beliefs is of order $h^2$. The two beliefs coincide in the limit, and the limit, an equilibrium in the family, is monotone.

The Online Appendix also covers the feasible pairs with $w_u=\overline w_u$, and it shows that both parts of \Cref{dt:limits} hold for the timing in which the buyer can make the pooling offer immediately after a rejection, as in \Cref{model:histories}.

\section{Conclusion}
\label{sec:conclusion}

This paper studies a buyer who can acquire information about an asset while she bargains over its price. Her gain from screening through prices depends on how the information arrives. With conclusive revelations, a low-quality asset cannot generate favorable information, and the buyer can earn strictly more than her fixed-price value, even when she must acquire information at full intensity. With Brownian news, a low-quality asset can generate favorable news, and in the equilibrium of \citet{daley2020bargaining} the buyer's payoff equals her fixed-price value. The same holds in every monotone equilibrium of our model once her information has a Brownian component of any size. In contrast, \Cref{ext:noisy} indicates that her gain persists when a low-quality asset generates favorable information at a small rate. We leave open whether it persists when this rate is not small and, more generally, which information technologies allow the buyer to gain from screening.

Several other questions remain open. The first concerns equilibrium selection. In discrete time, monotonicity selects the buyer's highest equilibrium payoff as the time between offers vanishes. With a Brownian component, it selects her fixed-price value. We do not know which payoff it selects when the time between offers and the Brownian component are both small. The second concerns the discrete-time game without the restriction to monotone equilibria. Every equilibrium in the family is a limit of its equilibria, but not every limit of its equilibria is an equilibrium in the family, as an example in the Online Appendix shows. We do not know which limits can arise. This question is hard in general because discrete-time equilibria may behave irregularly on the equilibrium path. Such behavior is compatible with a continuous-time limit as long as the dates at which it occurs have measure zero in that limit.

Another question is what happens when the intensity of information acquisition, or even a revelation, is the buyer's private information. When revelations are private, the buyer's offers can signal what she has learned, and the multiplicity of equilibria may be even greater. When the intensity is private, the equilibria that we construct need not remain equilibria, and what equilibria then look like remains open.

\clearpage
\appendix
\section{Preliminaries}\label{app:prelim}

\Cref{con:regular-regime} holds throughout the Appendix, with one exception: in \Cref{app:slow,app:equal} the primitives vary and the assumption is imposed along the sequence. This section collects the notation and the results that several proofs use. \Cref{app:return} studies the equation that the buyer's payoff solves while she acquires information. \Cref{app:pair} gives the bound $\overline w_u$ and the boundaries of \Cref{con:section}, and it derives the properties of the buyer's payoff and her offer for the pairs of offers that the proofs treat first. \Cref{app:path-payoff} gives an identity for the buyer's payoff along an arbitrary path. \Cref{app:strategies} defines the strategies, and \Cref{app:sufficient} gives conditions under which they form an equilibrium. \Crefrange{app:benchmark-value}{app:extensions} contain the proofs. \Cref{verify:section,app:value} treat the pairs of offers with $0<w_\ell<w_u$ for which the buyer's payoff below $p_\ell$ is nondecreasing in her belief, and \Cref{all:section} constructs the equilibrium associated with every feasible pair and proves \Cref{cmp:bounds,cmp:strict-family}. The Online Appendix proves the remaining claims of \Cref{con:family}, which are part~\ref{con:class-unique} and the necessity of the condition in part~\ref{con:class-exist}, and it contains the proofs of \Cref{cmp:brownian,ext:prop-quadratic,dt:limits}.

\subsection{Notation}\label{app:notation}

We write
\[
 \Pi_H=V_H-K_H,\qquad B=K_H-V_L,\qquad V_\Delta=V_H-V_L,\qquad
 R_\theta=r+\lambda_\theta,\qquad \rho=\frac{R_L}{\lambda_\Delta},
\]
and let $\bar p=B/V_\Delta$ denote the break-even belief of \Cref{ext:slow}. By \eqref{bench:perpetual-values}, $R_LI_L=\lambda_LV_L-c$ and $R_HI_H=\lambda_H\Pi_H-c$, so $I_L<V_L$ and $I_H<\Pi_H$. Let $I(p)=(1-p)I_L+pI_H$ denote the buyer's expected payoff at belief $p$ from acquiring information at full intensity until revelation, and let $G(z)=V(z)-K_H$ denote her payoff from the pooling offer at state $z$.

A finite state is a state $z\in\R$. For a function $F$ of the state, $\widehat F$ denotes the same function of the belief, so that $F(z)=\widehat F(p(z))$. In particular, $\widehat G(p)=V_\Delta p-B$, which is zero at $\bar p$. A prime denotes the derivative with respect to the argument, which is the state for $F$ and the belief for $\widehat F$. Since $p'(z)=p(z)(1-p(z))$, we have $F'(z)=\widehat F'(p)\,p(1-p)$ at $p=p(z)$. We call a function on $\R$ \emph{piecewise continuously differentiable} if it is continuous and $\R$ is the union of finitely many closed intervals on each of which it is continuously differentiable. A state at which its one-sided derivatives differ is a \emph{kink}, and at a kink $F'$ denotes the left derivative. For a belief boundary $p_j$, with or without further marks, $\beta_j$ denotes the state at which the belief is $p_j$. For example, $p(\beta_\ell)=p_\ell$ and $p(\beta_u^*)=p_u^*$.

\subsection{The Return to Acquiring Information}\label{app:return}

For a function $F$ that has a derivative, or one-sided derivatives, at a finite state $z$, let
\begin{equation}\label{app:Psi}
 \Psi[F](z)=-c-\lambda_\Delta F'(z)
   +\lambda_L(1-p(z))\bigl[V_L-F(z)\bigr]
   +\lambda_Hp(z)\bigl[\Pi_H-F(z)\bigr].
\end{equation}
This is the first brace of the Bellman equation~\eqref{con:bellman}, with $F$ in place of $F_B$: the buyer's flow return from acquiring information at full intensity when her continuation payoff is $F$. For a constant $C\geq0$, let
\begin{equation}\label{app:fC}
 f_C(z)=I(p(z))+C(1-p(z))e^{-\rho z},
 \qquad\text{that is,}\qquad
 \widehat f_C(p)=I(p)+Cp^{-\rho}(1-p)^{1+\rho}.
\end{equation}
The first lemma shows that the functions $f_C$ solve $rF=\Psi[F]$ and evaluates $rF-\Psi[F]$ for the two other functions that the proofs use.

\begin{lemma}\label{app:lem-psi}
At every finite state $z$, with $p=p(z)$:
\begin{enumerate}[label=(\roman*),ref=(\roman*)]
\item\label{app:psi-affine} for constants $\kappa$ and $d$, the function $F(z)=\kappa+dp(z)$ satisfies
\begin{equation}\label{app:NM}
 rF(z)-\Psi[F](z)=N-Mp,\qquad
 N=R_L(\kappa-I_L),\quad
 M=\lambda_H\Pi_H-\lambda_LV_L-\lambda_\Delta\kappa-R_Hd;
\end{equation}
\item\label{app:psi-ode} $rf_C(z)=\Psi[f_C](z)$ for every $C\geq0$;
\item\label{app:psi-G} $\Psi[G](z)=-c+\lambda_L(1-p)K_H$, so $rG(z)-\Psi[G](z)$ is strictly increasing in $z$.
\end{enumerate}
\end{lemma}

\begin{proof}
Since $R_L+\lambda_\Delta=R_H$, the definition~\eqref{app:Psi} gives, for every $F$,
\begin{equation}\label{app:ode-form}
 rF-\Psi[F]=\lambda_\Delta F'+(R_L+\lambda_\Delta p)F
   +c-\lambda_LV_L-(\lambda_H\Pi_H-\lambda_LV_L)p .
\end{equation}

\ref{app:psi-affine} Substituting $F=\kappa+dp$ and $F'=dp(1-p)$ into \eqref{app:ode-form} gives $R_L\kappa+c-\lambda_LV_L-Mp$, and $R_L\kappa+c-\lambda_LV_L=N$ because $R_LI_L=\lambda_LV_L-c$.

\ref{app:psi-ode} For $\kappa=I_L$ and $d=I_H-I_L$, part~\ref{app:psi-affine} gives $N=0$ and $M=R_HI_H-R_LI_L-\lambda_\Delta I_L-R_H(I_H-I_L)=0$, so the function $I(p(z))$ satisfies $rF=\Psi[F]$. The function $h(z)=(1-p(z))e^{-\rho z}$ satisfies $h'=-(p+\rho)h$, so $\lambda_\Delta h'+(R_L+\lambda_\Delta p)h=0$ because $\lambda_\Delta\rho=R_L$. By \eqref{app:ode-form}, adding $Ch$ to $I(p(z))$ therefore leaves $rF-\Psi[F]$ equal to zero.

\ref{app:psi-G} We have $G'=V_\Delta p(1-p)$, $V_L-G=K_H-V_\Delta p$, and $\Pi_H-G=V_\Delta(1-p)$. Substituting into \eqref{app:Psi} gives
\[
 \Psi[G]=-c+(1-p)\bigl[-\lambda_\Delta V_\Delta p+\lambda_L(K_H-V_\Delta p)+\lambda_HV_\Delta p\bigr]
        =-c+\lambda_L(1-p)K_H .
\]
Hence $rG-\Psi[G]=r\widehat G(p)+c-\lambda_L(1-p)K_H$, which is strictly increasing in $p$.
\end{proof}

The second lemma is a property of convex functions that \Cref{app:lem-curve} uses to show that a belief boundary exists and is unique.

\begin{lemma}\label{app:lem-crossing}
Let $\varphi$ be a continuous convex function on an interval $[p_0,p_1]$, with $\varphi(p_0)>0>\varphi(p_1)$. Then $\varphi$ has exactly one zero $v$ in $(p_0,p_1)$, with $\varphi>0$ on $[p_0,v)$ and $\varphi<0$ on $(v,p_1]$. If $\varphi$ is differentiable at $v$, then $\varphi'(v)<0$.
\end{lemma}

\begin{proof}
Since $\varphi$ is continuous and $\varphi(p_0)>0>\varphi(p_1)$, it has a zero in $(p_0,p_1)$. Let $v$ be any zero of $\varphi$ in this interval. For $p_0\leq p<v$, convexity on $[p,p_1]$ and $\varphi(v)=0$ give $(p_1-v)\varphi(p)+(v-p)\varphi(p_1)\geq0$, that is,
\begin{equation}\label{app:convex-bound}
 \varphi(p)\geq-\frac{v-p}{p_1-v}\,\varphi(p_1)>0\qquad(p_0\leq p<v).
\end{equation}
Hence $\varphi>0$ on $[p_0,v)$. Since this holds for every zero $v$ in $(p_0,p_1)$, the zero is unique. On $(v,p_1]$, the function $\varphi$ is continuous, has no zero and is negative at $p_1$, so it is negative. If $\varphi$ is differentiable at $v$, dividing \eqref{app:convex-bound} by $v-p$ and letting $p\uparrow v$ gives $-\varphi'(v)\geq-\varphi(p_1)/(p_1-v)>0$.
\end{proof}

The third lemma describes the shape of $f_C$ and the belief at which it meets the buyer's payoff from the pooling offer.

\begin{lemma}\label{app:lem-curve}
Let $C\geq0$.
\begin{enumerate}[label=(\roman*),ref=(\roman*)]
\item\label{app:curve-derivative} At every finite state $z$,
$f_C'(z)=(1-p(z))\bigl[f_C(z)-I_L-(1+\rho)Ce^{-\rho z}\bigr]$.
\item\label{app:curve-convex} On $(0,1)$,
\begin{equation}\label{con:convexity}
 \widehat f_C'(p)=I_H-I_L-Cp^{-\rho-1}(1-p)^\rho(p+\rho),\qquad
 \widehat f_C''(p)=C\rho(1+\rho)p^{-\rho-2}(1-p)^{\rho-1}.
\end{equation}
Hence $\widehat f_C$ is convex, strictly if $C>0$, and $\widehat f_C(p)\to I_H$ as $p\to1$.
\item\label{app:curve-crossing} Suppose that $\widehat f_C(p_0)>\widehat G(p_0)$ for some $p_0\in(0,1)$. Then the equation $\widehat f_C(p)=\widehat G(p)$ has exactly one solution $p_u$ in $(p_0,1)$, and $\widehat f_C>\widehat G$ on $[p_0,p_u)$. At the state $\beta_u$,
\begin{equation}\label{con:upper-kink}
 f_C'(\beta_u)-G'(\beta_u)
   =\frac{-c+\lambda_L(1-p_u)K_H-r\widehat G(p_u)}{\lambda_\Delta}<0,
\end{equation}
and $rG(z)>\Psi[G](z)$ for every $z\geq\beta_u$.
\end{enumerate}
\end{lemma}

\begin{proof}
Parts~\ref{app:curve-derivative} and \ref{app:curve-convex} follow by differentiating \eqref{app:fC}.

\ref{app:curve-crossing} Let $\varphi=\widehat f_C-\widehat G$. By part~\ref{app:curve-convex}, $\varphi$ is convex and differentiable on $(0,1)$ and extends continuously to $p=1$, where $\varphi(1)=I_H-\Pi_H<0$. Since $\varphi(p_0)>0$, \Cref{app:lem-crossing} applies on the interval $[p_0,1]$: $\varphi$ has exactly one zero $p_u$ in $(p_0,1)$, $\varphi>0$ on $[p_0,p_u)$, and $\varphi'(p_u)<0$. Hence $f_C'(\beta_u)-G'(\beta_u)=\varphi'(p_u)\,p_u(1-p_u)<0$.

Since $f_C(\beta_u)=G(\beta_u)$, the definition~\eqref{app:Psi} gives $\Psi[f_C](\beta_u)-\Psi[G](\beta_u)=-\lambda_\Delta[f_C'(\beta_u)-G'(\beta_u)]$. By \Cref{app:lem-psi}\ref{app:psi-ode}, $\Psi[f_C](\beta_u)=rG(\beta_u)$, and by \Cref{app:lem-psi}\ref{app:psi-G}, $\Psi[G](\beta_u)=-c+\lambda_L(1-p_u)K_H$. This gives the equality in \eqref{con:upper-kink} and shows that $rG(\beta_u)>\Psi[G](\beta_u)$. The inequality extends to $z>\beta_u$ because $rG-\Psi[G]$ is increasing (\Cref{app:lem-psi}\ref{app:psi-G}).
\end{proof}

\subsection{The Boundaries, the Buyer's Payoff and Her Offer}\label{app:pair}

The bound $\overline w_u$ in \Cref{con:admissibility} is
\begin{equation}\label{app:wbar}
 \overline w_u=
 \begin{cases}
  V_L-I_L,& I_L\geq0,\\[2pt]
  V_L-I_L+I_L\Bigl(\dfrac{(1-p_u^*)\,p_\ell^*}{p_u^*\,(1-p_\ell^*)}\Bigr)^{\rho},& I_L<0,
 \end{cases}
\end{equation}
where $p_\ell^*$ and $p_u^*$ are the boundaries of the fixed-price benchmark in \Cref{bench:value}. For a feasible pair of offers $(w_\ell,w_u)$, the boundaries are
\begin{equation}\label{con:pu}
  p_u=\frac{rB+\lambda_HK_H-c-\lambda_\Delta w_u}{rV_\Delta+\lambda_HK_H-\lambda_\Delta w_u},
\end{equation}
and $p_\ell=p_u$ if $w_\ell=w_u$ and otherwise
\begin{equation}\label{con:pl}
  \frac{1-p_\ell}{p_\ell}=\frac{1-p_u}{p_u}\left(\frac{V_L-I_L-w_\ell}{V_L-I_L-w_u}\right)^{1/\rho}.
\end{equation}
Let $p_u^{\max}$ denote the belief in \eqref{con:pu} for $w_u=0$. \Cref{all:lem-wstar} shows that $0<\overline w_u<K_H$, that the belief in \eqref{con:pu} equals $p_u^*$ at $w_u=\overline w_u$ and is strictly decreasing in $w_u$ on $[0,\overline w_u]$, and that the base in \eqref{con:pl} is positive.

The proofs first treat the pairs of offers with $0<w_\ell<w_u$ for which the buyer's payoff below $p_\ell$ is nondecreasing in her belief, and they describe these pairs by two other parameters. Let $\kappa=V_L-w_\ell$ be the buyer's payoff when the low-type seller accepts her initial screening offer, and let $d$ be the slope with respect to the belief $p$ of her expected payoff $\kappa+dp$ below $p_\ell$. Let $\mathcal D$ denote the set of pairs $(\kappa,d)$ with $\kappa\geq 0$, $I_L<\kappa<V_L$ and $d\geq 0$ such that
\begin{equation}\label{con:p1}
  p_\ell=
  \frac{R_L(\kappa-I_L)}
       {\lambda_H\Pi_H-\lambda_L V_L-\lambda_\Delta\kappa-R_Hd}
\end{equation}
lies in $(0,1)$ and $\kappa+dp_\ell$ exceeds the buyer's payoff from making the pooling offer at $p_\ell$. The last condition ensures that the buyer prefers to continue bargaining after her initial screening offer is rejected. \Cref{all:existence} shows that the pairs in $\mathcal D$ give the feasible pairs of offers with $0<w_\ell<w_u$ for which $d\geq0$, with the boundaries \eqref{con:pu} and \eqref{con:pl}.

Fix a pair $(\kappa,d)\in\mathcal D$, and let $N$ and $M$ be given by \eqref{app:NM}, so that the lower boundary~\eqref{con:p1} is $p_\ell=N/M$. Since $R_LI_L=\lambda_LV_L-c$ and $R_HI_H=\lambda_H\Pi_H-c$, the definitions in \eqref{app:NM} give, for all $\kappa$ and $d$,
\begin{equation}\label{app:M-alt}
 M=R_H(I_H-I_L-d)-\lambda_\Delta(\kappa-I_L),\qquad M-N=R_H(I_H-\kappa-d).
\end{equation}
For a pair in $\mathcal D$, $\kappa>I_L$ and $p_\ell\in(0,1)$, so $M>N>0$, and \eqref{app:M-alt} gives $\kappa+d<I_H$. Let
\begin{equation}\label{app:C}
 C=\frac{\kappa-I_L}{1+\rho}\,e^{\rho\beta_\ell}>0 .
\end{equation}
\Cref{con:properties}\ref{con:prop-matching} shows that the equation $\widehat f_C(p)=\widehat G(p)$ has exactly one solution $p_u$ in $(p_\ell,1)$. Define
\begin{equation}\label{app:FB}
 F_B(z)=
 \begin{cases}
  \kappa+dp(z),& z<\beta_\ell,\\
  f_C(z),& \beta_\ell\leq z\leq\beta_u,\\
  G(z),& z>\beta_u,
 \end{cases}
 \qquad
 W(z)=
 \begin{cases}
  V_L-\kappa,& z<\beta_\ell,\\
  V_L-I_L-(1+\rho)Ce^{-\rho z},& \beta_\ell\leq z\leq\beta_u,\\
  K_H,& z>\beta_u,
 \end{cases}
\end{equation}
and let $w_\ell=V_L-\kappa$ and $w_u=W(\beta_u)$. These are the buyer's payoff and her offer in the equilibrium that \Cref{verify:section} constructs for $(\kappa,d)$. By \eqref{app:C}, for $\beta_\ell\leq z\leq\beta_u$ they can also be written as
\begin{equation}\label{ext:eq-branches}
 W(z)=V_L-I_L-(\kappa-I_L)e^{-\rho(z-\beta_\ell)},\qquad
 F_B(z)=I(p(z))+\frac{\kappa-I_L}{1+\rho}\,(1-p(z))\,e^{-\rho(z-\beta_\ell)} .
\end{equation}
The next lemma gives the properties of $F_B$ and $W$ that the proofs use.

\begin{lemma}\label{con:properties}
For every pair $(\kappa,d)\in\mathcal D$:
\begin{enumerate}[label=(\roman*),ref=(\roman*)]
\item\label{con:prop-matching} The function $f_C$ satisfies
\begin{equation}\label{con:lower-matching}
 f_C(\beta_\ell)=\kappa+dp_\ell,\qquad f_C'(\beta_\ell)=dp_\ell(1-p_\ell),
\end{equation}
and the equation $\widehat f_C(p)=\widehat G(p)$ has exactly one solution $p_u$ in $(p_\ell,1)$.
\item\label{con:prop-payoff} The function $F_B$ is piecewise continuously differentiable, with no kink other than $\beta_u$. It is nondecreasing, strictly increasing on $[\beta_\ell,\infty)$, and satisfies $0\leq F_B<\Pi_H$, $F_B(z)>G(z)$ for $z<\beta_u$, and $F_B(z)=G(z)$ for $z\geq\beta_u$.
\item\label{con:prop-screening} For every $z\leq\beta_u$,
\begin{equation}\label{con:screening-identity}
 F_B'(z)+(1-p(z))\bigl[V_L-W(z)-F_B(z)\bigr]=0 .
\end{equation}
\item\label{con:prop-offer} The function $W$ is continuous on $(-\infty,\beta_u]$, and on $[\beta_\ell,\beta_u]$ it is continuously differentiable with
\begin{equation}\label{con:offer-derivative}
 W'(z)=\rho(1+\rho)Ce^{-\rho z}>0 .
\end{equation}
At $\beta_\ell$, this is the right derivative of $W$; the left derivative is zero. The offers at the two boundaries satisfy $0<w_\ell<w_u<K_H$ and
\begin{equation}\label{con:upper-offer}
 w_u=K_H-\frac{c+r\widehat G(p_u)-\lambda_L(1-p_u)K_H}{\lambda_\Delta(1-p_u)} .
\end{equation}
\item\label{con:prop-information} For every finite state $z$ and every $a\in[0,1]$, $a\Psi[F_B](z)\leq rF_B(z)$, with equality if $a=1$ and $\beta_\ell\leq z\leq\beta_u$.
\end{enumerate}
\end{lemma}

\begin{proof}
\ref{con:prop-matching} By \eqref{app:M-alt} and $R_H/\lambda_\Delta=1+\rho$, dividing $Mp_\ell=N$ by $\lambda_\Delta$ gives
\begin{equation}\label{app:pl-identity}
 (1+\rho)(I_H-I_L-d)\,p_\ell=(p_\ell+\rho)(\kappa-I_L).
\end{equation}
By \eqref{app:C}, $C(1-p_\ell)e^{-\rho\beta_\ell}=(\kappa-I_L)(1-p_\ell)/(1+\rho)$, so $f_C(\beta_\ell)=I(p_\ell)+(\kappa-I_L)(1-p_\ell)/(1+\rho)$, which equals $\kappa+dp_\ell$ by \eqref{app:pl-identity}. \Cref{app:lem-curve}\ref{app:curve-derivative} and $(1+\rho)Ce^{-\rho\beta_\ell}=\kappa-I_L$ then give $f_C'(\beta_\ell)=(1-p_\ell)[\kappa+dp_\ell-I_L-(\kappa-I_L)]=dp_\ell(1-p_\ell)$. A pair in $\mathcal D$ satisfies $\kappa+dp_\ell>\widehat G(p_\ell)$, so \Cref{app:lem-curve}\ref{app:curve-crossing} applies with $p_0=p_\ell$ and gives $p_u$.

\ref{con:prop-payoff} The function $\kappa+dp(z)$ has derivative $dp(1-p)$, so, by \eqref{con:lower-matching}, $F_B$ and its derivative are continuous at $\beta_\ell$, and $F_B$ is continuous at $\beta_u$ by the definition of $p_u$. Below $\beta_\ell$, $F_B$ is nonnegative and nondecreasing because $\kappa\geq0$ and $d\geq0$. By \eqref{con:lower-matching}, $\widehat f_C'(p_\ell)=d\geq0$, and $\widehat f_C$ is strictly convex by \Cref{app:lem-curve}\ref{app:curve-convex}, so $F_B$ is strictly increasing on $[\beta_\ell,\beta_u]$. Above $\beta_u$, $F_B=G$ is strictly increasing with limit $\Pi_H$. By \Cref{app:lem-curve}\ref{app:curve-crossing}, $F_B>G$ on $[\beta_\ell,\beta_u)$. For $p\leq p_\ell$, the affine function $\kappa+dp-\widehat G(p)$ is positive at $p=0$, where it equals $\kappa+B$, and at $p=p_\ell$, by the definition of $\mathcal D$. Hence $F_B>G$ below $\beta_\ell$ as well.

\ref{con:prop-screening} Below $\beta_\ell$, $F_B'=dp(1-p)$ and $V_L-W-F_B=-dp$. On $[\beta_\ell,\beta_u]$, $V_L-W(z)-F_B(z)=I_L+(1+\rho)Ce^{-\rho z}-f_C(z)$, and \eqref{con:screening-identity} is \Cref{app:lem-curve}\ref{app:curve-derivative}.

\ref{con:prop-offer} By \eqref{app:C}, $W(\beta_\ell)=V_L-I_L-(\kappa-I_L)=w_\ell$, so $W$ is continuous at $\beta_\ell$, and \eqref{con:offer-derivative} follows from \eqref{app:FB}. Hence $w_u>w_\ell$, and $w_\ell>0$ because $\kappa<V_L$. Since $G'(z)=(1-p(z))[G(z)+B]$ and $V_L+B=K_H$, subtracting this equation from \eqref{con:screening-identity} at $z=\beta_u$, where $F_B=G$, gives $F_B'(\beta_u)-G'(\beta_u)=(1-p_u)(w_u-K_H)$. With \eqref{con:upper-kink}, this gives $w_u<K_H$ and \eqref{con:upper-offer}.

\ref{con:prop-information} Below $\beta_\ell$, \Cref{app:lem-psi}\ref{app:psi-affine} and $M=N/p_\ell$ give
\begin{equation}\label{con:lower-slack}
 rF_B(z)-\Psi[F_B](z)=N\Bigl(1-\frac{p(z)}{p_\ell}\Bigr)\geq0 .
\end{equation}
On $[\beta_\ell,\beta_u]$ the difference $rF_B-\Psi[F_B]$ is zero by \Cref{app:lem-psi}\ref{app:psi-ode}, and above $\beta_u$ it is positive by \Cref{app:lem-curve}\ref{app:curve-crossing}. Since $F_B\geq0$, we conclude that $rF_B-a\Psi[F_B]=a(rF_B-\Psi[F_B])+(1-a)rF_B\geq0$ for every $a\in[0,1]$.
\end{proof}

\subsection{The Buyer's Payoff along a Path}\label{app:path-payoff}

Fix a finite state $z$, a path $x=(w,a)$, and a nondecreasing, right-continuous function $Q:[0,\infty)\to[0,\infty)$, and set $Q_{0-}=0$. Let $t^P=\inf\{t\geq0:w_t=K_H\}$ be the first date at which the offer on the path is the pooling offer, with $t^P=\infty$ if there is no such date. Suppose that, starting from state $z$ along $x$, the high-type seller rejects every screening offer and the low-type seller has accepted a screening offer by date $t<t^P$ with probability $1-e^{-Q_t}$, independently of revelations. In the fixed-price benchmark the buyer makes no screening offer, and this subsection applies with $Q=0$.

By \eqref{model:logbayes}, the state just before the seller's response at date $t\leq t^P$ and the state just after rejection at date $t<t^P$ are
\begin{equation}\label{verify:posterior}
 Z_t^-=z-\lambda_\Delta A_t+Q_{t-},\qquad Z_t=z-\lambda_\Delta A_t+Q_t .
\end{equation}
The probability that trade has not occurred after the seller's response at date $t$ is
\begin{equation}\label{app:D}
 D_t=(1-p(z))e^{-\lambda_LA_t-Q_t}+p(z)e^{-\lambda_HA_t},
\end{equation}
and by \eqref{verify:posterior} its two terms are
\begin{equation}\label{app:bayes}
 (1-p(z))e^{-\lambda_LA_t-Q_t}=(1-p(Z_t))D_t,\qquad p(z)e^{-\lambda_HA_t}=p(Z_t)D_t .
\end{equation}
The buyer's expected discounted payoff from trade up to and including that response, net of the cost of acquiring information, is
\begin{equation}\label{app:U}
\begin{aligned}
 U_t={}&(1-p(z))\int_{[0,t]}e^{-rs-\lambda_LA_s}(V_L-w_s)\,\mathrm d\bigl(1-e^{-Q_s}\bigr)\\
 &+\int_0^te^{-rs}D_sa_s\bigl\{(1-p(Z_s))\lambda_LV_L+p(Z_s)\lambda_H\Pi_H-c\bigr\}\,\mathrm ds .
\end{aligned}
\end{equation}
The first term is her payoff from accepted screening offers. The second is her payoff from revelations net of the cost: if trade has not occurred by date $s$, her belief is $p(Z_s)$, a revelation of quality $\theta$ arrives at rate $a_s\lambda_\theta$, and she pays the flow cost $ca_s$. Let $D_{t-}$ and $U_{t-}$ denote left limits, with $D_{0-}=1$ and $U_{0-}=0$, let $\Delta Q_s=Q_s-Q_{s-}$, and let $Q^c$ denote the continuous part of $Q$.

Let $F$ be a function on $\R$. From state $z$ along $x$, the buyer's payoff is
\begin{enumerate}[label=(\alph*),ref=(\alph*)]
\item\label{app:plan-after} $U_t+e^{-rt}D_tG(Z_t)$, if she makes the pooling offer after the seller rejects the offer at date $t<t^P$;
\item\label{app:plan-at} $U_{t-}+e^{-rt}D_{t-}G(Z_t^-)$ with $t=t^P$, if $t^P<\infty$ and she follows the path until its pooling offer;
\item\label{app:plan-return} $U_t+e^{-rt}D_tF(Z_t)$, if she forgoes pooling after the seller rejects the offer at date $t<t^P$ and her continuation payoff from then on is $F(Z_t)$;
\item\label{app:plan-never} $\lim_{t\to\infty}U_t$, if $t^P=\infty$ and she follows the path forever.
\end{enumerate}
Before trade, the buyer observes only her own offers and intensities and the fact that trade has not occurred. Her own randomization is independent of quality, of the seller's response and of revelations. Conditional on its outcome, a deviation by the buyer from state $z$, with or without a return to her Markov strategy, is therefore a path $x$ and one of the alternatives~\ref{app:plan-after} to \ref{app:plan-never}, which she follows for as long as trade has not occurred. The payoff of the deviation is the average of the payoffs~\ref{app:plan-after} to \ref{app:plan-never} over the outcomes of her randomization.

For a function $F$ that has a derivative, or one-sided derivatives, at a finite state $v$, and for an offer $w$, let
\begin{equation}\label{verify:Gamma}
 \Gamma_w[F](v)=F'(v)+(1-p(v))\bigl[V_L-w-F(v)\bigr].
\end{equation}
With $F=F_B$ and $w=W(v)$, this is the second brace of the Bellman equation~\eqref{con:bellman}. The next lemma expresses the payoff~\ref{app:plan-return} in terms of $F(z)$, $\Psi[F]$, $\Gamma_w[F]$ and the jumps of $Q$.

\begin{lemma}\label{app:lem-identity}
Let $F$ be piecewise continuously differentiable. For every $t<t^P$,
\begin{equation}\label{app:identity}
\begin{aligned}
 U_t+e^{-rt}D_tF(Z_t)={}&F(z)
  +\int_0^te^{-rs}D_s\bigl\{a_s\Psi[F](Z_s)-rF(Z_s)\bigr\}\,\mathrm ds
  +\int_{[0,t]}e^{-rs}D_s\,\Gamma_{w_s}[F](Z_s)\,\mathrm dQ^c_s\\
 &+\sum_{s\leq t:\,\Delta Q_s>0}e^{-rs}D_{s-}
   \Bigl\{\Bigl(1-\frac{p(Z_s^-)}{p(Z_s)}\Bigr)(V_L-w_s)
          +\frac{p(Z_s^-)}{p(Z_s)}F(Z_s)-F(Z_s^-)\Bigr\}.
\end{aligned}
\end{equation}
\end{lemma}

\begin{proof}
The functions $Z$, $D$ and $U$ are right-continuous and of finite variation on compact intervals. By \eqref{verify:posterior}, \eqref{app:D}, \eqref{app:bayes} and \eqref{app:U}, their continuous parts satisfy
\begin{align*}
 \mathrm dZ^c_s&=\mathrm dQ^c_s-\lambda_\Delta a_s\,\mathrm ds,\\
 \mathrm dD^c_s&=-D_s\bigl\{\bigl[(1-p(Z_s))\lambda_L+p(Z_s)\lambda_H\bigr]a_s\,\mathrm ds+(1-p(Z_s))\,\mathrm dQ^c_s\bigr\},\\
 \mathrm dU^c_s&=e^{-rs}D_s\bigl\{(1-p(Z_s))(V_L-w_s)\,\mathrm dQ^c_s
   +a_s\bigl[(1-p(Z_s))\lambda_LV_L+p(Z_s)\lambda_H\Pi_H-c\bigr]\mathrm ds\bigr\},
\end{align*}
and they jump only at the dates $s$ with $\Delta Q_s>0$. At such a date, the second term of \eqref{app:D} is continuous, so \eqref{app:bayes} gives $D_s/D_{s-}=p(Z_s^-)/p(Z_s)$, and \eqref{app:U} gives $U_s-U_{s-}=e^{-rs}(V_L-w_s)(D_{s-}-D_s)$.

Suppose first that $F$ is continuously differentiable. The change-of-variables formula for functions of finite variation gives
\begin{align*}
 e^{-rt}D_tF(Z_t)-F(z)={}&\int_0^te^{-rs}\bigl\{-rD_sF(Z_s)\,\mathrm ds+F(Z_s)\,\mathrm dD^c_s+D_sF'(Z_s)\,\mathrm dZ^c_s\bigr\}\\
 &+\sum_{s\leq t:\,\Delta Q_s>0}e^{-rs}\bigl\{D_sF(Z_s)-D_{s-}F(Z_s^-)\bigr\}.
\end{align*}
The same formula holds for a piecewise continuously differentiable $F$, whichever value is assigned to $F'$ at a kink $v$, because $\int_0^t\one_{\{Z_s=v\}}\,\mathrm dZ^c_s=0$ for every $t$ \citep[Theorem~1]{bertoin2014local}. Adding $U_t$, substituting the three continuous parts, and collecting the terms in $\mathrm ds$, the terms in $\mathrm dQ^c_s$ and the jumps gives \eqref{app:identity}, by the definitions~\eqref{app:Psi} and \eqref{verify:Gamma}.
\end{proof}

The next lemma is the verification step of the proofs of \Cref{app:lem-sufficient,app:lem-benchmark}: under two conditions on $F$, none of the payoffs~\ref{app:plan-after} to~\ref{app:plan-never} exceeds $F(z)$.

\begin{lemma}\label{app:lem-bound}
Let $F$ be bounded and piecewise continuously differentiable. Suppose that
\begin{enumerate}[label=(\roman*),ref=(\roman*)]
\item\label{app:bound-state} $F(v)\geq G(v)$ and $a\Psi[F](v)\leq rF(v)$ for every finite state $v$ and every $a\in[0,1]$;
\item\label{app:bound-path} $\Gamma_{w_s}[F](Z_s)\leq0$ for $\mathrm dQ^c$-almost every $s<t^P$, and at every date $s<t^P$ with $\Delta Q_s>0$,
\[
 \Bigl(1-\frac{p(Z_s^-)}{p(Z_s)}\Bigr)(V_L-w_s)+\frac{p(Z_s^-)}{p(Z_s)}F(Z_s)\leq F(Z_s^-).
\]
\end{enumerate}
Then each of the payoffs~\ref{app:plan-after} to \ref{app:plan-never} is at most $F(z)$. If $Q=0$, hypothesis~\ref{app:bound-path} is empty.
\end{lemma}

\begin{proof}
By \eqref{app:identity} and the two hypotheses, $U_t+e^{-rt}D_tF(Z_t)$ is nonincreasing in $t$ on $[0,t^P)$ and at most $F(z)$. This bounds \ref{app:plan-return}, and it bounds \ref{app:plan-after} because $G\leq F$. If $0<t^P<\infty$, the left limit of $U_t+e^{-rt}D_tF(Z_t)$ at $t=t^P$ is $U_{t-}+e^{-rt}D_{t-}F(Z_t^-)$, and if $t^P=0$ this expression equals $F(z)$. Since $G\leq F$, this bounds \ref{app:plan-at}. If $t^P=\infty$, then $U_t\leq F(z)-e^{-rt}D_tF(Z_t)$ for every $t$, and the last term vanishes as $t\to\infty$ because $F$ is bounded. This bounds \ref{app:plan-never}.
\end{proof}

\subsection{The Strategies}\label{app:strategies}

Throughout this subsection and the next, $\beta_\ell\leq\beta_u$ are finite states, $0<w_\ell\leq w_u<K_H$, and $W$ is a function on $\R$ such that
\begin{equation}\label{app:W-shape}
\begin{gathered}
 W(z)=w_\ell\ \text{ for }z\leq\beta_\ell,\qquad W(z)=K_H\ \text{ for }z>\beta_u,\\
 W\text{ is continuous and strictly increasing on }[\beta_\ell,\beta_u],\text{ with }W(\beta_u)=w_u .
\end{gathered}
\end{equation}
By \Cref{con:properties}\ref{con:prop-offer}, the offer $W$ of a pair in $\mathcal D$ has this form, with $\beta_\ell<\beta_u$. The case $\beta_\ell=\beta_u$, in which $w_\ell=w_u$, is used in the proofs of \Cref{app:lem-minimum,con:family}, and \Cref{all:lem-zero} extends the results of this subsection and the next to $w_\ell=0$. We define strategies in which the buyer offers $W(z)$ at state $z$ and call them the strategies generated by $W$.

\paragraph{The seller.} For a screening offer $w$, let
\begin{equation}\label{verify:target}
 b(w)=
 \begin{cases}
  -\infty,& 0\leq w<w_\ell,\\
  W^{-1}(w),& w_\ell\leq w\leq w_u,\\
  \beta_u,& w_u<w<K_H,
 \end{cases}
\end{equation}
where $W^{-1}$ is the inverse of $W$ on $[\beta_\ell,\beta_u]$. The function $b$ is nondecreasing, and on $[w_\ell,K_H)$ it is continuous, with $\beta_\ell\leq b(w)\leq\beta_u$ and $W(b(w))=\min\{w,w_u\}$. For a finite state $z$ and a path $x=(w,a)$ with first pooling date $t^P$, let
\begin{equation}\label{verify:regulator}
 Q_t=\max\Bigl\{0,\ \sup\bigl\{b(w_s)-z+\lambda_\Delta A_s:\ s\leq t,\ s<t^P,\ w_s\geq w_\ell\bigr\}\Bigr\},\qquad Q_{0-}=0,
\end{equation}
where the supremum of the empty set is $-\infty$, and let
\begin{equation}\label{verify:cdfs}
 S_t^L(z,x)=1-e^{-Q_t},\qquad S_t^H(z,x)=0 .
\end{equation}
Thus the high-type seller rejects every screening offer. By \eqref{model:logbayes}, the states along $x$ are those in \eqref{verify:posterior}, and the setting of \Cref{app:path-payoff} applies. The next lemma shows that this strategy has the properties that \Cref{sec:model} requires and describes the state after a rejection and the dates at which the low-type seller accepts.

\begin{lemma}\label{verify:response-lemma}
For every finite state $z$ and every path $x$:
\begin{enumerate}[label=(\roman*),ref=(\roman*)]
\item\label{verify:resp-regular} The function $Q$ is nondecreasing, right-continuous and finite, and $Q_t$ depends on the path only through $(w_s,A_s)_{s\leq t}$. For every $t$, the maps $(z,x)\mapsto S_t^\theta(z,x)$ are universally measurable with respect to $\mathcal B(\R)\otimes\mathcal H_t$, and they satisfy the Markov property~\eqref{model:restart}.
\item\label{verify:resp-update} For every $t<t^P$,
\begin{equation}\label{verify:atom-update}
 Z_t=\max\{Z_t^-,b(w_t)\}.
\end{equation}
\item\label{verify:resp-carrier} At every date $t<t^P$ with $\Delta Q_t>0$, and at $\mathrm dQ^c$-almost every date $t$, we have $w_t\geq w_\ell$ and $Z_t=b(w_t)$. At such a date, $\beta_\ell\leq Z_t\leq\beta_u$ and $W(Z_t)\leq w_t$.
\end{enumerate}
\end{lemma}

\begin{proof}
Let $g(s)=b(w_s)-z+\lambda_\Delta A_s$ at the dates $s<t^P$ with $w_s\geq w_\ell$, and $g(s)=-\infty$ at all other dates. Then $Q_t=\max\{0,\sup_{s\leq t}g(s)\}$ and, for $t<t'$,
\begin{equation}\label{app:running-max}
 Q_{t'}=\max\Bigl\{Q_t,\ \sup_{t<s\leq t'}g(s)\Bigr\}.
\end{equation}

\ref{verify:resp-regular} The function $Q$ is nondecreasing, $Q_t$ depends on the path only through $(w_s,A_s)_{s\leq t}$, and $Q_t\leq\max\{0,\beta_u-z+\lambda_\Delta t\}$ because $b\leq\beta_u$ and $A_s\leq s$. To see that $Q$ is right-continuous at a date $t<t^P$, suppose first that $w_t<w_\ell$. Since $w$ is right-continuous, $g=-\infty$ on an interval $[t,t+h)$, and $Q$ is constant there by \eqref{app:running-max}. Suppose next that $w_t\geq w_\ell$. Since $b$ is continuous on $[w_\ell,K_H)$ and $A$ is continuous, $g(s_n)\to g(t)\leq Q_t$ along every sequence $s_n\downarrow t$ with $w_{s_n}\geq w_\ell$, and \eqref{app:running-max} gives $Q_s\to Q_t$ as $s\downarrow t$. On $[t^P,\infty)$, $Q$ is constant and equal to $Q_{t^P-}$.

For measurability, fix $t\geq0$ and $q\geq0$. Because $w$ is right-continuous and $A$ is continuous, the maps $(x,s)\mapsto w_s$ and $(x,s)\mapsto A_s$, restricted to $s\leq t$, are measurable with respect to $\mathcal H_t\otimes\mathcal B([0,t])$. For $t'\leq t$, let $E_{t'}$ be the set of pairs $(z,x)$ such that $b(w_s)-z+\lambda_\Delta A_s>q$ for some $s\leq t'$ with $w_\ell\leq w_s<K_H$, and let $E_{t'}^P$ be the set of pairs such that $w_s=K_H$ for some $s\leq t'$. Each is the projection on $(z,x)$ of a set in $\mathcal B(\R)\otimes\mathcal H_t\otimes\mathcal B([0,t])$ and is therefore universally measurable, by the measurable projection theorem. Since $w$ is right-continuous, $E_{t'}^P$ is the event $t^P\leq t'$. Hence $Q_t>q$ if and only if $(z,x)\in E_{t'}\setminus E_{t'}^P$ for $t'=t$ or for some rational $t'<t$, and the event $Q_t>q$ is universally measurable.

For the Markov property, let $t<t^P$ and $s\geq0$. Since $Q_{t-}=\max\{0,\sup_{t'<t}g(t')\}$,
\begin{equation}\label{app:increment}
 Q_{t+s}-Q_{t-}=\max\Bigl\{0,\ \sup_{t\leq t'\leq t+s}g(t')-Q_{t-}\Bigr\}.
\end{equation}
By \eqref{verify:posterior}, $g(t')-Q_{t-}=b(w_{t'})-Z_t^-+\lambda_\Delta(A_{t'}-A_t)$ at the dates $t'\geq t$ at which $g$ is finite. The right side of \eqref{app:increment} is therefore the value at date $s$ of \eqref{verify:regulator} for the state $Z_t^-$ and the path $x|_t$. This is \eqref{model:restart} for $\theta=L$, and for $\theta=H$ both sides of \eqref{model:restart} are zero.

\ref{verify:resp-update} With $s=0$, \eqref{app:increment} gives $\Delta Q_t=\max\{0,b(w_t)-Z_t^-\}$, where $b(w_t)=-\infty$ if $w_t<w_\ell$. Since $Z_t=Z_t^-+\Delta Q_t$, this is \eqref{verify:atom-update}.

\ref{verify:resp-carrier} If $\Delta Q_t>0$, then $Z_t=b(w_t)>Z_t^-$ by \eqref{verify:atom-update}, so $w_t\geq w_\ell$. Consider now the measure $\mathrm dQ^c$. The dates at which $w$ or $Q$ is discontinuous are countable, and $Q$ is constant on $[t^P,\infty)$, so both sets have measure zero. Let $t<t^P$ be a date at which $w$ and $Q$ are continuous. If $w_t<w_\ell$, then $g=-\infty$ near $t$, and $Q$ is constant near $t$ by \eqref{app:running-max}. If $w_t\geq w_\ell$ and $Z_t>b(w_t)$, that is, $Q_t>g(t)$, then $g(s)\to g(t)$ as $s\to t$ along dates with $w_s\geq w_\ell$, so the supremum of $g$ over a neighborhood of $t$ is strictly below $Q_t$. Since $Q$ is continuous at $t$, \eqref{app:running-max} then shows that $Q$ is constant on a neighborhood of $t$. The dates near which $Q$ is constant form an open set of measure zero. Since $Z_t\geq b(w_t)$ by \eqref{verify:atom-update}, $\mathrm dQ^c$-almost every date therefore satisfies $w_t\geq w_\ell$ and $Z_t=b(w_t)$. At a date with $w_t\geq w_\ell$ and $Z_t=b(w_t)$, the properties of $b$ stated after \eqref{verify:target} give $\beta_\ell\leq Z_t\leq\beta_u$ and $W(Z_t)=\min\{w_t,w_u\}\leq w_t$.
\end{proof}

\paragraph{The buyer.} At finite states, the buyer's Markov strategy consists of $W$ and
\begin{equation}\label{app:buyer-strategy}
 a(z)=\one_{\{z\leq\beta_u\}},\qquad
 \mu(z,w)=\mu_u\one_{\{z=\beta_u\}},\qquad
 \mu_u=\frac{R_Lw_u}{K_H-w_u},
\end{equation}
\begin{equation}\label{verify:eta}
 \eta(z',w)=
 \begin{cases}
  1,& z'>\beta_u,\\
  (w-w_u)/(K_H-w_u),& z'=\beta_u\text{ and }w_u<w<K_H,\\
  0,&\text{otherwise}.
 \end{cases}
\end{equation}
The functions $W$, $a$, $\mu$ and $\eta$ are Borel, as \Cref{sec:model} requires of a Markov strategy. For a pair in $\mathcal D$, $\mu_u$ is the rate in \eqref{con:deadlock-rates}. For $\beta_\ell\leq z\leq\beta_u$, the path $x^z=(w^z,a^z)$ and the date $t_u(z)$ at which its offer reaches $w_u$ are
\begin{equation}\label{verify:price-path}
 w_t^z=\min\{W(z)e^{R_Lt},w_u\},\qquad a_t^z=1,\qquad
 t_u(z)=\frac1{R_L}\log\frac{w_u}{W(z)} .
\end{equation}
For $z<\beta_\ell$, the path is $x^z=x^{\beta_\ell}$. For $z>\beta_u$, $w_t^z=K_H$ and $a_t^z=0$, so the buyer makes the pooling offer immediately.

\paragraph{Known quality.} At $z=-\infty$, the buyer offers zero, acquires no information, and never makes the pooling offer. The low-type seller accepts every screening offer, the high-type seller rejects every screening offer, and the state remains $-\infty$ after a rejection. The payoffs are $F_B(-\infty)=V_L$ and $F_L(-\infty)=F_H(-\infty)=0$. At $z=+\infty$, the buyer makes the pooling offer. Both types reject every screening offer, after which the state remains $+\infty$ and the buyer makes the pooling offer immediately. The payoffs are $F_B(+\infty)=\Pi_H$, $F_L(+\infty)=K_H$ and $F_H(+\infty)=0$.

\paragraph{Law of play.} Conditional on low quality, the seller accepts a screening offer at the first date at which $Q_t$ reaches an exponential random variable with mean one. Conditional on quality $\theta$, the revelation arrives at the first date at which $\lambda_\theta A_t$ reaches another exponential random variable with mean one, independent of the first. Together with the buyer's pooling decisions, these two random variables determine the time and the price of trade, both when the players follow their strategies and after every deviation by the buyer.

The next lemma describes the state and the seller's acceptance along the path $x^z$.

\begin{lemma}\label{app:lem-path}
Let $z\leq\beta_u$ be a finite state and $z_0=\max\{z,\beta_\ell\}$. Along the path $x^z$ from state $z$, for every $t\geq0$,
\begin{equation}\label{app:path-state}
 Z_t=b(w_t^z),\qquad Q_t=Z_t-z+\lambda_\Delta t .
\end{equation}
Hence $w_t^z=W(Z_t)$ and $x^z|_t=x^{Z_t}$ at every date. The state $Z_t$ is continuous and nondecreasing in $t$; it equals $z_0$ at date $0$ and $\beta_u$ from date $t_u(z_0)$ on. The low-type seller accepts the offer at date $0$ with probability $1-e^{z-z_0}$, and $Q$ has no jump at any later date.
\end{lemma}

\begin{proof}
Since $W(z)=W(z_0)$, the offer $w_t^z=\min\{W(z_0)e^{R_Lt},w_u\}$ is continuous and nondecreasing in $t$, with values in $[w_\ell,w_u]$. Hence $b(w_t^z)=W^{-1}(w_t^z)$ is continuous and nondecreasing in $t$; it equals $z_0$ at $t=0$ and $\beta_u$ for $t\geq t_u(z_0)$. The expression $b(w_s^z)-z+\lambda_\Delta s$ in \eqref{verify:regulator} is therefore nonnegative and nondecreasing in $s$, so $Q_t=b(w_t^z)-z+\lambda_\Delta t$, and \eqref{verify:posterior} gives $Z_t=b(w_t^z)$. In particular, $Q_0=z_0-z$. Finally, $w_{t+s}^z=\min\{w_t^ze^{R_Ls},w_u\}=\min\{W(Z_t)e^{R_Ls},w_u\}=w_s^{Z_t}$ for every $s\geq0$.
\end{proof}

\subsection{Sufficient Conditions for an Equilibrium}\label{app:sufficient}

The proofs of \Cref{app:lem-family,app:lem-minimum} verify the three conditions of the next lemma for a candidate $F$ for the buyer's payoff, and the proof of \Cref{ext:prop-quadratic} verifies their counterparts for the quadratic cost.

\begin{lemma}\label{app:lem-sufficient}
Let $\beta_\ell$, $\beta_u$, $w_\ell$, $w_u$ and $W$ be as in \Cref{app:strategies}, and let $F$ be a bounded, piecewise continuously differentiable function with no kink other than $\beta_u$. Suppose that
\begin{enumerate}[label=(E\arabic*),ref=(E\arabic*)]
\item\label{app:E1} $F(z)\geq G(z)$ for every finite state $z$, with equality for $z\geq\beta_u$;
\item\label{app:E2} $a\Psi[F](z)\leq rF(z)$ for every finite state $z$ and every $a\in[0,1]$, with equality for $a=1$ and $\beta_\ell\leq z\leq\beta_u$;
\item\label{app:E3} $\Gamma_{W(z)}[F](z)=0$ for every $z\leq\beta_u$.
\end{enumerate}
Then the strategies generated by $W$ form an equilibrium, and at every finite state $z$ the payoffs are $F_B(z)=F(z)$, $F_L(z)=W(z)$ and $F_H(z)=0$.
\end{lemma}

\begin{proof}
The proof has three steps. Step 1 shows that the seller's strategy is optimal and gives him the payoffs $W$ and $0$; Step 2 shows that no deviation gives the buyer more than $F$; Step 3 shows that her payoff is $F$ and verifies the remaining requirements of \Cref{model:equilibriumdef}.

\emph{Step 1: the seller.} Fix a finite state $z\leq\beta_u$, let $t_u=t_u(\max\{z,\beta_\ell\})$, and consider the path $x^z$ when the seller rejects every screening offer. By \Cref{app:lem-path}, the state after each rejection is at most $\beta_u$, and it equals $\beta_u$ exactly at the dates $t\geq t_u$. By \eqref{app:buyer-strategy} and \eqref{verify:eta}, the buyer therefore makes the pooling offer at rate $\mu_u$ from date $t_u$ on and not before. Conditional on low quality, a revelation arrives at rate $\lambda_L$ and leads to trade at the price zero. Let $Y(s)$ denote the low-type seller's expected payoff if he accepts the offer at date $s\in[0,\infty)$ unless the pooling offer or a revelation has arrived, and let $Y(\infty)$ denote his expected payoff if he never accepts. Then
\[
 Y(s)=e^{-R_Ls-\mu_u(s-t_u)^+}\,w_s^z
      +\int_{t_u}^{\max\{s,t_u\}}\mu_u\,e^{-R_Lt-\mu_u(t-t_u)}K_H\,\mathrm dt .
\]
For $s\leq t_u$, the integral is zero and $w_s^z=W(z)e^{R_Ls}$, so $Y(s)=W(z)$. For $s>t_u$, $w_s^z=w_u$ and $\mu_uK_H=(R_L+\mu_u)w_u$ by \eqref{app:buyer-strategy}, so $Y(s)=w_ue^{-R_Lt_u}=W(z)$, and letting $s\to\infty$ gives $Y(\infty)=W(z)$. Before trade the seller observes only the path. A cumulative acceptance process $\widetilde S$ in \eqref{model:selleroptimal} is therefore a distribution over acceptance dates in $[0,\infty]$, and its payoff is the average of $Y$ under this distribution. Hence the supremum in \eqref{model:selleroptimal} for $\theta=L$ is $W(z)$, and $S^L$ attains it. For $z>\beta_u$, the buyer makes the pooling offer immediately and the low-type seller receives $K_H=W(z)$. For $\theta=H$, every screening offer is below $K_H$, and the pooling offer and a revelation lead to trade at $K_H$, so the supremum in \eqref{model:selleroptimal} is zero and $S^H=0$ attains it. Thus $F_L=W$ and $F_H=0$ at finite states.

Consider now a screening offer $w$ made at a finite state $z$ with any intensity, possibly after a deviation by the buyer. By \eqref{verify:atom-update}, the state after rejection is $z'=\max\{z,b(w)\}$. By \eqref{model:nodevalues}, the continuation payoffs at the pooling decision are
\[
 \widetilde F_L(z',w)=\eta(z',w)K_H+(1-\eta(z',w))W(z'),\qquad \widetilde F_H(z',w)=0 .
\]
The high-type seller rejects, which is optimal because $w<K_H$. For the low-type seller, we claim that
\begin{equation}\label{app:seller-comparison}
 \widetilde F_L(z',w)\geq w,\qquad\text{with equality if }z'=b(w).
\end{equation}
If $z'>\beta_u$, then $\eta(z',w)=1$ and $\widetilde F_L(z',w)=K_H>w$. If $z'=\beta_u$ and $w>w_u$, then \eqref{verify:eta} gives $\widetilde F_L(z',w)=w_u+\eta(\beta_u,w)(K_H-w_u)=w$. In every other case, $z'\leq\beta_u$, $w\leq w_u$ and $\eta(z',w)=0$, so $\widetilde F_L(z',w)=W(z')$. Then $W(z')\geq w_\ell>w$ if $w<w_\ell$, and $W(z')\geq W(b(w))=w$ if $w\geq w_\ell$, because $z'\geq b(w)$. This proves \eqref{app:seller-comparison}. By \eqref{verify:atom-update}, the low-type seller accepts $w$ with positive probability only if $z'=b(w)>z$, and by \eqref{app:seller-comparison} he is then indifferent between accepting and rejecting. In every case rejecting is optimal for him. By \Cref{verify:response-lemma}\ref{verify:resp-carrier}, acceptance at a positive rate along a path also occurs only at dates with $Z_t=b(w_t)$. The seller's strategy is therefore optimal at every history.

\emph{Step 2: the buyer's deviations.} Fix a finite state $z$ and a path $x$, and let $Q$ be given by \eqref{verify:regulator}. We verify the hypotheses of \Cref{app:lem-bound}. Hypothesis~\ref{app:bound-state} holds by \ref{app:E1} and \ref{app:E2}. For hypothesis~\ref{app:bound-path}, \Cref{verify:response-lemma}\ref{verify:resp-carrier} shows that at $\mathrm dQ^c$-almost every date $s$ we have $Z_s\leq\beta_u$ and $w_s\geq W(Z_s)$, so \ref{app:E3} gives
\begin{equation}\label{verify:screening-slack}
 \Gamma_{w_s}[F](Z_s)=-(1-p(Z_s))\bigl(w_s-W(Z_s)\bigr)\leq0 .
\end{equation}
\Cref{verify:response-lemma}\ref{verify:resp-carrier} also shows that, at a date $s$ with $\Delta Q_s>0$, the states $v=Z_s^-$ and $v'=Z_s$ and the offer $w=w_s$ satisfy $v<v'$, $\beta_\ell\leq v'\leq\beta_u$ and $w\geq W(v')$. For such $v$, $v'$ and $w$ we show that
\begin{equation}\label{verify:atom-bound}
 \Bigl(1-\frac{p(v)}{p(v')}\Bigr)(V_L-w)+\frac{p(v)}{p(v')}F(v')\leq F(v),
\end{equation}
with equality if $w=W(v')$ and $W$ is constant on $[v,v']$. Since the derivative of $1/p(y)$ is $-(1-p(y))/p(y)$, \ref{app:E3} is equivalent to
\[
 \frac{\mathrm d}{\mathrm dy}\,\frac{F(y)}{p(y)}=\bigl(V_L-W(y)\bigr)\frac{\mathrm d}{\mathrm dy}\,\frac1{p(y)}\qquad(y\leq\beta_u).
\]
Integrating from $v$ to $v'$, and using that $1/p$ is decreasing and that $W(y)\leq W(v')$ for $y\leq v'$, we obtain
\[
 \frac{F(v')}{p(v')}-\frac{F(v)}{p(v)}
 =\int_v^{v'}\bigl(V_L-W(y)\bigr)\,\mathrm d\Bigl(\frac1{p(y)}\Bigr)
 \leq\bigl(V_L-W(v')\bigr)\Bigl(\frac1{p(v')}-\frac1{p(v)}\Bigr),
\]
with equality if $W$ is constant on $[v,v']$. Multiplying by $p(v)$ gives \eqref{verify:atom-bound} for $w=W(v')$, and a higher offer $w$ lowers its left side. By \Cref{app:lem-bound}, each of the payoffs~\ref{app:plan-after} to \ref{app:plan-never} is at most $F(z)$. Hence every deviation from $z$ gives the buyer at most $F(z)$ when her continuation payoff at a return to her Markov strategy is given by $F$. With $t=0$ in \ref{app:plan-return}, this includes the inequality for a single screening offer in \Cref{model:equilibrium}.

\emph{Step 3: payoffs and the remaining requirements.} Let $z\leq\beta_u$ be a finite state. By \Cref{app:lem-path}, along $x^z$ we have $a_s^z=1$, $\beta_\ell\leq Z_s\leq\beta_u$ and $w_s^z=W(Z_s)$ at every date, and $Q$ jumps at most at date $0$, when $z<\beta_\ell$, in which case $Z_0=\beta_\ell$ and $W$ is constant on $[z,\beta_\ell]$. By \ref{app:E2}, \ref{app:E3} and the case of equality in \eqref{verify:atom-bound}, every term on the right side of \eqref{app:identity} other than $F(z)$ is zero, so $U_t+e^{-rt}D_tF(Z_t)=F(z)$ for every $t$. The buyer makes the pooling offer only after a rejection at a date $t\geq t_u$, with $t_u$ as in Step 1, when $Z_t=\beta_u$ and $G(Z_t)=F(Z_t)$ by \ref{app:E1}. Whatever this date, her payoff~\ref{app:plan-after} is therefore $F(z)$. For $z>\beta_u$ she makes the pooling offer immediately and receives $G(z)=F(z)$. Hence $F_B=F$ at finite states, and Step 2 gives \eqref{model:buyeroptimal} and the inequality for a single screening offer. By induction on the number of deviations, a finite sequence of deviations, each followed by a return to her Markov strategy, also gives her at most $F_B(z)$. The pooling decision~\eqref{verify:eta} satisfies \eqref{model:clearingoptimal}: by \ref{app:E1}, $F_B\geq G$, and $\eta(z',w)>0$ only if $z'\geq\beta_u$, where $F_B(z')=G(z')$. Likewise, the pooling rate $\mu(z,w)$ in \eqref{app:buyer-strategy} is positive only at the state $\beta_u$, where $F_B=G$ by \ref{app:E1}.

The remaining requirements hold by construction. The seller's strategy is universally measurable and satisfies \eqref{model:restart} by \Cref{verify:response-lemma}\ref{verify:resp-regular}, the states~\eqref{verify:posterior} follow from Bayes' rule, and the law of play is the one described in \Cref{app:strategies}. By \Cref{app:lem-path}, $(w_t^z,a_t^z)=(W(Z_t^-),a(Z_t^-))$ and $x^z|_t=x^{Z_t^-}$ for every $t$, and after a rejection at date $t$ the rest of the path $x^z$ is the path $x^{Z_t}$, on which no acceptance occurs at its first date. The rest of the path therefore gives the payoffs $F_B(Z_t)$, $F_L(Z_t)$ and $F_H(Z_t)$. Along $x^z$, the buyer makes the pooling offer at date $t_u$ plus an exponential time with rate $\mu_u$.

At the state $-\infty$, the buyer obtains $V_L$, the most she can obtain from an asset of low quality. The low-type seller's continuation payoff after a rejection is zero, so he cannot gain by rejecting an offer, and the high-type seller cannot gain by accepting a screening offer. At the state $+\infty$, the buyer obtains $\Pi_H$, and no deviation gives her more, because the seller accepts no offer below $K_H$. Each type of seller rejects every screening offer there because the pooling offer follows immediately.
\end{proof}

\section{Proofs for the Fixed-Price Benchmark}\label{app:benchmark-value}

In the benchmark the buyer makes no screening offer. From a finite state $z$, a strategy is a randomization over an intensity path $a$ and a date $t\in[0,\infty]$ at which she makes the pooling offer if no revelation has arrived, where $t=\infty$ means that she never makes it. In the notation of \Cref{app:path-payoff} with $Q=0$, the state at date $s$ is $Z_s=z-\lambda_\Delta A_s$, and her payoff is $U_t+e^{-rt}D_tG(Z_t)$ if $t<\infty$ and $\lim_{s\to\infty}U_s$ if $t=\infty$. These are the payoffs~\ref{app:plan-after} and \ref{app:plan-never}. We state a candidate for the fixed-price value that solves $rF=\Psi[F]$ at the states at which the buyer acquires information, and we verify it with \Cref{app:lem-bound}.

\begin{lemma}\label{app:lem-benchmark}
The strategy in \Cref{bench:value} is optimal with the belief $p_u^*$ defined in parts~\ref{app:bench-cheap} and \ref{app:bench-costly}, and the fixed-price value is the function $F^*$ defined there.
\begin{enumerate}[label=(\roman*),ref=(\roman*)]
\item\label{app:bench-cheap} If $I_L\geq0$, then
\[
 p_u^*=\frac{B+I_L}{V_\Delta-I_H+I_L},\qquad
 F^*(z)=
 \begin{cases}
  I(p(z)),& z\leq\beta_u^*,\\
  G(z),& z>\beta_u^*.
 \end{cases}
\]
\item\label{app:bench-costly} If $I_L<0$, then the pair $(\kappa,d)=(0,0)$ is in $\mathcal D$ and its lower boundary is $p_\ell^*$. The belief $p_u^*$ is its upper boundary, and $F^*$ is the function $F_B$ in \eqref{app:FB} for this pair.
\end{enumerate}
In both cases, $\bar p<p_u^*<1$. The function $F^*$ is piecewise continuously differentiable, with no kink other than $\beta_u^*$, and it satisfies $0\leq F^*<\Pi_H$, $F^*(z)>G(z)$ for $z<\beta_u^*$, and $F^*(z)=G(z)$ for $z\geq\beta_u^*$. For every finite state $z$ and every $a\in[0,1]$, $a\Psi[F^*](z)\leq rF^*(z)$, with equality if $a=1$ and either $I_L\geq0$ and $z\leq\beta_u^*$, or $I_L<0$ and $\beta_\ell^*\leq z\leq\beta_u^*$.
\end{lemma}

\begin{proof}
Let $F$ denote the function that the lemma asserts to be the fixed-price value. We first derive the properties of $F$ in each case and then verify that $F$ is the value.

\emph{The case $I_L\geq0$.} Since $I_L\geq0$ and $I_H>0$ (\Cref{con:regular-regime}), we have $I(\bar p)>0=\widehat G(\bar p)$. Since $I=\widehat f_0$, \Cref{app:lem-curve}\ref{app:curve-crossing} with $C=0$ and $p_0=\bar p$ shows that the equation $I(p)=\widehat G(p)$ has exactly one solution in $(\bar p,1)$. Because $I(p)-\widehat G(p)=B+I_L-(V_\Delta-I_H+I_L)p$, this solution is the belief $p_u^*$ of part~\ref{app:bench-cheap}, and the affine function $I-\widehat G$ is positive on $[0,p_u^*)$. Hence $F$ is continuous, $F(z)>G(z)$ for $z<\beta_u^*$, and $F(z)=G(z)$ for $z\geq\beta_u^*$. The bounds $0\leq F<\Pi_H$ hold because $0\leq I_L\leq I(p)\leq I_H<\Pi_H$ and because $0<G<\Pi_H$ at the states above $\beta_u^*$. By \Cref{app:lem-psi}\ref{app:psi-ode} with $C=0$, $rF=\Psi[F]$ on $(-\infty,\beta_u^*]$, and by \Cref{app:lem-curve}\ref{app:curve-crossing}, $rF>\Psi[F]$ on $(\beta_u^*,\infty)$. Since $F\geq0$, it follows that $rF-a\Psi[F]=a(rF-\Psi[F])+(1-a)rF\geq0$ for every $a\in[0,1]$.

\emph{The case $I_L<0$.} For $(\kappa,d)=(0,0)$, \eqref{app:NM} gives $N=-R_LI_L=c-\lambda_LV_L>0$ and $M=\lambda_H\Pi_H-\lambda_LV_L$, and \eqref{app:M-alt} gives $M-N=R_HI_H>0$. By \eqref{bench:abandonment-posterior}, the belief in \eqref{con:p1} is therefore $N/M=p_\ell^*\in(0,1)$. The second part of \Cref{con:regular-regime} states that $\widehat G(p_\ell^*)<0$. Since also $I_L<0<V_L$, the pair $(\kappa,d)=(0,0)$ is in $\mathcal D$, and its lower boundary is $p_\ell^*$. The properties of $F$ in the statement are those in \Cref{con:properties}\ref{con:prop-payoff} and \ref{con:prop-information}. By \Cref{con:properties}\ref{con:prop-matching} and \ref{con:prop-payoff}, $F(\beta_\ell^*)=0$ and $F$ is strictly increasing on $[\beta_\ell^*,\infty)$, so $G(\beta_u^*)=F(\beta_u^*)>0$, that is, $p_u^*>\bar p$.

\emph{Verification.} In both cases, $F$ is bounded and piecewise continuously differentiable, $F\geq G$, and $a\Psi[F]\leq rF$ at every finite state for every $a\in[0,1]$. By \Cref{app:lem-bound} with $Q=0$, the payoffs~\ref{app:plan-after} and \ref{app:plan-never} are at most $F(z)$ for every intensity path. Hence no strategy gives the buyer more than $F(z)$ from state $z$.

It remains to show that the strategy in \Cref{bench:value} gives her $F(z)$. For $z\geq\beta_u^*$, she makes the pooling offer immediately and obtains $G(z)=F(z)$. Let $z<\beta_u^*$. The state $Z_s=z-\lambda_\Delta A_s$ is nonincreasing in $s$, so it remains below $\beta_u^*$, the buyer never makes the pooling offer, and her payoff is $\lim_{t\to\infty}U_t$. At every date $s$, either $a_s=1$ and $rF(Z_s)=\Psi[F](Z_s)$, or $I_L<0$, $a_s=0$ and $Z_s\leq\beta_\ell^*$, in which case $F(Z_s)=0$. The integrand $a_s\Psi[F](Z_s)-rF(Z_s)$ in \eqref{app:identity} is therefore zero at every date, and with $Q=0$ the identity~\eqref{app:identity} reads $U_t+e^{-rt}D_tF(Z_t)=F(z)$ for every $t$. Since $F$ is bounded, $\lim_{t\to\infty}U_t=F(z)$. Hence $F$ is the fixed-price value $F^*$, and the strategy in \Cref{bench:value} is optimal.
\end{proof}

\begin{proof}[Proof of \Cref{bench:value}]
\Cref{app:lem-benchmark} gives a belief $p_u^*\in(\bar p,1)$ with which the strategy in the proposition is optimal.
\end{proof}

\section{Equilibria for the Pairs in $\mathcal D$}\label{verify:section}

\Cref{con:analytic-properties} describes the set $\mathcal D$ in closed form and shows that it is not empty. \Cref{app:proof-family} constructs an equilibrium for each pair in $\mathcal D$.

\subsection{The Set $\mathcal D$}\label{con:analytic-properties}

Let $N$ and $M$ be the functions of $(\kappa,d)$ in \eqref{app:NM}, so that $p_\ell=N/M$ in \eqref{con:p1}. Define
\begin{align}
 \gamma&=rV_\Delta-\lambda_\Delta\Pi_H+\lambda_HB+\lambda_LV_L,\notag\\
 J(\kappa)&=\lambda_\Delta\kappa^2+\gamma\kappa+cV_\Delta-\Pi_H(\lambda_HB+\lambda_LV_L),
 &\overline\kappa&=\frac{-\gamma+\sqrt{\gamma^2-4\lambda_\Delta J(0)}}{2\lambda_\Delta},
 \label{con:kappa-bound}\\
 \xi(\kappa)&=R_HB+\lambda_\Delta\kappa+\lambda_LV_L-c,
 &\overline d(\kappa)&=-\frac{J(\kappa)}{\xi(\kappa)}.
 \label{con:d-bound}
\end{align}

\begin{lemma}\label{con:explicit-bounds}
We have $J(0)<0$, so $\overline\kappa$ is the unique positive root of $J$, and $0<\overline\kappa<\Pi_H$. The function $\xi$ is positive on $[0,\infty)$. A pair $(\kappa,d)$ is in $\mathcal D$ if and only if
\begin{equation}\label{con:explicit-range}
 \kappa\geq0,\qquad I_L<\kappa<\min\{\overline\kappa,V_L\},\qquad 0\leq d<\overline d(\kappa).
\end{equation}
For every $\kappa$ that satisfies the first two conditions in \eqref{con:explicit-range}, $\overline d(\kappa)>0$ and
\begin{equation}\label{app:M-at-dbar}
 M=\frac{\xi(\kappa)+c+r\Pi_H}{\xi(\kappa)}\,N\qquad\text{at }d=\overline d(\kappa).
\end{equation}
\end{lemma}

\begin{proof}
Since $R_LI_L=\lambda_LV_L-c$ and $R_HI_H=\lambda_H\Pi_H-c$, we have $\lambda_H\Pi_H-\lambda_LV_L=R_HI_H-R_LI_L$, and \Cref{con:regular-regime} implies that this difference is positive: if $I_L<0$, because $I_H>0$, and if $I_L\geq0$, because $R_HI_H>R_HI_L\geq R_LI_L$. We show that
\begin{equation}\label{app:cost-bound}
 cV_\Delta<\Pi_H(\lambda_HB+\lambda_LV_L),
\end{equation}
which is the inequality $J(0)<0$. If $I_L<0$, the second part of \Cref{con:regular-regime} states that $\widehat G(p_\ell^*)<0$, that is, $p_\ell^*<\bar p$. By \eqref{bench:abandonment-posterior}, this inequality is $(c-\lambda_LV_L)V_\Delta<B(\lambda_H\Pi_H-\lambda_LV_L)$. Since $V_\Delta-B=\Pi_H$, this is \eqref{app:cost-bound}. If $I_L\geq0$, then $c\leq\lambda_LV_L$, so $cV_\Delta\leq\lambda_LV_L(\Pi_H+B)<\lambda_LV_L\Pi_H+\lambda_H\Pi_HB$, because $\lambda_LV_L<\lambda_H\Pi_H$. This is again \eqref{app:cost-bound}.

Since $1-\Pi_H/V_\Delta=B/V_\Delta$, \eqref{app:cost-bound} gives, for every $\kappa\geq0$,
\[
 \xi(\kappa)>R_HB+\lambda_\Delta\kappa+\lambda_LV_L-\frac{\Pi_H(\lambda_HB+\lambda_LV_L)}{V_\Delta}
 =rB+\lambda_\Delta\kappa+\frac{B(\lambda_HB+\lambda_LV_L)}{V_\Delta}>0 .
\]
The quadratic $J$ has a positive leading coefficient, $J(0)<0$, and a direct computation gives $J(\Pi_H)=V_\Delta(r\Pi_H+c)>0$. Hence $J$ has exactly one positive root, this root is $\overline\kappa$ and lies in $(0,\Pi_H)$, and $J<0$ on $[0,\overline\kappa)$ while $J\geq0$ on $[\overline\kappa,\infty)$. In particular, $\overline d(\kappa)>0$ for $0\leq\kappa<\overline\kappa$.

A direct computation from \eqref{app:NM}, \eqref{con:kappa-bound} and \eqref{con:d-bound} gives, for all $\kappa$ and $d$,
\begin{align}
 M(\kappa+B)-(V_\Delta-d)N&=-J(\kappa)-d\,\xi(\kappa),\label{con:lower-obstacle-identity}\\
 \xi(\kappa)V_\Delta+J(\kappa)&=(\kappa+B)\bigl[\xi(\kappa)+c+r\Pi_H\bigr].\label{app:xi-identity}
\end{align}
If $M\neq0$, the left side of \eqref{con:lower-obstacle-identity} equals $M[\kappa+dp_\ell-\widehat G(p_\ell)]$, because $\widehat G(p_\ell)=V_\Delta p_\ell-B$ and $Mp_\ell=N$. At $d=\overline d(\kappa)$, the right side of \eqref{con:lower-obstacle-identity} is zero, so $M(\kappa+B)=[V_\Delta-\overline d(\kappa)]N=[\xi(\kappa)V_\Delta+J(\kappa)]N/\xi(\kappa)$, and \eqref{app:xi-identity} gives \eqref{app:M-at-dbar}.

Suppose that $(\kappa,d)\in\mathcal D$. Then $\kappa\geq0$, $I_L<\kappa<V_L$, $d\geq0$, $M>0$ and $\kappa+dp_\ell>\widehat G(p_\ell)$, so \eqref{con:lower-obstacle-identity} gives $J(\kappa)+d\,\xi(\kappa)<0$. Since $d\geq0$ and $\xi(\kappa)>0$, it follows that $J(\kappa)<0$, hence $\kappa<\overline\kappa$, and that $d<\overline d(\kappa)$. This is \eqref{con:explicit-range}.

Conversely, suppose that \eqref{con:explicit-range} holds. Then $N>0$ because $\kappa>I_L$. By \eqref{app:M-at-dbar}, $M>N$ at $d=\overline d(\kappa)$, and $M$ is decreasing in $d$, so $M>N>0$ and $p_\ell\in(0,1)$. Since $d<\overline d(\kappa)$, the right side of \eqref{con:lower-obstacle-identity} is positive, so $\kappa+dp_\ell>\widehat G(p_\ell)$. Hence $(\kappa,d)\in\mathcal D$.
\end{proof}

\begin{lemma}\label{con:nonempty}
The set $\mathcal D$ is not empty. If $I_L<0$, it contains the pair $(\kappa,d)=(0,0)$. If $I_L\geq0$, it contains the pair $(\kappa,0)$ for every $\kappa>I_L$ sufficiently close to $I_L$.
\end{lemma}

\begin{proof}
If $I_L<0$, the pair $(\kappa,d)=(0,0)$ is in $\mathcal D$ by \Cref{app:lem-benchmark}\ref{app:bench-costly}. Suppose that $I_L\geq0$, and let $d=0$ and $\kappa\downarrow I_L$. By \eqref{app:NM} and \eqref{app:M-alt}, $N\to0$ and $M\to R_H(I_H-I_L)>0$, so $p_\ell=N/M$ lies in $(0,1)$ for $\kappa$ close to $I_L$, and $p_\ell\to0$. Hence $\kappa-\widehat G(p_\ell)\to I_L+B>0$. Since $0\leq I_L<V_L$, the remaining conditions in the definition of $\mathcal D$ also hold for $\kappa$ close to $I_L$.
\end{proof}

\subsection{The Equilibria}\label{app:proof-family}

The next lemma constructs the equilibrium of a pair in $\mathcal D$.

\begin{lemma}\label{app:lem-family}
For every pair $(\kappa,d)\in\mathcal D$, there exists an equilibrium of the form described in \Cref{con:section}, with the boundaries $p_\ell$ and $p_u$, the buyer's payoff $F_B$ and the offer $W$ of \Cref{app:pair}. At each finite state $z$, the seller's payoffs are $F_L(z)=W(z)$ and $F_H(z)=0$.
\end{lemma}

\begin{proof}
Fix a pair $(\kappa,d)\in\mathcal D$, and let $p_\ell$, $p_u$, $F_B$, $W$, $w_\ell$ and $w_u$ be as in \Cref{app:pair}. By \Cref{con:properties}\ref{con:prop-offer}, $0<w_\ell<w_u<K_H$ and $W$ has the form~\eqref{app:W-shape}, with $\beta_\ell<\beta_u$. By \Cref{con:properties}\ref{con:prop-payoff}, $F_B$ is bounded and piecewise continuously differentiable with no kink other than $\beta_u$, and it satisfies \ref{app:E1}. It satisfies \ref{app:E2} by \Cref{con:properties}\ref{con:prop-information}, and it satisfies \ref{app:E3} by \Cref{con:properties}\ref{con:prop-screening}, because $\Gamma_{W(z)}[F_B](z)$ is the left side of \eqref{con:screening-identity}. By \Cref{app:lem-sufficient}, the strategies generated by $W$ form an equilibrium in which, at every finite state $z$, the buyer's payoff is $F_B(z)$ and the seller's payoffs are $F_L(z)=W(z)$ and $F_H(z)=0$.

It remains to show that this equilibrium has the form described in \Cref{con:section}. The boundaries satisfy $0<p_\ell<p_u<1$, and by \eqref{verify:cdfs} the high-type seller rejects every screening offer.

\emph{Initial screening.} At a state $z<\beta_\ell$, the buyer offers $w_\ell$. By \Cref{app:lem-path}, the low-type seller accepts with probability $1-e^{z-\beta_\ell}$, and the state after a rejection is $\beta_\ell$.

\emph{Gradual bargaining.} Let $\beta_\ell\leq z<\beta_u$. By \eqref{app:buyer-strategy} and \eqref{verify:price-path}, the buyer acquires information at full intensity, and her offer $W(z)e^{R_Lt}$ rises until it reaches $w_u$ at date $t_u(z)$. By \Cref{app:lem-path}, the state at a date $t\leq t_u(z)$ satisfies $W(Z_t)=W(z)e^{R_Lt}$. Since $W$ is continuously differentiable on $[\beta_\ell,\beta_u]$ with $W'>0$ (\Cref{con:properties}\ref{con:prop-offer}), $Z_t$ is differentiable in $t$ with derivative $R_LW(Z_t)/W'(Z_t)>0$. By \eqref{app:path-state}, $Q_t=Z_t-z+\lambda_\Delta t$, so at date $t<t_u(z)$ the low-type seller accepts at the rate $q(Z_t)$, where
\begin{equation}\label{verify:q}
 q(v)=\lambda_\Delta+\frac{R_LW(v)}{W'(v)}>\lambda_\Delta\qquad(\beta_\ell\leq v<\beta_u).
\end{equation}
The belief rises until it reaches $p_u$ at date $t_u(z)$.

\emph{Bargaining deadlock.} By \Cref{app:lem-path}, the state is $\beta_u$ from date $t_u(z)$ on. The offer is then $w_u<K_H$, the buyer acquires information at full intensity, and she is indifferent between continuing to bargain and making the pooling offer because $F_B(\beta_u)=G(\beta_u)$. By \eqref{app:path-state}, $Q$ increases at rate $\lambda_\Delta$, so the low-type seller accepts at rate $\lambda_\Delta$, and by \eqref{app:buyer-strategy} the buyer makes the pooling offer at the rate $\mu_u$ in \eqref{con:deadlock-rates}. At a state above $\beta_u$, she makes the pooling offer immediately.
\end{proof}

\section{The Fixed-Price Value as a Lower Bound}\label{app:value}

The next lemma shows that the buyer earns at least her fixed-price value in every equilibrium, constructs an equilibrium in which she earns exactly this value, and shows that she earns more for every other pair in $\mathcal D$.

\begin{lemma}\label{app:lem-minimum}
In every equilibrium, the buyer's payoff is at least $F^*(z)$ at every finite state $z$, and there exists an equilibrium that attains $F^*(z)$ at every finite state. If $I_L<0$, this is the equilibrium of \Cref{app:lem-family} for $(\kappa,d)=(0,0)$; if $I_L\geq 0$, it is an equilibrium without gradual bargaining. In the equilibrium of \Cref{app:lem-family} for every other pair in $\mathcal D$, the upper boundary satisfies $p_u>p_u^*$, and the buyer's payoff satisfies $F_B(z)>F^*(z)$ if $0<p(z)<p_u$ and $F_B(z)=F^*(z)$ if $p_u\leq p(z)<1$.
\end{lemma}

\begin{proof}
The proof has three parts, one for each claim of the lemma.

\emph{Part 1: in every equilibrium, the buyer's payoff is at least $F^*$.} Fix an equilibrium and a finite state $z$. If $p(z)\geq p_u^*$, the buyer can make the pooling offer immediately. Both types accept it, and she obtains $G(z)$, which equals $F^*(z)$ by \Cref{app:lem-benchmark}. Suppose that $p(z)<p_u^*$, and let $a$ be the intensity path of the strategy in \Cref{bench:value} from state $z$, under which the buyer never makes the pooling offer. Consider the deviation in which she offers zero at every date, uses the intensity path $a$, and never makes the pooling offer. Fix the quality $\theta$ and the date $\tau^R\in[0,\infty]$ at which the revelation arrives along $a$. In the benchmark, the buyer's realized payoff is
\[
 e^{-r\tau^R}(V_\theta-K_\theta)-\int_0^{\tau^R}e^{-rs}ca_s\,\mathrm ds ,
\]
where $e^{-r\infty}=0$. Under the deviation, trade occurs at a date $\tau\leq\tau^R$: either the seller accepts the offer of zero, and the buyer receives $V_\theta$, or $\tau=\tau^R$ and she receives $V_\theta-K_\theta$. In both cases she pays the flow cost only until $\tau$. Since $V_\theta\geq V_\theta-K_\theta\geq0$, her realized payoff under the deviation is at least her realized payoff in the benchmark, whatever the seller's strategy. Taking expectations, the deviation gives her at least $F^*(z)$, and \eqref{model:buyeroptimal} gives $F_B(z)\geq F^*(z)$.

\emph{Part 2: an equilibrium that attains $F^*$.} If $I_L<0$, then by \Cref{app:lem-benchmark}\ref{app:bench-costly} the pair $(\kappa,d)=(0,0)$ is in $\mathcal D$ and $F^*$ is the function $F_B$ of this pair. By the proof of \Cref{app:lem-family}, this function is the buyer's payoff in the equilibrium of \Cref{app:lem-family} for $(\kappa,d)=(0,0)$.

Suppose that $I_L\geq0$. Let $\beta_\ell=\beta_u=\beta_u^*$ and $w_\ell=w_u=V_L-I_L$, and let $W(z)=V_L-I_L$ for $z\leq\beta_u^*$ and $W(z)=K_H$ for $z>\beta_u^*$. Since $R_L(V_L-I_L)=rV_L+c$ and $I_L\geq0$, we have $0<V_L-I_L\leq V_L<K_H$, so $W$ has the form~\eqref{app:W-shape}. We verify the hypotheses of \Cref{app:lem-sufficient} for $F=F^*$. By \Cref{app:lem-benchmark}, $F^*$ is bounded and piecewise continuously differentiable with no kink other than $\beta_u^*$, and it satisfies \ref{app:E1} and \ref{app:E2}. For $z\leq\beta_u^*$ and $p=p(z)$, the function $F^*(z)=I(p(z))$ has the derivative $(I_H-I_L)p(1-p)$, and $V_L-W(z)-F^*(z)=I_L-I(p)=-(I_H-I_L)p$. Hence $\Gamma_{W(z)}[F^*](z)=0$, which is \ref{app:E3}. By \Cref{app:lem-sufficient}, the strategies generated by $W$ form an equilibrium in which the buyer's payoff is $F^*$. By \Cref{app:lem-path}, from a state $z<\beta_u^*$ the low-type seller accepts the offer $V_L-I_L$ with probability $1-e^{z-\beta_u^*}$, and after a rejection the state is $\beta_u^*$ at every date. This equilibrium therefore consists of initial screening and a deadlock at $p_u^*$, without gradual bargaining. We refer to it as the equilibrium without gradual bargaining.

\emph{Part 3: the pairs in $\mathcal D$.} Fix a pair $(\kappa,d)\in\mathcal D$ other than $(0,0)$, and let $p_\ell$, $p_u$, $C$ and $F_B$ be as in \Cref{app:pair}. We show that
\begin{equation}\label{app:strict-below}
 F_B(z)>F^*(z)\qquad\text{for every finite state }z\leq\min\{\beta_u,\beta_u^*\}.
\end{equation}
This inequality implies the third claim of the lemma. If $p_u\leq p_u^*$, then \eqref{app:strict-below} at $z=\beta_u$ gives $G(\beta_u)=F_B(\beta_u)>F^*(\beta_u)\geq G(\beta_u)$, a contradiction. Hence $p_u>p_u^*$. For $z\leq\beta_u^*$, $F_B(z)>F^*(z)$ by \eqref{app:strict-below}. For $\beta_u^*<z<\beta_u$, $F^*(z)=G(z)<F_B(z)$ by \Cref{app:lem-benchmark} and \Cref{con:properties}\ref{con:prop-payoff}. For $z\geq\beta_u$, both payoffs equal $G(z)$. It remains to prove \eqref{app:strict-below}.

Suppose first that $I_L\geq0$, so that $F^*(z)=I(p(z))$ for $z\leq\beta_u^*$. On $[\beta_\ell,\beta_u]$, $F_B(z)=f_C(z)>I(p(z))$ by \eqref{app:fC}, because $C>0$. For $p\leq p_\ell$, the affine function $\kappa+dp-I(p)$ equals $\kappa-I_L>0$ at $p=0$ and $\widehat f_C(p_\ell)-I(p_\ell)>0$ at $p=p_\ell$, by \eqref{con:lower-matching}. Hence $F_B(z)>I(p(z))$ for every finite state $z\leq\beta_u$, which gives \eqref{app:strict-below}.

Suppose next that $I_L<0$. By \Cref{app:lem-benchmark}\ref{app:bench-costly}, $F^*=0$ on $(-\infty,\beta_\ell^*]$ and $F^*=f_{C^*}$ on $[\beta_\ell^*,\beta_u^*]$, where $C^*=-I_Le^{\rho\beta_\ell^*}/(1+\rho)$ is the constant~\eqref{app:C} of the pair $(\kappa,d)=(0,0)$. For the pair $(\kappa,d)$, \eqref{app:NM} gives $N\geq c-\lambda_LV_L>0$ and $0<M\leq\lambda_H\Pi_H-\lambda_LV_L$, with at least one strict inequality because $(\kappa,d)\neq(0,0)$. Hence $p_\ell=N/M>p_\ell^*$, and \eqref{app:C} gives $C>C^*$, so $\widehat f_C>\widehat f_{C^*}$ on $(0,1)$. For $0<p\leq p_\ell^*$, $\widehat F_B(p)=\kappa+dp>0=\widehat F^*(p)$. On $[p_\ell^*,p_\ell]$, the function $\kappa+dp-\widehat f_{C^*}(p)$ is concave by \Cref{app:lem-curve}\ref{app:curve-convex}. It equals $\kappa+dp_\ell^*>0$ at $p_\ell^*$ and $\widehat f_C(p_\ell)-\widehat f_{C^*}(p_\ell)>0$ at $p_\ell$, by \eqref{con:lower-matching} for the two pairs, so it is positive on this interval. On $[p_\ell,p_u]$, $\widehat F_B=\widehat f_C>\widehat f_{C^*}$. Hence $F_B>F^*$ at every finite state $z\leq\beta_\ell^*$ and $F_B>f_{C^*}$ on $[\beta_\ell^*,\beta_u]$, which gives \eqref{app:strict-below}.
\end{proof}

\section{Proofs of Theorems~\ref{con:family} and \ref{cmp:bounds} and of Proposition~\ref{cmp:strict-family}}\label{all:section}

\Cref{all:odds} introduces the odds of low quality, in which the buyer's payoff is piecewise affine or a power function, and writes the offers and the payoffs of \Cref{con:family} in these units. \Cref{all:existence} constructs the equilibrium associated with each feasible pair, with \Cref{app:lem-sufficient}. \Cref{all:bound} derives two identities and an upper bound that hold in every equilibrium. \Cref{all:bounds-proof} proves \Cref{cmp:bounds,cmp:strict-family} and the comparison with a single screening offer at the end of \Cref{cmp:section}. The Online Appendix proves part~\ref{con:class-unique} of \Cref{con:family} and completes the proof of part~\ref{con:class-exist}.

\subsection{Odds}\label{all:odds}

For a finite state $z$, let $m(z)=e^{-z}=(1-p(z))/p(z)$ denote the odds of low quality at $z$. A higher state has lower odds. For a function $F$ of the state, $F^\circ$ denotes the same function of the odds, so that $F(z)=F^\circ(m(z))$, and
\begin{equation}\label{all:Phi}
 \Phi_F(m)=(1+m)F^\circ(m)
\end{equation}
denotes $F$ in \emph{odds units}. Since $1+m(z)=1/p(z)$, we have $\Phi_F(m(z))=F(z)/p(z)$. We write $\Phi_B$, $\Phi^*$ and $\Phi_G$ for the functions~\eqref{all:Phi} of $F_B$, $F^*$ and $G$. Thus
\begin{equation}\label{all:PhiG}
 \Phi_G(m)=\Pi_H-Bm,
\end{equation}
which is zero at the odds $\bar m=\Pi_H/B$ of the break-even belief $\bar p$. For a belief boundary $p_j$, with or without further marks, $m_j=m(\beta_j)$ denotes the odds at $p_j$. A prime on a function of the odds denotes the derivative with respect to the odds. A derivative of $F$ from the left at a state is a derivative of $\Phi_F$ from the right at the corresponding odds.

The next lemma writes the two braces of the Bellman equation~\eqref{con:bellman} in odds units.

\begin{lemma}\label{all:lem-units}
Let $F$ have a derivative, or one-sided derivatives, at a finite state $z$, and let $m=m(z)$. For every $a\in[0,1]$ and every offer $w$,
\begin{align}
 (1+m)\bigl\{rF(z)-a\Psi[F](z)\bigr\}
   &=(r+a\lambda_H)\Phi_F(m)-a\bigl\{R_HI_H+R_LI_Lm+\lambda_\Delta m\,\Phi_F'(m)\bigr\},\label{all:Psi-units}\\
 (1+m)\,\Gamma_w[F](z)&=m\bigl\{V_L-w-\Phi_F'(m)\bigr\}.\label{all:Gamma-units}
\end{align}
The function $F(z)=\kappa+dp(z)$ has $\Phi_F(m)=\kappa(1+m)+d$, and the function $f_C$ in \eqref{app:fC} has $\Phi_{f_C}(m)=I_H+I_Lm+Cm^{1+\rho}$.
\end{lemma}

\begin{proof}
Since $F(z)=\Phi_F(m(z))\,p(z)$, $m'(z)=-m(z)$ and $p'(z)=p(z)(1-p(z))$, we have
\[
 F'(z)=p(z)\bigl\{(1-p(z))\Phi_F(m)-m\,\Phi_F'(m)\bigr\}.
\]
Substituting this derivative, $F(z)=p(z)\Phi_F(m)$ and $1-p(z)=m\,p(z)$ into \eqref{app:Psi} and \eqref{verify:Gamma}, and multiplying by $1+m=1/p(z)$, gives
\[
 (1+m)\Psi[F](z)=-c(1+m)+\lambda_\Delta m\,\Phi_F'(m)+\lambda_LV_Lm+\lambda_H\Pi_H-\lambda_H\Phi_F(m)
\]
and \eqref{all:Gamma-units}. Since $R_HI_H=\lambda_H\Pi_H-c$ and $R_LI_L=\lambda_LV_L-c$, the first equation is \eqref{all:Psi-units} for $a=1$, and the general case follows because both sides of \eqref{all:Psi-units} are affine in $a$. The last two claims follow from $(1+m)p(z)=1$, $(1+m)(1-p(z))=m$ and $e^{-\rho z}=m^\rho$.
\end{proof}

For an offer $w$ with $rB+\lambda_HK_H-c>\lambda_\Delta w$, let
\begin{equation}\label{all:Omega}
 \Omega(w)=\frac{r\Pi_H+c}{rB+\lambda_HK_H-c-\lambda_\Delta w}.
\end{equation}
The function $\Omega$ is positive and strictly increasing. By \eqref{all:PhiG}, and because $R_HI_H=\lambda_H\Pi_H-c$, $R_LI_L=\lambda_LV_L-c$ and $B+V_L=K_H$, for all $m>0$ and all $w$,
\begin{equation}\label{all:Omega-identity}
 R_H\Phi_G(m)-R_HI_H-R_LI_Lm-\lambda_\Delta m(V_L-w)
   =r\Pi_H+c-\bigl(rB+\lambda_HK_H-c-\lambda_\Delta w\bigr)m .
\end{equation}
The left side is the right side of \eqref{all:Psi-units} for $a=1$ and a function $\Phi_F$ with $\Phi_F(m)=\Phi_G(m)$ and $\Phi_F'(m)=V_L-w$. It is zero if and only if $m=\Omega(w)$. Thus $\Omega(w)$ is the odds at which a buyer whose payoff equals her payoff from the pooling offer, and whose screening offer is $w$, is indifferent between the pooling offer and acquiring information at full intensity. Since $B+\Pi_H=V_\Delta$, the belief in \eqref{con:pu} is $p_u=1/(1+\Omega(w_u))$, and $p_u^{\max}$ has the odds $m_u^{\max}=\Omega(0)$.

In odds, the bound~\eqref{app:wbar} is $\overline w_u=V_L-I_L$ if $I_L\geq0$, and
\begin{equation}\label{all:wstar}
 \overline w_u=V_L-I_L+I_L\Bigl(\frac{m_u^*}{m_\ell^*}\Bigr)^{\rho}\qquad\text{if }I_L<0 .
\end{equation}
The next lemma gives the properties of the bound that the proofs use.

\begin{lemma}\label{all:lem-wstar}
We have $0<\overline w_u<K_H$ and $\overline w_u\leq V_L-I_L$, and $\overline w_u>V_L$ if $I_L<0$. The function $\Omega$ is defined on $[0,\overline w_u]$, and $\Omega(\overline w_u)=m_u^*<\bar m$. Hence the belief in \eqref{con:pu} is strictly decreasing in $w_u$ on $[0,\overline w_u]$ and equals $p_u^*$ at $w_u=\overline w_u$. For a feasible pair, $w_u<V_L-I_L$ if $w_\ell<w_u$, and $w_\ell\leq\min\{V_L,V_L-I_L\}$.
\end{lemma}

\begin{proof}
If $I_L\geq0$, then $0<V_L-I_L\leq V_L<K_H$ because $R_L(V_L-I_L)=rV_L+c$, and by \Cref{app:lem-benchmark}\ref{app:bench-cheap} and $R_HI_H=\lambda_H\Pi_H-c$,
\[
 m_u^*=\frac{1-p_u^*}{p_u^*}=\frac{\Pi_H-I_H}{B+I_L}=\frac{r\Pi_H+c}{R_H(B+I_L)},\qquad
 R_H(B+I_L)=rB+\lambda_HK_H-c-\lambda_\Delta(V_L-I_L),
\]
so $\Omega$ is defined at $V_L-I_L$ and $m_u^*=\Omega(V_L-I_L)$. If $I_L<0$, then the pair $(\kappa,d)=(0,0)$ is in $\mathcal D$ and its boundaries are $p_\ell^*$ and $p_u^*$ (\Cref{app:lem-benchmark}\ref{app:bench-costly}), so by \eqref{ext:eq-branches} the bound~\eqref{all:wstar} is the offer $w_u$ of this pair. Hence $0<\overline w_u<K_H$ by \Cref{con:properties}\ref{con:prop-offer}, and $V_L<\overline w_u<V_L-I_L$ by \eqref{all:wstar}, because $m_u^*<m_\ell^*$. Solving \eqref{con:upper-offer} for $(1-p_u)/p_u$ shows that, for every pair in $\mathcal D$, $\Omega$ is defined at $w_u$ and $m_u=\Omega(w_u)$. For $(\kappa,d)=(0,0)$ this is $m_u^*=\Omega(\overline w_u)$. In both cases $m_u^*<\bar m$ because $p_u^*>\bar p$ (\Cref{app:lem-benchmark}). The function $\Omega$ is defined at every offer below an offer at which it is defined, so it is defined on $[0,\overline w_u]$, and the claim on the belief in \eqref{con:pu} holds because this belief is $1/(1+\Omega(w_u))$ and $\Omega$ is strictly increasing. For a feasible pair, $w_\ell\leq w_u\leq\overline w_u\leq V_L-I_L$ and $w_\ell\leq V_L$. If $w_\ell<w_u$, then $w_u<V_L-I_L$: for $I_L\geq0$ because the pair is feasible, and for $I_L<0$ because $\overline w_u<V_L-I_L$.
\end{proof}

\subsection{Existence}\label{all:existence}

Fix a feasible pair of offers $(w_\ell,w_u)$. Let
\begin{equation}\label{all:boundaries}
 m_u=\Omega(w_u),\qquad
 m_\ell=m_u\Bigl(\frac{V_L-I_L-w_\ell}{V_L-I_L-w_u}\Bigr)^{1/\rho}\ \text{ if }w_\ell<w_u,\qquad
 m_\ell=m_u\ \text{ if }w_\ell=w_u ,
\end{equation}
and let $\beta_u$ and $\beta_\ell$ be the states with these odds, so that $\beta_\ell\leq\beta_u$. These are the boundaries~\eqref{con:pu} and \eqref{con:pl}. Define $W$ and $F$ by
\begin{equation}\label{all:WF}
\begin{aligned}
 W^\circ(m)&=
 \begin{cases}
  K_H,& m<m_u,\\
  V_L-I_L-(V_L-I_L-w_u)(m/m_u)^{\rho},& m_u\leq m\leq m_\ell,\\
  w_\ell,& m>m_\ell,
 \end{cases}\\
 \Phi_F(m)&=\Phi_G(m)+\int_{m_u}^{\max\{m,m_u\}}\bigl[K_H-W^\circ(y)\bigr]\,\mathrm dy .
\end{aligned}
\end{equation}
If $w_\ell=w_u$, the middle case applies at $m=m_u$ only and gives $w_u$. The next lemma collects the properties of $W$ and $F$.

\begin{lemma}\label{all:lem-candidate}
For every feasible pair of offers:
\begin{enumerate}[label=(\roman*),ref=(\roman*)]
\item\label{all:cand-shape} $w_u<K_H$, and $W$ has the form~\eqref{app:W-shape}, except that $w_\ell$ may be zero. On $[m_u,\infty)$ the function $W^\circ$ is continuous and nonincreasing, and $\Phi_F$ is convex and continuously differentiable, with $\Phi_F'=V_L-W^\circ$. On $[m_u,m_\ell]$,
\begin{equation}\label{all:cand-curve}
 \Phi_F(m)=I_H+I_Lm+Cm^{1+\rho},\qquad C=\frac{V_L-I_L-w_u}{(1+\rho)\,m_u^{\rho}}\geq0,
\end{equation}
and for $m\geq m_\ell$, $\Phi_F(m)=\Phi_F(m_\ell)+(V_L-w_\ell)(m-m_\ell)$.
\item\label{all:cand-benchmark} $\Phi_F\geq\Phi^*\geq0$, and $\Phi_F-\Phi^*$ is nondecreasing on $[m_u^*,\infty)$.
\item\label{all:cand-E} The function $F$ is bounded and piecewise continuously differentiable, with no kink other than $\beta_u$, and $F$ and $W$ satisfy \ref{app:E1}, \ref{app:E2} and \ref{app:E3}.
\end{enumerate}
\end{lemma}

\begin{proof}
\ref{all:cand-shape} By \Cref{all:lem-wstar}, $w_u\leq \overline w_u<K_H$, and $V_L-I_L-w_u>0$ if $w_\ell<w_u$. In that case the middle branch of $W^\circ$ is continuous and strictly decreasing in $m$, it equals $w_u$ at $m_u$, and by \eqref{all:boundaries} it equals $w_\ell$ at $m_\ell$. Hence $W$ is continuous and strictly increasing on $[\beta_\ell,\beta_u]$, with $W(\beta_u)=w_u$, and $W^\circ$ is continuous and nonincreasing on $[m_u,\infty)$. For $m\geq m_u$, \eqref{all:WF}, \eqref{all:PhiG} and $K_H-B=V_L$ give $\Phi_F'=-B+K_H-W^\circ=V_L-W^\circ$, which is continuous and nondecreasing, so $\Phi_F$ is convex there. The function in \eqref{all:cand-curve} has the derivative $I_L+(V_L-I_L-w_u)(m/m_u)^\rho=V_L-W^\circ(m)$ on $[m_u,m_\ell]$. At $m_u$ it equals $I_H+I_Lm_u+(V_L-I_L-w_u)m_u/(1+\rho)$. Since $R_H/\lambda_\Delta=1+\rho$ and $R_LI_L=R_HI_L-\lambda_\Delta I_L$, dividing \eqref{all:Omega-identity} for $m=m_u$ and $w=w_u$, whose right side is zero, by $R_H$ shows that this value is $\Phi_G(m_u)=\Phi_F(m_u)$. This proves \eqref{all:cand-curve}. The last claim holds because $W^\circ=w_\ell$ on $(m_\ell,\infty)$.

\ref{all:cand-benchmark} For $m\leq m_u^*$ we have $\Phi^*(m)=\Phi_G(m)\leq\Phi_F(m)$, by \Cref{app:lem-benchmark} and \eqref{all:WF}, and $\Phi_G(m)>0$ because $m_u^*<\bar m$. Let $W^*$ denote the offer of the equilibrium that attains $F^*$. By the proof of \Cref{app:lem-minimum} and by \Cref{con:properties}\ref{con:prop-screening}, $\Gamma_{W^*(z)}[F^*](z)=0$ for $z\leq\beta_u^*$, so $\Phi^{*\prime}=V_L-W^{*\circ}$ on $[m_u^*,\infty)$ by \eqref{all:Gamma-units}. We claim that $W^\circ\leq W^{*\circ}$ on $[m_u^*,\infty)$. If $I_L\geq0$, then $W^{*\circ}=V_L-I_L=\overline w_u\geq w_u\geq W^\circ$ there. If $I_L<0$, then on $[m_u^*,\infty)$ the function $W^{*\circ}$ is the larger of $V_L$ and $V_L-I_L-(V_L-I_L-\overline w_u)(m/m_u^*)^\rho$, by \eqref{app:FB} and \eqref{ext:eq-branches} for $(\kappa,d)=(0,0)$, and $W^\circ$ is the larger of $w_\ell\leq V_L$ and $V_L-I_L-(V_L-I_L-w_u)(m/\Omega(w_u))^\rho$. The last expression is nondecreasing in $w_u$ on $[0,\overline w_u]$, because $V_L-I_L-w_u$ is positive and decreasing and $\Omega$ is increasing. This proves the claim. Hence $\Phi_F-\Phi^*$ is nondecreasing on $[m_u^*,\infty)$, and it is nonnegative at $m_u^*$, so $\Phi_F\geq\Phi^*\geq0$ on this interval.

\ref{all:cand-E} By part~\ref{all:cand-shape}, $\Phi_F$ is continuously differentiable on $(0,m_u)$ and on $(m_u,\infty)$ and has one-sided derivatives at $m_u$, so $F$ is piecewise continuously differentiable with no kink other than $\beta_u$. It is bounded because $\Phi_F(m)/(1+m)\to V_L-w_\ell$ as $m\to\infty$ and $\Phi_F(m)\to\Pi_H$ as $m\to0$. Condition~\ref{app:E1} holds because the integral in \eqref{all:WF} is nonnegative and is zero for $m\leq m_u$. Condition~\ref{app:E3} is $\Phi_F'=V_L-W^\circ$ on $[m_u,\infty)$, by \eqref{all:Gamma-units}.

For \ref{app:E2}, consider first $a=1$. On $[m_u,m_\ell]$, $F=f_C$ by \eqref{all:cand-curve} and \Cref{all:lem-units}, so $rF=\Psi[F]$ by \Cref{app:lem-psi}\ref{app:psi-ode}. For $m\geq m_\ell$, the right side of \eqref{all:Psi-units} is affine in $m$ with slope $R_H(V_L-w_\ell)-R_LI_L-\lambda_\Delta(V_L-w_\ell)=R_L(V_L-I_L-w_\ell)\geq0$, by \Cref{all:lem-wstar}. At $m_\ell$ it is zero: if $w_\ell<w_u$, because $\Phi_F$ and $\Phi_F'$ are continuous at $m_\ell$, and if $w_\ell=w_u$, by \eqref{all:Omega-identity} with $m=m_u=\Omega(w_u)$. Hence $rF\geq\Psi[F]$ at the states below $\beta_\ell$. For $m\leq m_u$, $F=G$, and the right side of \eqref{all:Psi-units} at $m_u$, computed with the derivative $-B$ of $\Phi_G$, exceeds the left side of \eqref{all:Omega-identity} for $w=w_u$ by $\lambda_\Delta m_u(K_H-w_u)>0$. Hence $rG>\Psi[G]$ at $\beta_u$, and at every higher state by \Cref{app:lem-psi}\ref{app:psi-G}. For a general $a\in[0,1]$, $rF-a\Psi[F]=a(rF-\Psi[F])+(1-a)rF\geq0$ because $F\geq0$ by part~\ref{all:cand-benchmark}.
\end{proof}

The subsections on the strategies and on sufficient conditions (\Cref{app:strategies,app:sufficient}) assume that $w_\ell>0$. The next lemma removes this assumption.

\begin{lemma}\label{all:lem-zero}
\Cref{verify:response-lemma,app:lem-path,app:lem-sufficient} hold also when $w_\ell=0$, with $t_u(z)=\infty$ in \eqref{verify:price-path} if $W(z)=0<w_u$ and $t_u(z)=0$ if $W(z)=w_u=0$.
\end{lemma}

\begin{proof}
When $w_\ell=0$, the first case of \eqref{verify:target} is empty, so $b$ is continuous and nondecreasing on $[0,K_H)$, and the proofs of \Cref{verify:response-lemma,app:lem-path} apply without change: along the path $x^z$ from a state $z\leq\beta_\ell$ the offer is zero at every date, $b(w_t^z)=\beta_\ell$, and the state after each rejection is $\beta_\ell$. In Step~1 of the proof of \Cref{app:lem-sufficient}, the low-type seller's payoff from accepting at date $s$ on this path is $Y(s)=0=W(z)$ for every $s$: if $w_u>0$, the buyer never makes the pooling offer on the path, and if $w_u=0$, then $\mu_u=0$ by \eqref{app:buyer-strategy}. The comparison~\eqref{app:seller-comparison} and Step~2 do not use $w_\ell>0$. In Step~3, if $t_u(z)=\infty$ the buyer never makes the pooling offer along $x^z$, and her payoff is \ref{app:plan-never}, which equals $F(z)$ because $U_t+e^{-rt}D_tF(Z_t)=F(z)$ for every $t$ and $F$ is bounded.
\end{proof}

\begin{proof}[Proof of \Cref{con:family}\ref{con:class-exist}, sufficiency]
Fix a feasible pair $(w_\ell,w_u)$. By \Cref{all:lem-candidate,all:lem-zero}, the hypotheses of \Cref{app:lem-sufficient} hold for the functions $W$ and $F$ in \eqref{all:WF}. Hence the strategies generated by $W$ form an equilibrium with $F_B=F$, $F_L=W$ and $F_H=0$ at finite states. By \Cref{app:lem-path}, from a state below $\beta_\ell$ the low-type seller accepts $w_\ell$ with a probability such that rejection takes the state to $\beta_\ell$. If $w_\ell>0$, the offer then rises to $w_u$ at rate $R_L$, the state rises to $\beta_u$, and the deadlock follows, with the pooling rate $\mu_u$ in \eqref{con:deadlock-rates}. If $w_\ell=0$, the offer stays at zero and the state at $\beta_\ell$, where the buyer acquires information at full intensity and never makes the pooling offer, and the low-type seller accepts at rate $\lambda_\Delta$ by \eqref{app:path-state}. This is the equilibrium associated with $(w_\ell,w_u)$.
\end{proof}

The equilibria of \Cref{app:lem-family} are among these equilibria. By \Cref{all:lem-units}, a pair $(\kappa,d)\in\mathcal D$ gives $\Phi_F(m)=\kappa(1+m)+d$ for $m\geq m_\ell$ and $\Phi_F=\Phi_{f_C}$ on $[m_u,m_\ell]$, with the constant~\eqref{app:C}, and $m_u=\Omega(w_u)$ by the proof of \Cref{all:lem-wstar}. These are the functions~\eqref{all:WF} of the pair of offers $(V_L-\kappa,w_u)$, which is feasible because $p_u\geq p_u^*$ for every pair in $\mathcal D$, with strict inequality unless $(\kappa,d)=(0,0)$ (\Cref{app:lem-minimum}). Conversely, let a feasible pair satisfy $0<w_\ell<w_u$, and suppose that $\Phi_F(m)=\kappa(1+m)+d$ for $m\geq m_\ell$ with $\kappa=V_L-w_\ell$ and some $d\geq0$. Then $0\leq\kappa<V_L$ and $\kappa>I_L$ by \Cref{all:lem-wstar}. By \ref{app:E2} at the state $\beta_\ell$ and \Cref{app:lem-psi}\ref{app:psi-affine}, $N-Mp_\ell=0$ with $N>0$, so $p_\ell$ is the belief in \eqref{con:p1}. Since $m_\ell>m_u$, \eqref{all:WF} gives $\Phi_F(m_\ell)>\Phi_G(m_\ell)$, that is, $\kappa+dp_\ell>\widehat G(p_\ell)$. Hence $(\kappa,d)\in\mathcal D$. The equilibria of \Cref{app:lem-family} are thus the equilibria associated with the feasible pairs with $0<w_\ell<w_u$ for which the buyer's payoff below $p_\ell$ is nondecreasing in her belief.

\subsection{Two Identities and an Upper Bound}\label{all:bound}

This subsection holds for every equilibrium, monotone or not. Fix an equilibrium, with payoffs $F_B$, $F_L$ and $F_H$. The first lemma collects four elementary properties.

\begin{lemma}\label{all:lem-facts}
In every equilibrium, at every finite state $z$:
\begin{enumerate}[label=(\roman*),ref=(\roman*)]
\item\label{all:facts-high} $F_H(z)=0$ and $0\leq F_L(z)\leq K_H$. The high-type seller accepts with probability zero along the path $x^z$, and he rejects a single screening offer that the buyer makes at $z$.
\item\label{all:facts-lower} $F_B(z)\geq F^*(z)$ and $F_B(z)\geq G(z)$.
\item\label{all:facts-pool} If $F_L(z)=K_H$, then the buyer makes the pooling offer immediately at $z$, and $F_B(z)=G(z)$.
\item\label{all:facts-certain} At the state $+\infty$ the buyer makes the pooling offer immediately, so the low-type seller's continuation payoff after a rejection that leads to this state is $K_H$.
\end{enumerate}
\end{lemma}

\begin{proof}
\ref{all:facts-high} The pooling offer and a revelation of high quality lead to trade at the price $K_H$, which gives the high-type seller zero, and a screening offer gives him a negative payoff. Rejecting every screening offer therefore gives him zero, and a rule that accepts a screening offer with positive probability gives him less. This holds along $x^z$ and at a single screening offer after which the buyer returns to her Markov strategy. No price exceeds $K_H$ or is negative, and $F_L(z)$ is an expected discounted price.

\ref{all:facts-lower} Part~1 of the proof of \Cref{app:lem-minimum} shows that $F_B\geq F^*$ in every equilibrium, and $F_B\geq G$ because the buyer can make the pooling offer immediately.

\ref{all:facts-pool} Let $\tau$ and $y$ denote the date and the price of trade. Since $F_L(z)=\E_z^L[e^{-r\tau}y]$ and $y\leq K_H$, the equality $F_L(z)=K_H$ requires that, conditional on low quality, trade occurs at date zero at the price $K_H$ with probability one. A screening offer and a revelation of low quality give a lower price, so the buyer makes the pooling offer at date zero with probability one. Her decision does not depend on quality. Hence $F_B(z)=G(z)$.

\ref{all:facts-certain} At the state $+\infty$ the buyer obtains $\Pi_H$ if she makes the pooling offer immediately. By part~\ref{all:facts-high}, every other plan leads to trade at the price $K_H$ at a later date with positive probability, or to a positive cost, and gives her less.
\end{proof}

Fix a finite state $z$ with odds $m=m(z)$, and let $x^z=(w,a)$ be the path of the equilibrium from $z$. Let $Q_t=-\log(1-S_t^L(z,x^z))\in[0,\infty]$, and let $Z_t$ be the state after a rejection at date $t$ in \eqref{model:logbayes}. By \Cref{all:lem-facts}\ref{all:facts-high}, $Z_t=z-\lambda_\Delta A_t+Q_t$, as in \eqref{verify:posterior}, and by \eqref{app:bayes} the probability that quality is high and trade has not occurred by date $t$, when no pooling offer has been made, is $p(z)e^{-\lambda_HA_t}$, and the probability that quality is low and trade has not occurred is $p(z)e^{-\lambda_HA_t}m(Z_t)$. Let $\tau^P\in[0,\infty]$ denote the date at which the buyer makes the pooling offer along $x^z$ if trade has not occurred before. It is determined by her own randomization, so it is independent of quality, of the seller's acceptance and of revelations. In this section $\E$ denotes the expectation over $\tau^P$, and $e^{-r\infty}=0$. Let
\begin{equation}\label{all:inf}
 \underline w=\inf\{F_L(v):v\in\R\},\qquad
 \underline m=\inf\{m(v):v\in\R,\ F_L(v)<K_H\}.
\end{equation}
The next lemma gives an identity for the buyer's payoff and an inequality for the low-type seller's payoff. The identity subtracts from the first-best surplus the payoff of the low-type seller and the surplus lost through delay and the cost of acquiring information. The inequality holds because the low-type seller can reject every screening offer until a date that he draws at random.

\begin{lemma}\label{all:lem-loss}
In every equilibrium, at every finite state $z$ with odds $m$,
\begin{align}
 \Phi_B(m)-\Phi_G(m)&=m\bigl(K_H-F_L(z)\bigr)
   -\E\int_0^{\tau^P}e^{-rt-\lambda_HA_t}\bigl\{r\Pi_H+ca_t+(rV_L+ca_t)\,m(Z_t)\bigr\}\,\mathrm dt,\label{all:loss}\\
 K_H-F_L(z)&\leq\E\int_0^{\tau^P}e^{-rt-\lambda_HA_t}\bigl\{rK_H+a_t\bigl(\lambda_HK_H-\lambda_\Delta\underline w\bigr)\bigr\}\,\mathrm dt .\label{all:option}
\end{align}
At every date $t$ with $\Prob(\tau^P>t)>0$, we have $m(Z_t)\geq\underline m$.
\end{lemma}

\begin{proof}
Let $\tau$ denote the date of trade. The price that the buyer pays is the price that the seller receives, and $F_H(z)=0$, so
\begin{align*}
 F_B(z)+(1-p(z))F_L(z)&=\E_z\Bigl[e^{-r\tau}(V_\theta-K_\theta)-\int_0^\tau e^{-rt}ca_t\,\mathrm dt\Bigr]\\
 &=\Pi^{\mathrm{FB}}(z)-\E_z\int_0^\tau e^{-rt}\bigl\{r(V_\theta-K_\theta)+ca_t\bigr\}\,\mathrm dt .
\end{align*}
Conditional on $\tau^P$, the probabilities that trade has not occurred by a date $t<\tau^P$ are those stated before the lemma. Hence the last expectation is
\[
 p(z)\,\E\int_0^{\tau^P}e^{-rt-\lambda_HA_t}\bigl\{r\Pi_H+ca_t+(rV_L+ca_t)\,m(Z_t)\bigr\}\,\mathrm dt .
\]
Since $\Pi^{\mathrm{FB}}(z)=G(z)+(1-p(z))K_H$, dividing by $p(z)$ gives \eqref{all:loss}.

For \eqref{all:option}, suppose that the low-type seller rejects every screening offer until the first date at which a clock rings, where the clock is independent of all other events and rings at rate $\lambda_\Delta a_t$, and that he follows his equilibrium strategy from then on. The clock is feasible for him because the intensity is public. If the clock rings at a date $t<\tau^P$ before a revelation, his continuation payoff is $F_L(Z_t)\geq\underline w$, by the requirement on continuation payoffs in \Cref{model:equilibrium}. If the buyer makes the pooling offer first, he receives $K_H$, and if a revelation arrives first, he receives zero. A revelation arrives at rate $\lambda_La_t$, so the probability that neither the clock nor a revelation has arrived by date $t$ is $e^{-\lambda_HA_t}$. His strategy is optimal, so
\[
 F_L(z)\geq\E\Bigl[K_He^{-r\tau^P-\lambda_HA_{\tau^P}}+\int_0^{\tau^P}e^{-rt-\lambda_HA_t}\lambda_\Delta a_t\,\underline w\,\mathrm dt\Bigr],
\]
and \eqref{all:option} follows because $K_H(1-e^{-rs-\lambda_HA_s})=K_H\int_0^se^{-rt-\lambda_HA_t}(r+\lambda_Ha_t)\,\mathrm dt$ for every $s$.

For the last claim, let $t$ be a date with $\Prob(\tau^P>t)>0$. After the rejection at date $t$ the buyer then forgoes the pooling offer with positive probability, and the rest of the path gives the low-type seller $F_L(Z_t)$. If $m(Z_t)<\underline m$, then $F_L(Z_t)=K_H$, by \eqref{all:inf} or by \Cref{all:lem-facts}\ref{all:facts-certain}, and \Cref{all:lem-facts}\ref{all:facts-pool} and \ref{all:facts-certain} show that the buyer makes the pooling offer at date $t$ with probability one, a contradiction.
\end{proof}

For an offer $w$ at which $\Omega$ is defined, let
\begin{equation}\label{all:Phibar}
 \overline\Phi_w(m)=\Phi_G(m)+(K_H-w)\max\{0,m-\Omega(w)\}.
\end{equation}
The function $\overline\Phi_w(m)$ is nonincreasing in $w$, because $\Omega$ is increasing. The next lemma bounds the buyer's payoff in every equilibrium.

\begin{lemma}\label{all:lem-upper}
In every equilibrium, $0\leq\underline w\leq\min\{V_L,V_L-I_L\}$, the function $\Omega$ is defined at $\underline w$, and
\begin{equation}\label{all:order}
 m_u^{\max}\leq\Omega(\underline w)\leq\underline m\leq m_u^* .
\end{equation}
At every finite state $z$ with odds $m$,
\begin{equation}\label{all:chain}
 \Phi_B(m)\leq\Phi_G(m)+\bigl(K_H-F_L(z)\bigr)\max\{0,m-\Omega(\underline w)\}\leq\overline\Phi_{\underline w}(m)\leq\overline\Phi_0(m).
\end{equation}
In particular, $F_L(z)=K_H$ and $F_B(z)=G(z)$ at every state $z$ with $p(z)>p_u^{\max}$.
\end{lemma}

\begin{proof}
At odds $m>m_u^*$, $F_B\geq F^*>G$ by \Cref{all:lem-facts}\ref{all:facts-lower} and \Cref{app:lem-benchmark}, so $F_L<K_H$ by \Cref{all:lem-facts}\ref{all:facts-pool}. Hence $\underline m\leq m_u^*<\bar m$.

\emph{Step 1: $\Omega(\underline w)\leq\underline m$.} Let $z$ be a finite state with $F_L(z)<K_H$. Then $\Prob(\tau^P>0)>0$, since otherwise the low-type seller would obtain $K_H$ by rejecting the offer at date zero. By \eqref{all:loss}, $\Phi_B\geq\Phi_G$, \eqref{all:option} and the last claim of \Cref{all:lem-loss},
\[
 \E\int_0^{\tau^P}e^{-rt-\lambda_HA_t}\Bigl\{m\bigl[rK_H+a_t(\lambda_HK_H-\lambda_\Delta\underline w)\bigr]-\bigl[r\Pi_H+ca_t+(rV_L+ca_t)\,\underline m\bigr]\Bigr\}\,\mathrm dt\geq0 .
\]
The brace is affine in $a_t$, so it is nonnegative at $a_t=0$ or at $a_t=1$:
\begin{equation}\label{all:either}
 mK_H\geq\Pi_H+V_L\underline m\qquad\text{or}\qquad
 m\bigl(R_HK_H-\lambda_\Delta\underline w\bigr)\geq r\Pi_H+c+(rV_L+c)\,\underline m .
\end{equation}
By \eqref{all:inf}, there are such states with odds arbitrarily close to $\underline m$, so \eqref{all:either} holds for $m=\underline m$. The first inequality is then $\underline m\geq\bar m$, which is false. The second is $\underline m\,(rB+\lambda_HK_H-c-\lambda_\Delta\underline w)\geq r\Pi_H+c>0$. Hence $\underline m>0$, $\Omega$ is defined at $\underline w$, and $\Omega(\underline w)\leq\underline m$. The first inequality in \eqref{all:order} holds because $\underline w\geq0$ and $\Omega$ is increasing.

\emph{Step 2: the bound.} Let $m_0=\Omega(\underline w)$. If $m<m_0$, then $m<\underline m$, so $F_L(z)=K_H$ and $\Phi_B(m)=\Phi_G(m)$ by \Cref{all:lem-facts}\ref{all:facts-pool}. Let $m\geq m_0$, and let $\varepsilon\geq0$ denote the right side of \eqref{all:option} minus its left side. Substituting \eqref{all:option} into \eqref{all:loss} gives
\begin{equation}\label{all:gap}
\begin{aligned}
 \Phi_G(m)+\bigl(K_H-F_L(z)\bigr)(m-m_0)-\Phi_B(m)
 ={}&m_0\varepsilon+\E\int_0^{\tau^P}e^{-rt-\lambda_HA_t}\bigl\{(rV_L+ca_t)\bigl(m(Z_t)-m_0\bigr)\\
 &+(1-a_t)\,r\,\Phi_G(m_0)\bigr\}\,\mathrm dt .
\end{aligned}
\end{equation}
Indeed, the brace that results from the substitution is $r\Pi_H+ca_t+(rV_L+ca_t)m(Z_t)-m_0[rK_H+a_t(\lambda_HK_H-\lambda_\Delta\underline w)]$. It is affine in $a_t$. At $a_t=1$ and $m(Z_t)=m_0$ it is zero by \eqref{all:Omega}, and at $a_t=0$ and $m(Z_t)=m_0$ it is $r(\Pi_H-Bm_0)=r\Phi_G(m_0)$. The right side of \eqref{all:gap} is nonnegative because $m(Z_t)\geq\underline m\geq m_0$ before $\tau^P$ and $\Phi_G(m_0)>0$, as $m_0<\bar m$. This is the first inequality in \eqref{all:chain}. The second holds because $F_L(z)\geq\underline w$, and the third because $\underline w\geq0$.

\emph{Step 3: the bound on $\underline w$.} By \eqref{all:chain}, $\Phi_B(m)\leq\Phi_G(m_0)+(V_L-\underline w)(m-m_0)$ for $m\geq m_0$. By \Cref{all:lem-facts}\ref{all:facts-lower}, $\Phi_B(m)\geq\Phi^*(m)\geq\max\{0,I_H+I_Lm\}$, where the last inequality holds because acquiring information at full intensity until the revelation is feasible in the benchmark. Letting $m\to\infty$ gives $V_L-\underline w\geq\max\{0,I_L\}$.

The last claim holds because $m(z)<m_u^{\max}\leq\underline m$ at a state $z$ with $p(z)>p_u^{\max}$.
\end{proof}

The first inequality in \eqref{all:chain} is an equality only if the right side of \eqref{all:gap} is zero. For $m>\Omega(\underline w)$, equality throughout \eqref{all:chain} for $w=\underline w$ therefore requires that $F_L(z)=\underline w$, that the buyer acquires information at full intensity at almost every date before trade, and that the state after each rejection is the one with odds $\Omega(\underline w)$.

\subsection{Proofs of \Cref{cmp:bounds,cmp:strict-family}}\label{all:bounds-proof}

\begin{proof}[Proof of \Cref{cmp:bounds}]
The lower bound is the first claim of \Cref{app:lem-minimum}. The pair of offers $(0,0)$ is feasible, and for this pair the function $\Phi_F$ in \eqref{all:WF} is the function $\overline\Phi_0$ in \eqref{all:Phibar}. Hence $\overline\Phi_0$ is the buyer's payoff, in odds units, in the equilibrium associated with $(0,0)$, and \eqref{all:chain} is the upper bound. The equilibrium of \Cref{app:lem-minimum} that attains $F^*$ is the equilibrium associated with $(V_L-I_L,V_L-I_L)$ if $I_L\geq0$ and with $(V_L,\overline w_u)$ if $I_L<0$.

Fix a finite state $z$ with odds $m$. A pair $(w,w)$ with $0\leq w\leq\min\{V_L,V_L-I_L\}$ is feasible by \Cref{all:lem-wstar}, and for this pair \eqref{all:WF} gives $\Phi_F(m)=\overline\Phi_w(m)$, which is continuous in $w$. If $I_L\geq0$, these pairs connect $(0,0)$ with $(V_L-I_L,V_L-I_L)$. If $I_L<0$, they connect $(0,0)$ with $(V_L,V_L)$, and the pairs $(V_L,w_u)$ with $V_L\leq w_u\leq \overline w_u$ are feasible and connect $(V_L,V_L)$ with $(V_L,\overline w_u)$. Along the latter pairs, the odds in \eqref{all:boundaries} are continuous in $w_u$, so the function $W^\circ(y)$ in \eqref{all:WF} is continuous in $w_u$ at every $w_u$ with $\Omega(w_u)\neq y$. Since $0\leq W^\circ\leq K_H$, the integral in \eqref{all:WF}, and hence $\Phi_F(m)$, is continuous in $w_u$ by dominated convergence. By the intermediate value theorem, every payoff between $F^*(z)$ and the upper bound is the buyer's payoff at $z$ in the equilibrium associated with one of these pairs.
\end{proof}

\begin{proof}[Proof of \Cref{cmp:strict-family}]
For a feasible pair, the function $W^\circ$ in \eqref{all:WF} equals $K_H$ at the odds below $\Omega(w_u)$, and at the odds $y\geq\Omega(w_u)$ it equals the larger of $w_\ell$ and $V_L-I_L-(V_L-I_L-w_u)(y/\Omega(w_u))^{\rho}$, which is at most $w_u<K_H$. By \Cref{all:lem-wstar}, $V_L-I_L-w_u\geq0$, and $\Omega$ is increasing. Hence $W^\circ(y)$ is nondecreasing in $w_\ell$ and in $w_u$ at every $y$, and $\Phi_F(m)=\Phi_G(m)+\int_0^m[K_H-W^\circ(y)]\,\mathrm dy$ is nonincreasing in $w_\ell$ and in $w_u$ at every $m$.

Fix a feasible pair, with payoff $F$ and odds $m_u=\Omega(w_u)$ at the upper boundary. At the odds $m\leq m_u$, $\Phi_F=\Phi_G=\Phi^*$, because $m_u\leq m_u^*$. Hence $F=F^*$ at every belief of at least $p_u$. Suppose that $w_u<\overline w_u$. Then $m_u<m_u^*$. For $m_u<m\leq m_u^*$, \eqref{all:WF} gives $\Phi_F(m)>\Phi_G(m)=\Phi^*(m)$, and for $m\geq m_u^*$, $\Phi_F(m)-\Phi^*(m)\geq\Phi_F(m_u^*)-\Phi^*(m_u^*)>0$ by \Cref{all:lem-candidate}\ref{all:cand-benchmark}. Hence $F>F^*$ at every belief in $(0,p_u)$. Suppose that $w_u=\overline w_u$. If $I_L\geq0$, then $w_\ell=w_u$ because the pair is feasible, so the pair is $(V_L-I_L,V_L-I_L)$ and $F=F^*$. If $I_L<0$, then $w_\ell\leq V_L<\overline w_u$, so $m_\ell\geq m_\ell^*>m_u^*$, and on $[m_u^*,m_\ell^*]$ the function $W^\circ$ equals the offer of the pair $(V_L,\overline w_u)$. Hence $F=F^*$ at the beliefs in $[p_\ell^*,p_u^*]$, which lie below $p_u$ except for $p_u^*$ itself.
\end{proof}

\paragraph{A single screening offer.} \Cref{all:lem-one-offer} gives the comparison at the end of \Cref{cmp:section}. Consider the game in which the buyer makes one offer at date zero, a screening offer or the pooling offer, and after a rejection can make only the pooling offer, so that she follows a strategy of the fixed-price benchmark from the state after the rejection. In an equilibrium of this game, this strategy is optimal in the benchmark, the seller's response is optimal given this strategy, and her offer is optimal.

\begin{lemma}\label{all:lem-one-offer}
In every equilibrium of this game, the buyer's payoff at a finite state $z$ is at most
\[
 G(z)+K_H\max\{0,1-p(z)/p_u^*\},
\]
and in some equilibrium it equals this bound at every finite state. Her payoff in the equilibrium associated with $(0,0)$ is $G(z)+K_H\max\{0,1-p(z)/p_u^{\max}\}$, and $p_u^{\max}>p_u^*$. For a feasible pair $(w_\ell,w_u)$ with $w_\ell>0$, her payoff in the equilibrium associated with $(w_\ell,w_u)$ converges to $V_L-w_\ell$ as $p(z)\to0$, and the bound converges to $V_L$.
\end{lemma}

\begin{proof}
Fix a finite state $z$ with odds $m$. In odds units, the bound is
\[
 \Phi_G(m)+K_H\max\{0,m-m_u^*\},
\]
because $p(z)(m-m_u^*)=1-p(z)/p_u^*$. Steps~1 and~2 prove the bound, Step~3 constructs an equilibrium that attains it, and Step~4 proves the remaining claims.

\emph{Step 1: in the benchmark, every optimal strategy from a state above $\beta_u^*$ makes the pooling offer at date zero.} Let $v>\beta_u^*$ be a state with odds $y$. Since $\Phi_G'=V_L-K_H$, \eqref{all:Psi-units} and \eqref{all:Omega-identity} with $w=K_H$ give, for every $a\in[0,1]$,
\[
 (1+y)\bigl\{rG(v)-a\Psi[G](v)\bigr\}=(1-a)\,r\Phi_G(y)+a\bigl\{r\Pi_H+c-(rB+\lambda_LK_H-c)\,y\bigr\}.
\]
Here $\Phi_G(y)>0$, because $y<m_u^*<\bar m$ (\Cref{all:lem-wstar}). The brace is affine in $y$ and positive at $y=0$. At $y=m_u^*$ it equals $\lambda_\Delta(K_H-\overline w_u)m_u^*>0$, because $m_u^*=\Omega(\overline w_u)$ in \eqref{all:Omega} and $\overline w_u<K_H$ (\Cref{all:lem-wstar}). Hence $a\Psi[G](v)<rG(v)$ for every $a\in[0,1]$. By \Cref{app:lem-benchmark}, $F^*$ is bounded and piecewise continuously differentiable, $F^*\geq G$ with equality at the states above $\beta_u^*$, and $a\Psi[F^*]\leq rF^*$ at every finite state. Consider an intensity path from $v$. The state $Z_s=v-\lambda_\Delta A_s$ is continuous in $s$, so it is above $\beta_u^*$ on an interval of dates that begins at zero. In \eqref{app:identity} with $Q=0$ and $F=F^*$, the integrand of the first integral is therefore negative on this interval and nonpositive at every date, so $U_t+e^{-rt}D_tF^*(Z_t)$ is below $F^*(v)$ at every date $t>0$ and nonincreasing in $t$. Since $F^*\geq G$ and $F^*$ is bounded, the payoff~\ref{app:plan-after} with $t>0$ and the payoff~\ref{app:plan-never} are strictly below $F^*(v)=G(v)$, which the pooling offer at date zero gives her.

\emph{Step 2: the bound.} Fix an equilibrium. The pooling offer at date zero gives the buyer $\Phi_G(m)$ in odds units. Let her make a screening offer $w$ at $z$, and let $m'\leq m$ be the odds after a rejection. Her payoff is the payoff~\ref{app:plan-return} with $t=0$ and $F=F^*$, and by \eqref{app:U} and \eqref{app:bayes} it equals $(V_L-w)(m-m')+\Phi^*(m')$ in odds units. If $m'<m_u^*$, then by Step~1 she makes the pooling offer after the rejection. Rejection then gives the low-type seller $K_H>w$, so he rejects for sure, $m'=m$, and her payoff is $\Phi^*(m)=\Phi_G(m)$. Suppose that $m'\geq m_u^*$. The pair $(0,0)$ is feasible, because $\overline w_u>0$ (\Cref{all:lem-wstar}), and for this pair \eqref{all:WF} gives $\Phi_F=\overline\Phi_0$, the function in \eqref{all:Phibar}. By \Cref{all:lem-candidate}\ref{all:cand-benchmark}, $\overline\Phi_0-\Phi^*$ is nondecreasing on $[m_u^*,\infty)$. On this interval $\overline\Phi_0$ is affine with slope $V_L$, because $\Omega(0)<\Omega(\overline w_u)=m_u^*$ and $B+V_L=K_H$. Hence $\Phi^*(m')-V_Lm'$ is nonincreasing in $m'$ on $[m_u^*,\infty)$. Since $w\geq0$, her payoff is at most
\[
 V_L(m-m')+\Phi^*(m')\leq V_L(m-m_u^*)+\Phi^*(m_u^*)=\Phi_G(m)+K_H(m-m_u^*),
\]
where the equality holds because $\Phi^*(m_u^*)=\Phi_G(m_u^*)$ (\Cref{app:lem-benchmark}) and $B+V_L=K_H$. In each case her payoff is at most the bound.

\emph{Step 3: an equilibrium that attains the bound.} Let the buyer offer zero at odds $m>m_u^*$ and make the pooling offer at odds $m\leq m_u^*$. Let the low-type seller reject a screening offer $w$ with probability $m_u^*/m$ if $m>m_u^*$ and for sure if $m\leq m_u^*$, so that the odds after a rejection are $y=\min\{m,m_u^*\}$. If $y<m_u^*$, the buyer makes the pooling offer after the rejection. If $y=m_u^*$, she makes it with probability $w/K_H$, and otherwise she acquires information at full intensity at $\beta_u^*$ and follows the strategy of \Cref{bench:value} at the states below it.

These continuation strategies are optimal in the benchmark. For $y<m_u^*$ this is \Cref{app:lem-benchmark}. For $y=m_u^*$, the pooling offer gives her $G(\beta_u^*)=F^*(\beta_u^*)$, and so does the other alternative, by the last paragraph of the proof of \Cref{app:lem-benchmark}, which applies from the state $\beta_u^*$ as well because $rF^*=\Psi[F^*]$ at this state. Under that alternative the state does not rise, so she never makes the pooling offer, and the low-type seller trades only after a revelation of low quality, at the price $K_L=0$. Rejection of $w$ therefore gives him $K_H>w$ if $y<m_u^*$ and $w$ if $y=m_u^*$, and his response is optimal. An offer $w$ at odds $m>m_u^*$ gives the buyer $(V_L-w)(m-m_u^*)+\Phi_G(m_u^*)$, which is largest at $w=0$, where it equals the bound and exceeds her payoff $\Phi_G(m)$ from the pooling offer. At odds $m\leq m_u^*$ every offer gives her $\Phi_G(m)$, which is the bound.

\emph{Step 4: the equilibria in the family.} By the proof of \Cref{con:family}\ref{con:class-exist}, the buyer's payoff in the equilibrium associated with a feasible pair is the function $F$ in \eqref{all:WF}. For the pair $(0,0)$, Step~2 gives $\Phi_F=\overline\Phi_0$, so her payoff is $p(z)\overline\Phi_0(m)=G(z)+K_H\max\{0,1-p(z)/p_u^{\max}\}$, because $p_u^{\max}$ has the odds $\Omega(0)$. Since $\Omega(0)<m_u^*$, we have $p_u^{\max}>p_u^*$. For a feasible pair with $w_\ell>0$, \Cref{all:lem-candidate}\ref{all:cand-shape} gives $\Phi_F(m)=\Phi_F(m_\ell)+(V_L-w_\ell)(m-m_\ell)$ for $m\geq m_\ell$. Hence $F(z)=p(z)\Phi_F(m)$ converges to $V_L-w_\ell$ as $p(z)\to0$. By \eqref{all:PhiG}, $G(z)=p(z)\Phi_G(m)$ converges to $V_L-K_H$, so the bound converges to $V_L$.
\end{proof}

\section{Proofs for the Source of the Strict Gain}\label{app:gain}\label{app:imposed}

\Cref{app:lem-imposed} gives the claims of \Cref{ext:imposed}. The proofs of \Cref{cmp:brownian,ext:prop-quadratic} are in the Online Appendix.

Suppose that the buyer must acquire information at full intensity until trade. She chooses her offers and her pooling decisions, and every path has intensity one at all dates.

\begin{lemma}\label{app:lem-imposed}
Under imposed full intensity, for every feasible pair $(w_\ell,w_u)$ the strategies of the equilibrium associated with $(w_\ell,w_u)$, with the buyer's intensity set to one at every state, form an equilibrium with the same payoffs and the same joint distribution of the time and price of trade. The buyer's fixed-price value is at most $F^*$.
\end{lemma}

\begin{proof}
Let $W$ and $F$ be the functions~\eqref{all:WF} of the pair. By \Cref{all:lem-candidate,all:lem-zero}, they satisfy the hypotheses of \Cref{app:lem-sufficient}. Consider the strategies generated by $W$, with the buyer's intensity set to one at every state. In the strategies of \Cref{app:strategies}, her intensity is zero only at the states above $\beta_u$ and at the states $-\infty$ and $+\infty$, and at these states trade occurs immediately. The change therefore does not affect the joint distribution of the time and price of trade or the payoffs.

The seller's strategy~\eqref{verify:cdfs} is defined for every path. Step 1 of the proof of \Cref{app:lem-sufficient} applies without change, because the path $x^z$ has full intensity at every finite state $z\leq\beta_u$ and the comparison~\eqref{app:seller-comparison} for a single offer does not depend on the intensity. Every deviation of the buyer under imposed full intensity is a deviation in the model of \Cref{sec:model} in which the intensity is one at all dates. Step 2 of the proof of \Cref{app:lem-sufficient} shows that no such deviation gives her more than $F(z)$ from a finite state $z$, and Step 3 of that proof shows that her payoff is $F(z)$.

In the fixed-price benchmark under imposed full intensity, the buyer chooses only the date of the pooling offer. Each of her plans is available to her in the benchmark of \Cref{bench:section}, so her fixed-price value is at most $F^*$.
\end{proof}

\section{Proofs for the Discussion}\label{app:extensions}

\Crefrange{app:welfare}{app:equal} follow the order of \Cref{ext:section}.

\subsection{Bargaining and Efficiency}\label{app:welfare}

Throughout this subsection, $\Sigma$ is the equilibrium associated with a feasible pair $(w_\ell,w_u)$, and $W$ and $F$ are the functions~\eqref{all:WF} of the pair, so that $F_B^\Sigma=F$ and $F_L^\Sigma=W$ at finite states. By \Cref{all:lem-wstar}, $p_u^\Sigma\geq p_u^*$.

Let $\tau$ denote the time of trade when both players follow their strategies from a finite state $z$, with $\tau=\infty$ if trade never occurs, and let $\E_z$ denote the expectation over quality, revelations and the players' randomizations. The price that the buyer pays is the price that the seller receives, so the sum of the players' payoffs is $\E_z[e^{-r\tau}(V_\theta-K_\theta)]-\E_z[\int_0^\tau e^{-rt}ca_t\,\mathrm dt]$, where $e^{-r\infty}=0$. Since $\Pi^{\mathrm{FB}}(z)=\E_z[V_\theta-K_\theta]$ by \eqref{cmp:welfare-definition},
\begin{equation}\label{cmp:welfare-loss}
 \Pi^{\mathrm{FB}}(z)-\Pi^\Sigma(z)
 =\E_z\bigl[(1-e^{-r\tau})(V_\theta-K_\theta)\bigr]
 +\E_z\Bigl[\int_0^\tau e^{-rt}ca_t\,\mathrm dt\Bigr].
\end{equation}
Both terms are nonnegative. Let $z\leq\beta_u^\Sigma$ be a finite state. With probability $p(z)>0$ quality is high. The seller then rejects every screening offer, the revelation arrives at rate $\lambda_H$, and by \eqref{app:buyer-strategy} and \eqref{verify:eta} the buyer makes the pooling offer only at the state $\beta_u^\Sigma$, at the rate $\mu_u$. Hence $\tau>0$ with probability one when quality is high, and the first term of \eqref{cmp:welfare-loss} is positive because $V_H-K_H>0$. Therefore
\begin{equation}\label{app:delay}
 \Pi^\Sigma(z)<\Pi^{\mathrm{FB}}(z)\qquad\text{for every finite state }z\leq\beta_u^\Sigma .
\end{equation}

\begin{proof}[Proof of \Cref{cmp:welfare-comparison}]
At a finite state $z\geq\beta_u^*$, the buyer makes the pooling offer immediately under the strategy in \Cref{bench:value}, so $\Pi^*(z)=\Pi^{\mathrm{FB}}(z)$. At a state $z<\beta_u^*$, she never makes the pooling offer, because her belief does not rise in the absence of a revelation. Trade then occurs only upon a revelation, at the price $K_\theta$, which gives the seller of either type a payoff of zero. Total surplus is therefore the buyer's payoff, and
\begin{equation}\label{cmp:benchmark-welfare}
 \Pi^*(z)=
 \begin{cases}
  F^*(z),& z<\beta_u^*,\\
  \Pi^{\mathrm{FB}}(z),& z\geq\beta_u^*.
 \end{cases}
\end{equation}

Let $z$ be a finite state, with belief $p=p(z)$ and odds $m=m(z)$. Suppose that $p<p_u^*$, so that $m>m_u^*\geq m_u$. By \eqref{cmp:welfare-definition}, \eqref{cmp:benchmark-welfare} and \eqref{all:Phi},
\[
 (1+m)\bigl[\Pi^\Sigma(z)-\Pi^*(z)\bigr]=\Phi_F(m)-\Phi^*(m)+m\,W^\circ(m).
\]
Both terms on the right side are nonnegative, by \Cref{all:lem-candidate}\ref{all:cand-benchmark} and because $W^\circ\geq w_\ell\geq0$, and we show that one of them is positive. If $w_u<\overline w_u$, then $\Phi_F(m)>\Phi^*(m)$ by \Cref{cmp:strict-family}. If $w_\ell>0$, then $W^\circ(m)>0$. In the remaining case, $w_\ell=0$ and $w_u=\overline w_u$, and $I_L<0$ because the pair is feasible. Then $m_u=m_u^*$, and by \eqref{all:wstar} the middle branch of $W^\circ$ in \eqref{all:WF} is $V_L-I_L+I_L(y/m_\ell^*)^\rho$, which is at least $V_L$ for $y\leq m_\ell^*$ and below $V_L$ for $y>m_\ell^*$. If $m\leq m_\ell^*$, then $W^\circ(m)\geq V_L>0$. If $m>m_\ell^*$, then $W^\circ<V_L$ on $(m_\ell^*,m]$. Since $\Phi_F'=V_L-W^\circ$ by \Cref{all:lem-candidate}\ref{all:cand-shape}, this gives $\Phi_F(m)>\Phi_F(m_\ell^*)\geq0$, and $\Phi^*(m)=0$ by \Cref{app:lem-benchmark}\ref{app:bench-costly}. In every case, $\Pi^\Sigma(z)>\Pi^*(z)$.

If $p_u^*\leq p\leq p_u^\Sigma$, then $\Pi^*(z)=\Pi^{\mathrm{FB}}(z)$ by \eqref{cmp:benchmark-welfare} and $\Pi^\Sigma(z)<\Pi^{\mathrm{FB}}(z)$ by \eqref{app:delay}. If $p>p_u^\Sigma$, then also $p>p_u^*$. The buyer makes the pooling offer immediately in $\Sigma$ and in the benchmark, so $\Pi^\Sigma(z)=\Pi^*(z)=\Pi^{\mathrm{FB}}(z)$.
\end{proof}

\subsection{Arbitrarily Infrequent Revelation}\label{app:slow}

Fix $r$, $V_L$, $V_H$ and $K_H$, and let
\begin{equation}\label{ext:eq-slow-path}
 \lambda_\theta=s\Lambda_\theta,\qquad c=s\chi,\qquad s\downarrow0,
\end{equation}
where $0\leq\Lambda_L<\Lambda_H$ and $\chi>0$. This is the sequence of \Cref{ext:prop-slow}, along which \Cref{con:regular-regime} is assumed to hold for all sufficiently small $s$.

\begin{proof}[Proof of \Cref{ext:prop-slow}]
Fix offers $0\leq w_\ell\leq w_u<V_L$. Along \eqref{ext:eq-slow-path}, \eqref{bench:perpetual-values} gives
\[
 I_L=\frac{s(\Lambda_LV_L-\chi)}{r+s\Lambda_L}\longrightarrow0,\qquad
 \rho=\frac{r+s\Lambda_L}{s(\Lambda_H-\Lambda_L)}\longrightarrow\infty .
\]
By \Cref{all:lem-wstar}, $\overline w_u=V_L-I_L$ if $I_L\geq0$ and $\overline w_u>V_L$ if $I_L<0$. Hence $w_u<\overline w_u$ for small $s$, and the pair $(w_\ell,w_u)$ is feasible. By \eqref{all:Omega} and \eqref{all:boundaries},
\begin{gather*}
 m_u=\frac{r\Pi_H+s\chi}{rB+s[\Lambda_HK_H-\chi-(\Lambda_H-\Lambda_L)w_u]}\longrightarrow\frac{\Pi_H}{B}=\bar m,\\
 \frac{m_\ell}{m_u}=\Bigl(\frac{V_L-I_L-w_\ell}{V_L-I_L-w_u}\Bigr)^{1/\rho}\longrightarrow1\quad\text{if }w_\ell<w_u,
\end{gather*}
because the ratio in parentheses converges to $(V_L-w_\ell)/(V_L-w_u)$, and $m_\ell=m_u$ if $w_\ell=w_u$. Hence both boundaries converge to $\bar p$.

Fix a belief $p>0$, with odds $m$. If $p>\bar p$, then $m<m_u$ for small $s$, so the buyer makes the pooling offer immediately, and the payoffs are $F_B=G$ and $F_L=K_H$. If $p<\bar p$, then $m>m_\ell$ for small $s$, so $W^\circ(m)=w_\ell$ and, by \eqref{all:WF},
\[
 \Phi_F(m)=\Phi_G(m)+\int_{m_u}^{m_\ell}\bigl[K_H-W^\circ(y)\bigr]\,\mathrm dy+(K_H-w_\ell)(m-m_\ell).
\]
The integral is at most $K_H(m_\ell-m_u)$, which converges to zero. Since $\Phi_G(m)=-B(m-\bar m)$ by \eqref{all:PhiG} and $K_H-B=V_L$, the payoff $\Phi_F(m)$ converges to $(V_L-w_\ell)(m-\bar m)$. Multiplying by $p=1/(1+m)$ and using $p(m-\bar m)=1-p/\bar p$ gives the limit of the buyer's payoff.
\end{proof}

The description of the limit after \Cref{ext:prop-slow} rests on three further limits. By \Cref{app:lem-path}, from odds $m>m_\ell$ the low-type seller accepts the initial offer with probability $1-m_\ell/m$, which converges to $1-\bar m/m$. If $w_\ell>0$, then by \eqref{verify:price-path} and \eqref{app:buyer-strategy} the offer at date $t$ after a rejection is $\min\{w_\ell e^{R_Lt},w_u\}$ and the pooling rate at the deadlock is $R_Lw_u/(K_H-w_u)$, and $R_L\to r$. By \eqref{app:path-state}, the probability that the low-type seller accepts a screening offer during $(0,t]$ is at most $\log(m_\ell/m_u)+\lambda_\Delta t$, and the probability of a revelation by date $t$ is at most $\lambda_Ht$. Both bounds converge to zero. In the limit, the pooling offer thus arrives at the rate $rw_u/(K_H-w_u)$ from the date $r^{-1}\log(w_u/w_\ell)$ on, and the expected discount factor at its date is $(w_\ell/w_u)(w_u/K_H)=w_\ell/K_H$.

\subsection{A Common Revelation Rate}\label{app:equal}

Fix $r$, $c$, $V_L$, $V_H$, $K_H$ and $\lambda_H=\lambda>0$, and let $\lambda_L\uparrow\lambda$. Write $R=r+\lambda$ and $\varepsilon=\lambda-\lambda_L$, so that $\lambda_\Delta=\varepsilon$, $R_L=R-\varepsilon$ and $\rho=(R-\varepsilon)/\varepsilon$. Along this sequence, \Cref{con:regular-regime} is assumed to hold for all sufficiently small $\varepsilon$. The odds $m_u^{\max}=\Omega(0)$ of \Cref{all:odds} do not depend on $\lambda_L$, and by \eqref{all:Omega} and $B+\Pi_H=V_\Delta$ the belief $p_0$ of \Cref{ext:prop-equal-rates} is the belief with these odds, that is, $p_0=p_u^{\max}$.

\begin{proof}[Proof of \Cref{ext:prop-equal-rates}]
Fix offers $0\leq w_\ell\leq w_u\leq(rV_L+c)/R$ with $w_\ell\leq V_L$. Since $R_L(V_L-I_L)=rV_L+c$,
\begin{equation}\label{app:equal-gap}
 V_L-I_L-\frac{rV_L+c}{R}=\frac{\varepsilon\,(rV_L+c)}{R(R-\varepsilon)}>0 .
\end{equation}

\emph{Feasibility.} If $I_L\geq0$, then $\overline w_u=V_L-I_L>w_u$ by \eqref{app:equal-gap}. Suppose that $I_L<0$. By \Cref{all:lem-wstar}, $m_u^{\max}=\Omega(0)\leq\Omega(\overline w_u)=m_u^*<\bar m$ for every $\varepsilon$, so $m_u^{\max}<\bar m$. Since $\overline w_u<K_H$, \eqref{all:Omega} gives $m_u^*\leq\Omega(K_H)\to m_u^{\max}$, and $m_\ell^*>\bar m$ by \Cref{con:regular-regime}. Hence there is a number $\delta<1$ such that $m_u^*/m_\ell^*\leq\delta$ for small $\varepsilon$. By \eqref{all:wstar} and $\lvert I_L\rvert\leq c/r$,
\[
 \overline w_u\geq V_L-I_L-\frac cr\,\delta^{\rho},
\]
and $\delta^\rho/\varepsilon\to0$ because $\rho=(R-\varepsilon)/\varepsilon$. By \eqref{app:equal-gap}, $\overline w_u>(rV_L+c)/R\geq w_u$ for small $\varepsilon$. In both cases the pair $(w_\ell,w_u)$ is feasible for small $\varepsilon$.

\emph{The boundaries.} By \eqref{all:Omega}, $m_u=\Omega(w_u)\to\Omega(0)=m_u^{\max}$, because $\lambda_\Delta=\varepsilon\to0$. If $w_\ell<w_u$, then by \eqref{all:boundaries}
\[
 \log\frac{m_\ell}{m_u}=\frac{\varepsilon}{R-\varepsilon}\,\log\frac{V_L-I_L-w_\ell}{V_L-I_L-w_u},
\]
in which the numerator of the last ratio is at most $V_L+c/r$ and, by \eqref{app:equal-gap}, the denominator is at least $\varepsilon(rV_L+c)/R^2$. Hence the right side is at most a constant times $\varepsilon\log(1/\varepsilon)$ for small $\varepsilon$, and $m_\ell/m_u\to1$. Both boundaries therefore converge to $p_0$.

\emph{The buyer's payoff.} Fix a belief $p>0$, with odds $m$. For every $\varepsilon$, $m_u=\Omega(w_u)\geq\Omega(0)=m_u^{\max}$. If $p\geq p_0$, then $m\leq m_u$ and $F_B=G$, which is the claimed limit. If $p<p_0$, then $m>m_\ell$ for small $\varepsilon$, and as in the proof of \Cref{ext:prop-slow},
\[
 \Phi_F(m)=\Phi_G(m)+\int_{m_u}^{m_\ell}\bigl[K_H-W^\circ(y)\bigr]\,\mathrm dy+(K_H-w_\ell)(m-m_\ell)
 \longrightarrow\Phi_G(m)+(K_H-w_\ell)\bigl(m-m_u^{\max}\bigr).
\]
Multiplying by $p=1/(1+m)$ and using $p\,(m-m_u^{\max})=1-p/p_0$ gives the claim, because $p\,\Phi_G(m)=pV_H+(1-p)V_L-K_H$.
\end{proof}

The description of the limit after \Cref{ext:prop-equal-rates} follows as in \Cref{app:slow}. From odds $m>m_\ell$, the low-type seller accepts the initial offer with probability $1-m_\ell/m$, which converges to $1-m_u^{\max}/m$. By \eqref{app:path-state}, the probability that he accepts a screening offer during $(0,t]$ is at most $\log(m_\ell/m_u)+\varepsilon t$, which converges to zero, while a revelation arrives at the rates $\lambda_L\to\lambda$ and $\lambda$. If $w_\ell>0$, the offer at date $t$ after a rejection is $\min\{w_\ell e^{R_Lt},w_u\}$, and once it reaches $w_u$ the buyer makes the pooling offer at the rate $R_Lw_u/(K_H-w_u)$.

\end{document}